\providecommand{\prdlayout}{preprint}
\documentclass[aps,prd,\prdlayout,superscriptaddress,nofootinbib]{revtex4-2}
\usepackage{amsmath,amssymb,bm}
\usepackage{xcolor}
\newcommand{\submissionrev}[1]{\textcolor{black}{#1}}
\usepackage{booktabs}
\usepackage{tabularx}
\usepackage{array}
\usepackage{hyperref}
\newcommand{\referencerev}[1]{\textcolor{black}{#1}}
\usepackage{longtable}
\usepackage{graphicx}
\usepackage{threeparttable}
\usepackage[caption=false]{subfig}
\makeatletter
\newenvironment{subfigure}[2][t]{%
  \begin{minipage}[#1]{#2}\centering
  \refstepcounter{subfigure}%
  \let\subfiglabel\label
  \renewcommand{\label}[1]{%
    \subfiglabel{##1}%
    \begingroup
      \protected@edef\@currentlabel{(\thesubfigure)}%
      \subfiglabel{sub@##1}%
    \endgroup
  }%
  \renewcommand{\caption}[2][]{%
    \par\small\textbf{(\thesubfigure)}\ ##2\par
  }%
}{\end{minipage}}
\makeatother
\usepackage{comment}
\usepackage{adjustbox}
\usepackage{xurl}
\usepackage{iftex}
\ifPDFTeX
  \usepackage[T1]{fontenc}
  \usepackage[utf8]{inputenc}
  \usepackage{lmodern}
\else
  \usepackage{fontspec}
\fi
\hypersetup{
	colorlinks=true,
	linkcolor=black,
	citecolor=black,
	urlcolor=black
}
\renewcommand{\arraystretch}{1.10}
\begin{document}
	\title{CosmoEBL: Self-Consistent Joint Modeling of Cosmological Distances, BL Lac SEDs, and EBL Absorption}
	\author{Yunchuan Xiang}
	\email[Corresponding author: ]{xiangyunchuan@cwnu.edu.cn}
	\affiliation{School of Physics and Astronomy, China West Normal University, Nanchong 637009, Sichuan, People's Republic of China}
	\author{Hui Li}
	\affiliation{School of Physics and Astronomy, China West Normal University, Nanchong 637009, Sichuan, People's Republic of China}
	\author{Hao Chen}
	\affiliation{Chengdu Neusoft University, Chengdu 611844, Sichuan, People's Republic of China}
	\author{Ningfeng Zhang}
	\affiliation{School of Physics and Astronomy, China West Normal University, Nanchong 637009, Sichuan, People's Republic of China}

\begin{abstract}
To assess how uncertainties in cosmological distances affect parameter inference for high-redshift \submissionrev{BL Lacertae objects (BL Lacs)} and to test whether EBL absorption predictions are consistent with their high-energy observations, we develop a joint PAge+Syn+SSC+EBL framework. Using our CosmoEBL software, we combine cosmological observations with the \submissionrev{spectral energy distribution (SED)} of each of 332 Fermi BL Lacs at $z>1.4$ and perform a separate \submissionrev{Markov chain Monte Carlo (MCMC)} analysis for each source.
We find that (1) within the parameter ranges examined, varying any single Syn+SSC parameter cannot fully reproduce the SED response to a change in luminosity distance. This motivates explicitly incorporating the PAge luminosity distance and its uncertainty into SED modeling of high-redshift BL Lacs to assess their impact on emission-parameter estimates;
\referencerev{(2) fixing or freeing the PAge parameters yields broadly similar SED fits for most sources, without clear overall shifts in the best-fit source parameters;}
(3) \submissionrev{whether} the PAge parameters are fixed or free, about $82\%$ of the sources favor weaker effective EBL absorption \submissionrev{than predicted by the EBL model of Salda\~na-L\'opez et al. (2021)}. This suggests that \submissionrev{this model} may overestimate the optical depth over the relevant energy and redshift ranges, or that the one-zone Syn+SSC model may underestimate these sources' intrinsic high-energy emission, motivating further tests of EBL optical depths and intrinsic emission models.
\end{abstract}
	\maketitle

\section{Motivation} \label{sec1}

The Hubble tension ($H_0$ tension) is an important unresolved problem in modern cosmology: the value of $H_0$ inferred from cosmic microwave background (CMB) observations under the standard $\Lambda$CDM model differs significantly from that obtained from local distance-ladder measurements.
Specifically, 
the Planck 2018 data yield
$H_0 \approx 67.4\,\mathrm{km\,s^{-1}\,Mpc^{-1}}$~\cite{Planck2018},
whereas the local distance-ladder measurement by the SH0ES
Collaboration gives
$H_0 \approx 73.0\,\mathrm{km\,s^{-1}\,Mpc^{-1}}$~\cite{Riess2022}.
This discrepancy may arise from unrecognized systematic errors or suggest new physics beyond the standard cosmological model.

In this context, the PAge (Parameterization based on cosmic Age) model provides a simple parameterization of the cosmic expansion history.
Unlike frameworks such as $\Lambda$CDM, $w$CDM, and CPL, PAge does not assume a specific form of dark energy but describes the expansion history through the present-day cosmic age $t_0$, the Hubble constant $H_0$, and the present-day deceleration parameter $q_0$.
Tests of representative models have shown that PAge can approximate the background expansion histories of several late-time cosmological models, including $\Lambda$CDM, $w$CDM with a constant dark-energy equation-of-state parameter, and $w_0$--$w_a$CDM in which this parameter varies linearly with the scale factor~\cite{Huang2020,Huang2021MAPAge}.
A joint analysis of $H(z)$ measurements, Pantheon+ Type Ia supernova data, and quasar observations within the PAge framework~\cite{Wang2024} compared the standard $L_X$--$L_{\rm UV}$ relation with two extensions that incorporate redshift as a third variable.
The copula-based extension, called Type I, includes a redshift term $\alpha\ln(5+z)$. The other extension, called Type II, has a similar form but uses $\alpha\ln(1+z)$ as its redshift term.
The Bayesian information criterion (BIC) favors the Type I relation over the standard relation~\cite{Wang2024}.

\begin{figure*}[htbp]
		\centering
		\subfloat[$H^{\rm PAge}(z)$\label{fig:page_Hz}]{\begin{minipage}[t]{0.48\textwidth}
				\centering
				\includegraphics[
				width=\linewidth,
				trim=5 5 5 5,
				clip
				]{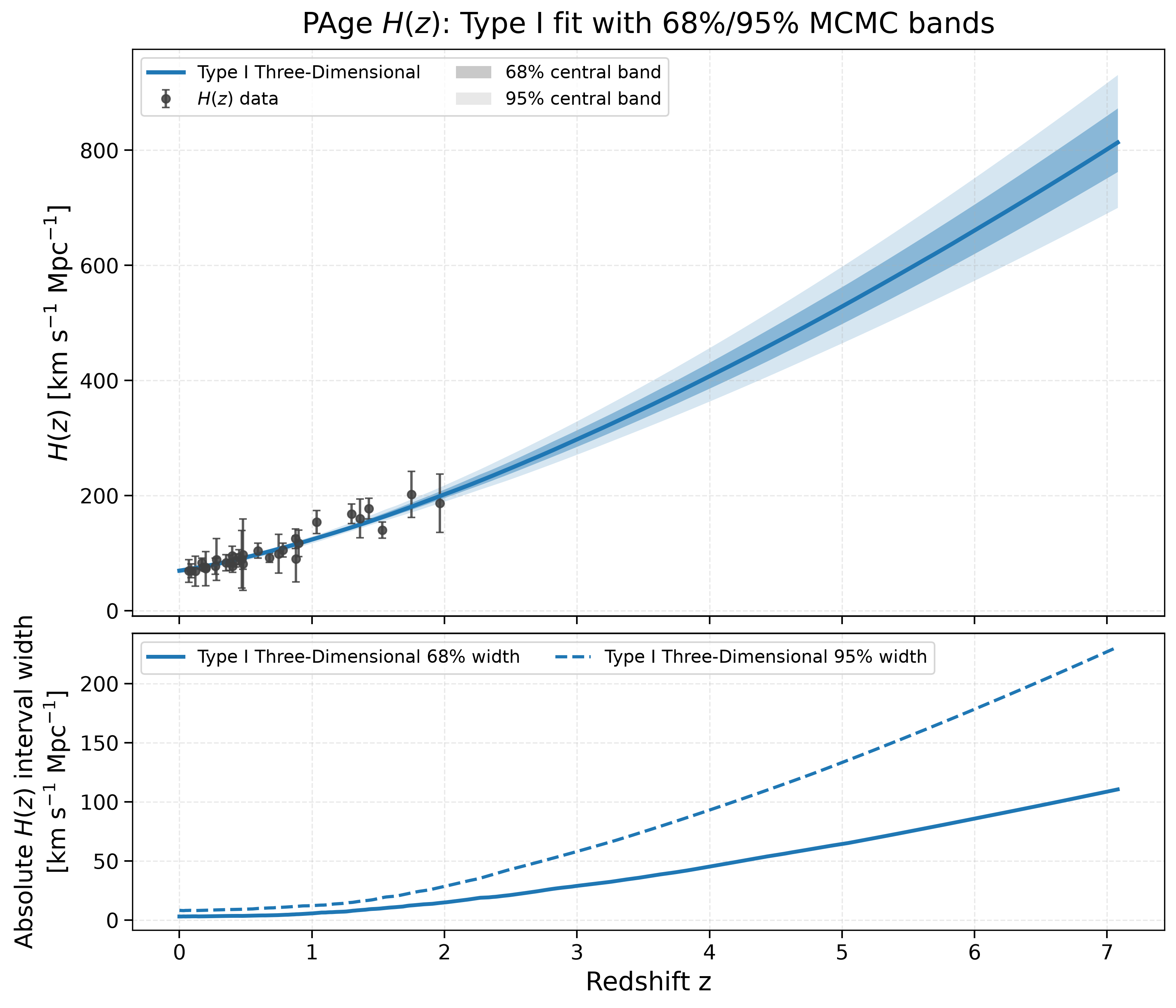}
		\end{minipage}}
		\hfill
		\subfloat[$D^{\rm PAge}_L(z)$\label{fig:page_DL}]{\begin{minipage}[t]{0.48\textwidth}
				\centering
				\includegraphics[
				width=\linewidth,
				trim=5 5 5 5,
				clip
				]{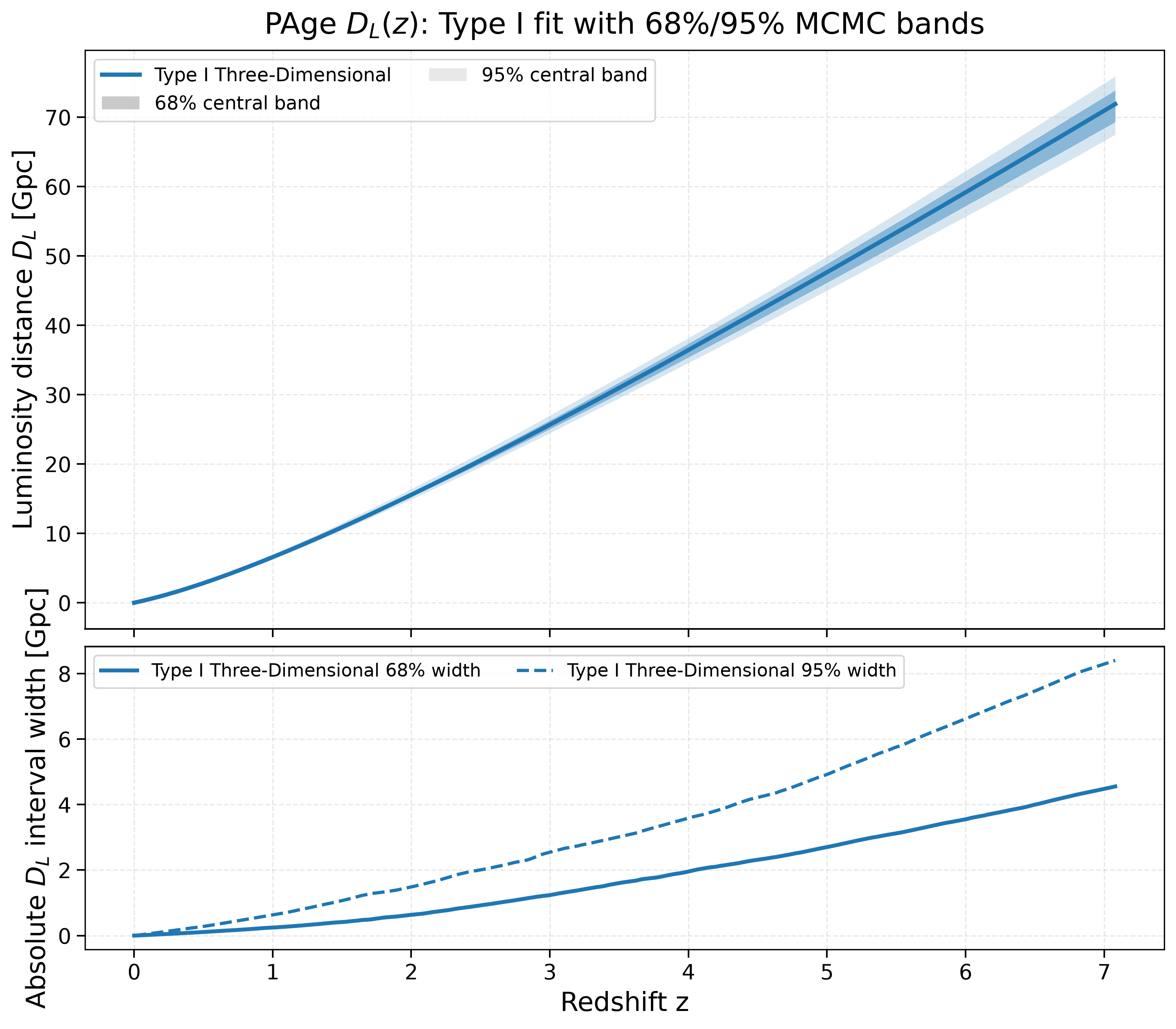}
		\end{minipage}}
		\caption[]{
Reconstructed cosmic expansion history and luminosity distance  using the Type I relation within the PAge framework.
(a) $H^{\rm PAge}(z)$ and its 68\% and 95\% posterior credible bands; black points show the $H(z)$ measurements from Refs.~\cite{Wang2024,Moresco2020}.
The lower panel shows the absolute widths of these intervals, $W_{68}^{H}=P_{84}-P_{16}$ and $W_{95}^{H}=P_{97.5}-P_{2.5}$, where $P_x$ is the $x$th percentile of the posterior distribution of $H^{\rm PAge}(z)$ at a given redshift.
(b) The corresponding reconstruction of $D_L^{\rm PAge}(z)$ and its posterior credible bands.
The lower panel shows the absolute interval widths, $W_{68}^{D_L}=P_{84}-P_{16}$ and $W_{95}^{D_L}=P_{97.5}-P_{2.5}$, where $P_x$ denotes the $x$th percentile of the posterior distribution of $D_L^{\rm PAge}(z)$ at a given redshift.
}
		\label{fig:page_Hz_DL}
	\end{figure*}

Within the PAge framework, the analysis using the Type I relation yields $t_0=13.72\pm0.50\,\mathrm{Gyr}$, $H_0=69.1\pm2.8\,\mathrm{km\,s^{-1}\,Mpc^{-1}}$, and $q_0=-0.471\pm0.059$.
The central value of $H_0$ lies between the estimates from Planck CMB observations and local SH0ES measurements, and these parameters define a reference cosmology for calculating luminosity distances.
However, current $H(z)$ data are sparse at high redshift, particularly at $z\gtrsim1$, and therefore provide limited  constraints on the cosmic expansion history at these redshifts.
As a result, the $H^{\rm PAge}(z)$ curve reconstructed within the PAge framework still has substantial uncertainties at high redshift.
To illustrate this issue, we reproduce the analysis reported in Ref.~\cite{Wang2024} using the Type I relation and use the joint posterior samples of the PAge parameters to reconstruct $H^{\rm PAge}(z)$ and its $1\sigma$ and $2\sigma$ posterior credible bands, as shown in {Fig.~\ref{fig:page_Hz_DL}\subref{fig:page_Hz}}. 
At low redshifts, observational data are relatively dense and the posterior credible bands are narrow. However, at higher redshifts ($z\gtrsim1$), the observational data become increasingly sparse, and the credible bands widen considerably.

In the PAge model, the cosmic expansion history is jointly determined by $t_0$, $H_0$, and $q_0$.
We convert $H_0$ to units of $\mathrm{Gyr}^{-1}$ and define
\begin{equation}
			p_{\rm age}
			=
			H_0 t_0,
			\qquad
			\eta
			=
			1-\frac{3}{2}
			p_{\rm age}^{2}(1+q_0),
			\label{eq:page_parameters}
		\end{equation}
Using $H_0$, $t_0$, and $q_0$, we calculate $p_{\rm age}$ and $\eta$ according to Eq.~\eqref{eq:page_parameters}. Together with $H_0$, these parameters determine the PAge expansion history:
\begin{equation}
			H(t)=H_0\left[
			1+\frac{2}{3}
			\left(1-\eta\frac{H_0t}{p_{\rm age}}\right)
			\left(\frac{1}{H_0t}-\frac{1}{p_{\rm age}}\right)
			\right].
			\label{eq:page_Ht}
		\end{equation}
Combining Eq.~\eqref{eq:page_Ht} with the relation between redshift and cosmic time,
		\begin{equation}
			\frac{dz}{dt}=-(1+z)H(t),
			\label{eq:page_z_t}
		\end{equation}
and using the present-day boundary condition $z(t_0)=0$ allows us to reconstruct $H^{\rm PAge}(z)$ numerically.
The uncertainty in $H^{\rm PAge}(z)$ is therefore determined by the joint posterior distribution of $t_0$, $H_0$, and $q_0$.
In a spatially flat universe, the relation between luminosity distance and expansion history is:
\begin{equation}
			D_L(z)=(1+z)c\int_0^z\frac{dz'}{H(z')}.
			\label{eq:DL-Hz}
		\end{equation}
The posterior uncertainties in $t_0$, $H_0$, and $q_0$ thus propagate through the integral in Eq.~\eqref{eq:DL-Hz} to the PAge luminosity distance $D_L^{\rm PAge}(z)$.
Using Eqs.~\eqref{eq:page_Ht}, \eqref{eq:page_z_t}, and~\eqref{eq:DL-Hz}, we calculate a luminosity-distance curve for each posterior sample from the Type I joint fit and determine the median and the $1\sigma$ and $2\sigma$ posterior credible intervals at each redshift.

As shown in {Figs.~\ref{fig:page_Hz_DL}\subref{fig:page_Hz} and~\ref{fig:page_Hz_DL}\subref{fig:page_DL}}, the 68\% and 95\% posterior credible intervals for both $H^{\rm PAge}(z)$ and $D_L^{\rm PAge}(z)$ widen with redshift in this PAge-based reconstruction, indicating larger absolute uncertainties in the expansion rate and luminosity distance at high redshift.
In addition, the uncertainty in $D_L^{\rm PAge}(z)$ may further propagate to BL Lac luminosity estimates and SED parameter inference.
For a given observed flux $F$, the isotropic-equivalent luminosity satisfies $L_{\rm iso}=4\pi D_L(z)^2F$, so uncertainty in $D_L^{\rm PAge}(z)$ propagates directly to the luminosity estimate.
If the adopted luminosity distance is systematically overestimated or underestimated, the inferred SED parameters may also be shifted.
Specifically, varying $D_L^{\rm PAge}(z)$ alters the predicted flux when all other model parameters are  fixed.
Since the observed SED remains unchanged, the fit may compensate for this distance change by adjusting parameters such as the electron-density normalization, magnetic field strength, emission-region size, and Doppler factor.
These adjustments may further affect inferences about the relativistic electron spectrum, magnetic energy density, jet radiative power, and energy budget \cite{Tavecchio1998,Finke2008,Ghisellini2010,CelottiGhisellini2008,MaraschiTavecchio2003,Ghisellini2014}.

\begin{figure}[htbp]
		\centering
		\includegraphics[width=0.95\textwidth]{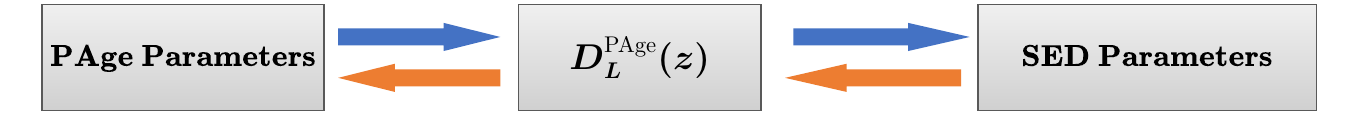}
		\caption[]{
Schematic illustration of the relationship among the PAge cosmological parameters, $D_L^{\rm PAge}(z)$, and the BL Lac SED parameters.
}
		\label{fig:page_dl_sed_framework}
	\end{figure}

Figure~\ref{fig:page_dl_sed_framework} illustrates how $D^{\rm PAge}_L(z)$ connects the cosmological model to SED modeling.
The PAge parameters determine the luminosity distance $D^{\rm PAge}_L(z)$ at a given redshift, thereby setting the luminosity scale corresponding to the observed flux and affecting SED parameter inference.
Thus, $D^{\rm PAge}_L(z)$ is an important link between the PAge parameters and the BL Lac emission-model parameters.

We therefore incorporate the  $D_L^{\rm PAge}(z)$ into SED modeling of high-redshift BL Lacs and use a joint analysis to examine how this distance and its uncertainty affect SED fitting and the inference of the source's physical parameters.
We select a high-redshift BL Lac sample with extensive multiwavelength observations for the following reasons:

(a) BL Lacs constitute a major population of extragalactic gamma-ray sources detected by Fermi-LAT and are numerous and widely distributed across the sky in the \submissionrev{Fermi-LAT 16-year source list (FL16Y)}. 
A substantial fraction of BL Lacs have extensive SED data across the radio, optical, X-ray, and gamma-ray bands, making them suitable targets for the subsequent joint PAge and SED analysis.

(b) BL Lacs generally have weak emission lines and relatively small contributions from external radiation fields, so their broadband SEDs can often be approximated by a one-zone synchrotron (Syn) and synchrotron self-Compton (SSC) model~\cite{Maraschi1992,Tavecchio1998,Ghisellini1998}.
Selecting Fermi BL Lacs therefore reduces the additional parameters and uncertainties associated with external radiation fields. This makes it easier to assess how $D_L^{\rm PAge}(z)$ affects SED fits and estimates of the sources' physical parameters.

(c) High-redshift  BL Lacs have larger absolute uncertainties in $D_L^{\rm PAge}(z)$, which may affect estimates of their intrinsic luminosities and SED parameters. Their high-energy photons also undergo EBL absorption over long propagation paths. Selecting these objects therefore allows us to assess how luminosity-distance uncertainties affect the inferred intrinsic emission parameters and to test whether EBL absorption predictions agree with high-energy observations, all within a common framework.
The selection procedure for the high-redshift BL Lac sample is described in Sec.~\ref{subsec:sed_data_preparation}.

In addition to sample selection, we also examine degeneracies between $D_L^{\rm PAge}(z)$ and the Syn+SSC parameters, since different parameter values or combinations may produce identical or similar SEDs, making it difficult to distinguish the effects of distance variations from those of changes in other SED parameters.
We first vary one parameter at a time and compare the effects of $D_L^{\rm PAge}(z)$ and the Syn+SSC model parameters on the peak positions, peak fluxes, and peak ratios, seeking observable features that can distinguish their individual effects. If the SED response to changes in $D_L^{\rm PAge}(z)$ differs from that produced by varying any single Syn+SSC model parameter, then no single Syn+SSC model parameter can fully reproduce the effects of luminosity-distance changes within the parameter ranges examined.
In this  case, fitting the same observed SED may require coordinated changes in several Syn+SSC model parameters to compensate for a change in $D_L^{\rm PAge}(z)$, potentially altering the parameter estimates and their uncertainties. 
Conversely, if the SED response to changes in $D_L^{\rm PAge}(z)$ can be fully reproduced by adjusting a single Syn+SSC model parameter within the parameter ranges examined, this indicates a degeneracy between the two.
In this case, fitting the same observed SED may require adjusting only that parameter, without requiring coordinated changes in multiple parameters.
Changes in $D_L^{\rm PAge}(z)$ may mainly affect the single Syn+SSC model parameter that is degenerate with $D_L^{\rm PAge}(z)$.
Explicitly including $D_L^{\rm PAge}(z)$ and its uncertainty may offer limited additional value for improving the inference of the remaining Syn+SSC model parameters.

Besides luminosity distance, the extragalactic background light (EBL) provides an important observational link between extragalactic sources and cosmic evolution.
During propagation, high-energy $\gamma$ rays interact with EBL photons through $\gamma\gamma\rightarrow e^{+}e^{-}$, attenuating the observed $\gamma$-ray flux. The degree of attenuation is described by the optical depth $\tau_{\gamma\gamma}(E,z)$~\cite{GouldSchreder1967,Ackermann2012,Abdollahi2018}.
\submissionrev{The cosmological dependence of EBL attenuation has been used
to constrain $H_0$~\cite{DominguezPrada2013} and to jointly
constrain $H_0$ and the matter density parameter
$\Omega_m$~\cite{Dominguez2019}.
These studies motivate a consistent treatment of cosmological
expansion and EBL attenuation in joint SED modeling.}
Moreover, recovering the source's intrinsic high-energy emission requires accounting for both EBL absorption and its uncertainty.
We adopt the EBL model of Ref.~\cite{SaldanaLopez2021} (hereafter S21).
Using ultraviolet-to-far-infrared observations of approximately 150,000 galaxies in HST/CANDELS, this model reconstructs the comoving luminosity density and EBL evolution out to $z\sim6$. It also accounts for the contribution of sources undetected in the infrared and corrects for mass incompleteness in the sample.
Limited observational coverage of faint, low-mass galaxies at high redshift makes the EBL reconstruction more dependent on sample-completeness corrections.
S21 estimates that emission from undetected low-mass galaxies accounts for approximately $6\%$ of the total EBL intensity at $z=0.1$, increasing to about $20\%$ at $z=5$.  Here, the total EBL intensity is integrated over $0.1$--$1000\,\mu{\rm m}$. 
Therefore, the high-energy SEDs of high-redshift Fermi BL Lacs can be used to test whether the gamma-ray attenuation predicted by the S21 optical depths is consistent with observations.
Accounting for EBL absorption is important for inferring intrinsic blazar spectra and testing high-energy emission models~\cite{DwekKrennrich2013}. Our test examines how EBL absorption affects the inferred intrinsic high-energy spectra of Fermi BL Lacs and whether the one-zone Syn+SSC model can explain their high-energy observations.

In this work, we focus on three interrelated questions:

1. Can changes in luminosity distance and a single intrinsic emission parameter produce distinguishable SED responses, thereby helping assess whether $D^{\rm PAge}_L(z)$ needs to be explicitly included in SED modeling?

\referencerev{2. Within a one-zone Syn+SSC model, does incorporating $D_L^{\rm PAge}(z)$ and its uncertainty affect the SED fit quality, inferred emission parameters, or derived jet quantities for BL Lac objects compared with an analysis that holds the luminosity distance fixed?}

3. Within a framework that consistently accounts for $D_L^{\rm PAge}(z)$, the one-zone Syn+SSC emission model, and EBL absorption, can the high-energy SEDs of high-redshift Fermi BL Lacs be explained using the S21 optical depth?

To address these questions, we analyze high-redshift BL Lacs with relatively complete multiwavelength coverage using the following approach:

\noindent 
For question 1, we vary one parameter at a time to compare the effects of luminosity distance and  Syn+SSC parameters on SED peak positions, peak fluxes, and peak ratios, and use theoretical scaling relations to determine whether the resulting SED responses are distinguishable.

\noindent 
For  question 2, we explicitly incorporate $D_L^{\rm PAge}(z)$ into the one-zone Syn+SSC model and combine it with the S21 EBL model to construct a joint PAge+SED+EBL framework.
\referencerev{We compare fits with fixed and free PAge parameters in terms of SED fit quality, Syn+SSC parameter estimates, and derived jet quantities.}

\noindent 
For question 3, we adopt S21 as the baseline EBL model within the PAge+SED+EBL framework, introduce an optical-depth correction parameter $\delta_{\rm comp}$, and use joint fitting to test whether the SEDs above 10 GeV of high-redshift Fermi BL Lacs favor absorption strengths different from those predicted by S21.

The rest of this paper is organized as follows: Sec.~\ref{sec2} compares the effects of luminosity distance and the Syn+SSC model parameters on the SED and examines degeneracies between them; Sec.~\ref{sec3} develops the joint PAge+SED+EBL model; Sec.~\ref{sec4} presents the sample, fitting schemes, and results; and Sec.~\ref{sec5} discusses the results and summarizes the conclusions.

\section{Effects of luminosity distance and emission-region parameters on the multiwavelength SEDs of BL Lacs} \label{sec2}

\subsection{Constructing the baseline Syn+SSC model} \label{subsec:syn-ssc-branchline}

We calculate Syn+SSC emission with the open-source Python package \texttt{agnpy} \cite{Nigro2022}.
We construct a likelihood by comparing the model-predicted SED with the observations and use \texttt{emcee}~\cite{ForemanMackey2013} for MCMC sampling to obtain the posterior distributions of the model parameters. We adopt a log-parabolic power-law (LPPL) electron distribution that joins a power law to a log-parabolic form:
\begin{equation}
		N(\gamma)=
		\begin{cases}
			N_0
			\left(\dfrac{\gamma}{\gamma_0}\right)^{-s},
			& \gamma_{\min}\leq\gamma\leq\gamma_0,\\[3pt]
			N_0
			\left(\dfrac{\gamma}{\gamma_0}\right)^{
				-s-r\log_{10}(\frac{\gamma}{\gamma_0})},
			& \gamma_0<\gamma\leq\gamma_{\max},
		\end{cases}
		\label{eq:electron_distribution}
	\end{equation}
where $N(\gamma)$ is the electron number density at Lorentz factor $\gamma$, $N_0$ is the normalization, $\gamma_{\min}$ and $\gamma_{\max}$ are the minimum and maximum electron Lorentz factors, $\gamma_0$ is the transition Lorentz factor, $s$ is the low-energy power-law index, and $r$ is the high-energy curvature parameter.
This distribution uses a power law at low energies and a log-parabolic form at high energies to describe curvature in the electron spectrum.
LPPL distributions are widely used in broadband blazar SED modeling~\cite{Massaro2004a,Massaro2004b,Tramacere2011,Xiao2025}.
The LPPL distribution is implemented by the \allowbreak{}\texttt{LogParabolicPowerLaw}\allowbreak{} class in the \allowbreak{}\texttt{cosmoebl.\allowbreak{}sed.\allowbreak{}electron}\allowbreak{} module.

Since  BL Lacs usually have weak external radiation fields and their nonthermal, double-peaked SEDs can often be approximated by Syn+SSC emission, we adopt Syn+SSC as our baseline emission model~\cite{Tavecchio1998,Ghisellini1998,Ghisellini2010,Nigro2022}.
We approximate the emission region as a homogeneous sphere moving relativistically along the jet, with comoving radius $R_b$, magnetic field strength $B$, and electrons following the LPPL distribution. The Doppler factor $\delta_D$ describes the relativistic beaming effect caused by the bulk motion of the emission region.
Electrons produce Syn  radiation in the magnetic field, forming the low-energy peak, and upscatter these Syn  photons via inverse Compton scattering within the same region, forming the high-energy SSC peak~\cite{Maraschi1992,Tavecchio1998,Ghisellini1998}.
We use this emission model throughout the subsequent degeneracy analysis and joint fitting.

\subsection{Estimating peak frequencies and peak fluxes}

To reduce the effect of the discrete frequency grid on peak estimates, we fit a local quadratic function near each SED peak, following approaches used in previous studies to model spectral shapes in logarithmic space~\cite{FanJunhui2016,Nieppola2006,Xue2016}.
We define $ x=\log_{10}\nu, y=\log_{10}(\nu F_{\nu}). $
For each SED peak, we first identify the grid point with the highest flux, then select neighboring grid points and fit the local spectrum with a quadratic polynomial:
\begin{equation}
		y=ax^2+bx+c.
	\end{equation}
When $a<0$ and the parabola's vertex lies within the selected interval, we  take the vertex as the estimated peak.
From $\frac{\mathrm{d}y}{\mathrm{d}x}=2ax+b=0$, we obtain
\begin{equation}
		x_{\rm peak}=-\frac{b}{2a},
		\qquad
		y_{\rm peak}
		=ax_{\rm peak}^{2}+bx_{\rm peak}+c.
	\end{equation}
The peak frequency and SED peak flux are therefore
\begin{equation}
		\nu_{\rm peak}=10^{x_{\rm peak}},
		\qquad
		(\nu F_{\nu})_{\rm peak}=10^{y_{\rm peak}}.
	\end{equation}
After determining the peak frequencies and peak fluxes of the Syn and SSC components, we calculate the logarithms of their peak-frequency and peak-flux ratios:
\begin{equation}
		\log_{10}
		\left(
		\frac{\nu_{\rm SSC,peak}}{\nu_{\rm syn,peak}}
		\right),
		\qquad
		\log_{10}
		\left[
		\frac{(\nu F_{\nu})_{\rm SSC,peak}}
		{(\nu F_{\nu})_{\rm syn,peak}}
		\right].
	\end{equation}

\subsection{Potential degeneracies between luminosity distance and emission-region parameters}
	\label{subsec:sed-parameter-degeneracy}

The LPPL parameters $s$, $r$, $\gamma_0$, $\gamma_{\min}$, and $\gamma_{\max}$ mainly determine the shape of the electron-energy distribution, so changing them generally alters the SED peak positions, spectral curvature, and double-peaked structure.
By contrast, for a given redshift and intrinsic emission, the observed flux approximately follows $F\propto D_L^{-2}$, so changing $D_L$ mainly raises or lowers the overall SED flux without directly changing its shape.\submissionrev{\footnote{\submissionrev{
	Hereafter, we denote the luminosity distance at $z=0.1$ by $D_L$. Fixing the redshift keeps the frequency transformation unchanged, allowing us to examine separately the geometric dilution of the observed flux caused by changes in luminosity distance.
	}}}
The SED response to changes in $D_L$ therefore differs clearly from the responses to changes in these electron-spectrum shape parameters.
However, the electron energy distribution normalization coefficient $k$,  $B$, $R_b$, and $\delta_D$ can all substantially change the SED amplitude and may therefore produce, to some extent, SED responses similar to those caused by changes in $D_L$.
We therefore fix the electron-spectrum shape parameters and compare the effects of varying $D_L$, $B$, $\delta_D$, $k$, and $R_b$ on the Syn+SSC SED to examine potential degeneracies between $D_L$ and these emission-region parameters.

In this section, we use a homogeneous, optically thin, one-zone Syn+SSC model and neglect synchrotron self-absorption (SSA) and EBL absorption.
SSA mainly affects the low-frequency, optically thick part of the source spectrum, whereas EBL absorption attenuates high-energy photons during extragalactic propagation.
Neglecting these effects allows us to isolate the basic SED response to parameter changes.
Both effects are included in the full joint SED model described in Sec.~\ref{sec3}.

\begin{figure*}[htbp]
		\centering
\begin{adjustbox}{max totalheight=0.78\textheight, max width=\textwidth}\begin{minipage}{\textwidth}
		\captionsetup[subfigure]{ font=small, skip=0.5mm }

\begin{subfigure}[t]{0.48\textwidth}
			\centering
			\includegraphics[width=\linewidth]{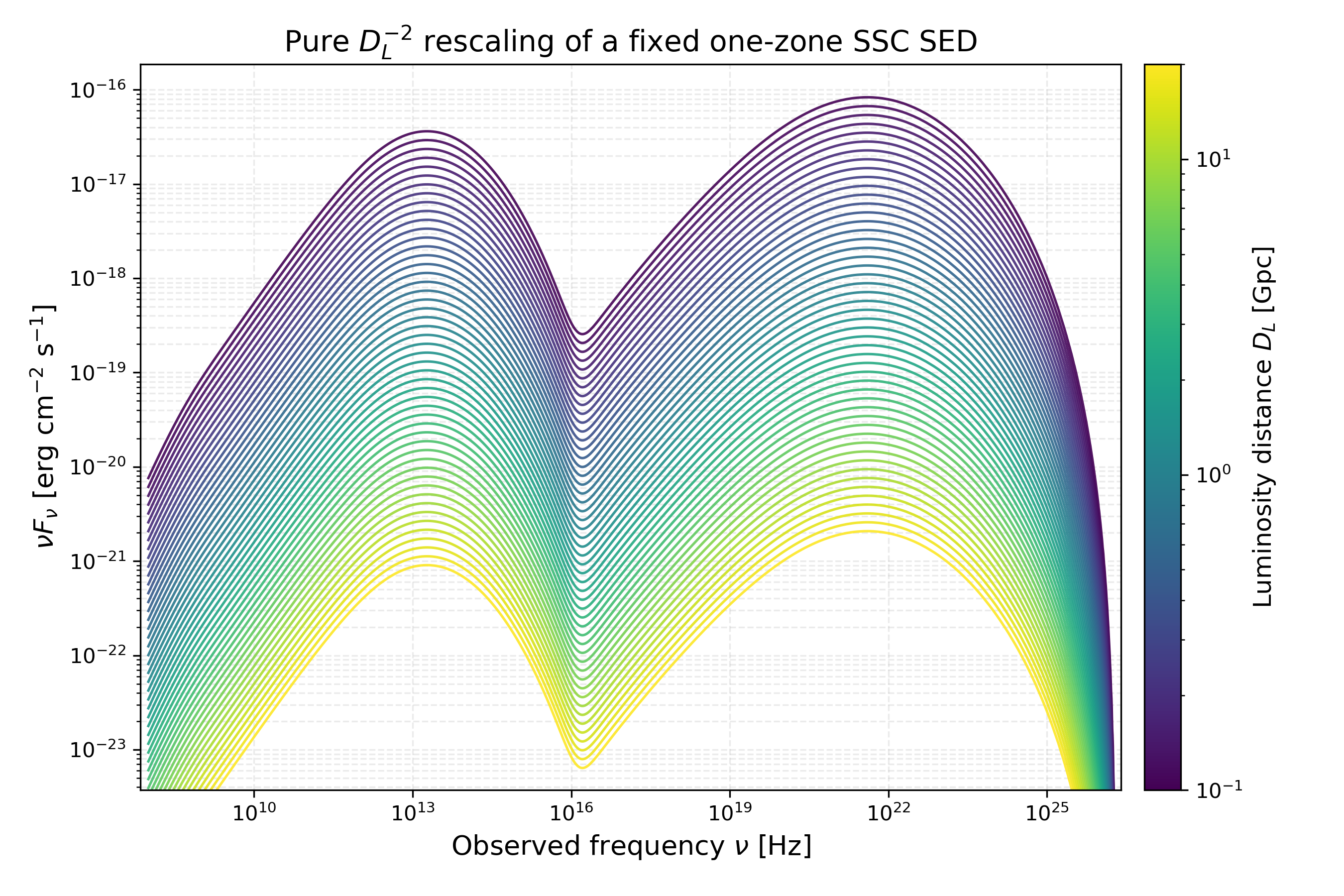}
			\caption[]{
Luminosity distance $D_L$
}
			\label{fig:sed_scan_DL}
		\end{subfigure}
\hfill
\begin{subfigure}[t]{0.48\textwidth}
			\centering
			\includegraphics[width=\linewidth]{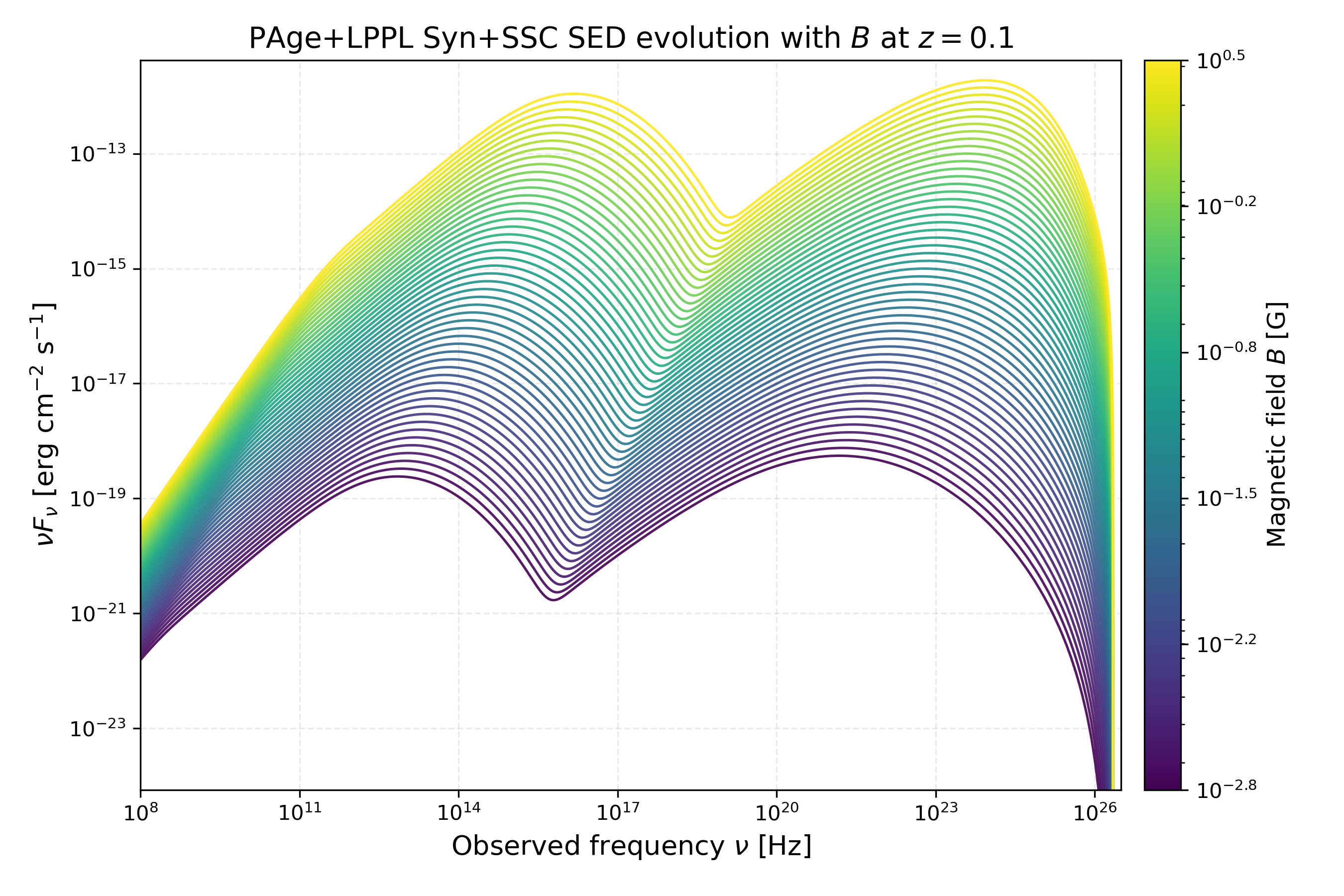}
			\caption[]{
Magnetic field $B$
}
			\label{fig:sed_scan_B}
		\end{subfigure}

\vspace{1mm}

\begin{subfigure}[t]{0.48\textwidth}
			\centering
			\includegraphics[width=\linewidth]{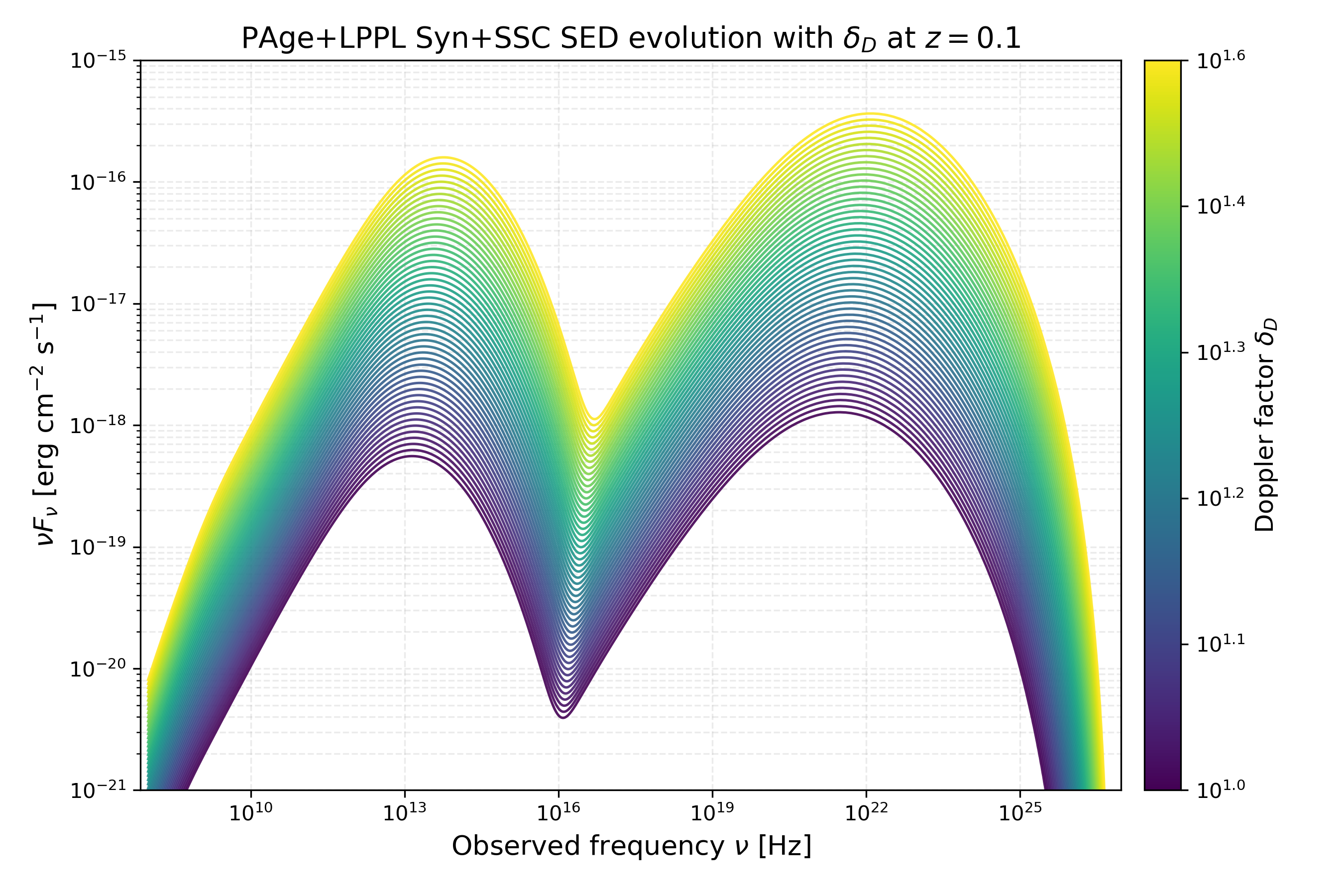}
			\caption[]{
Doppler factor $\delta_D$
}
			\label{fig:sed_scan_deltaD}
		\end{subfigure}
\hfill
\begin{subfigure}[t]{0.48\textwidth}
			\centering
			\includegraphics[width=\linewidth]{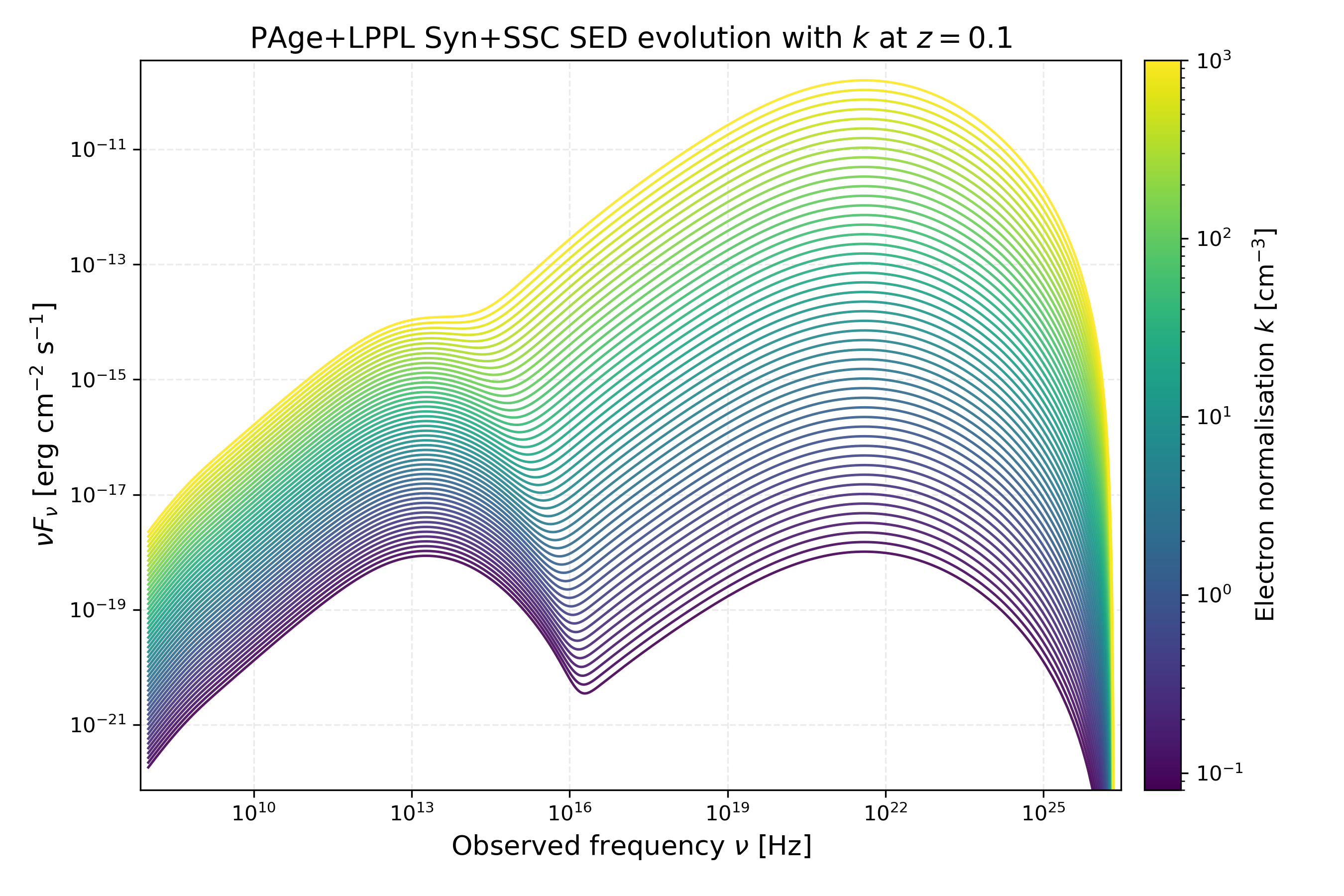}
			\caption[]{
Electron normalization $k$
}
			\label{fig:sed_scan_k}
		\end{subfigure}

\vspace{1mm}

\begin{subfigure}[t]{0.48\textwidth}
			\centering
			\includegraphics[width=\linewidth]{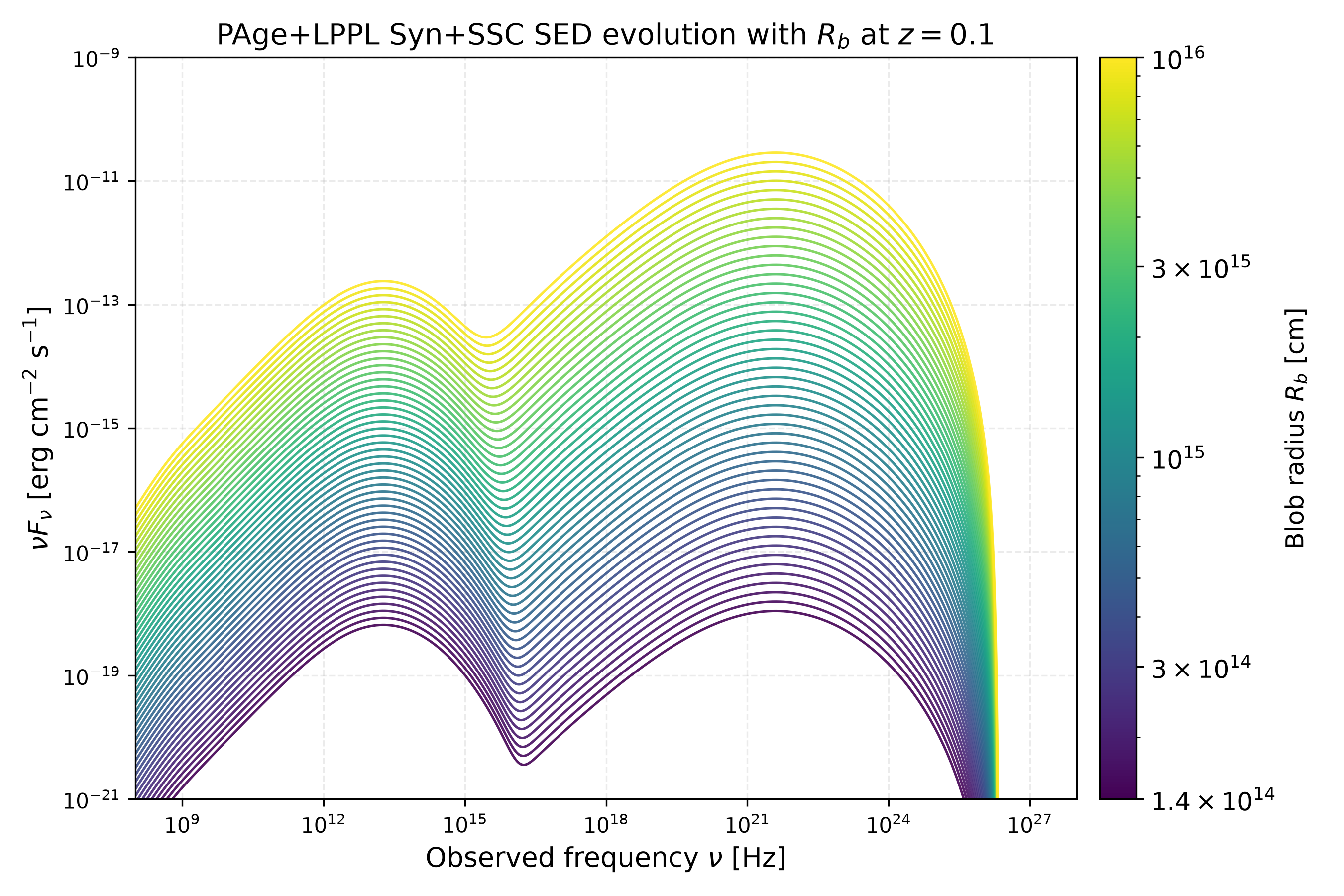}
			\caption[]{
Blob radius $R_b$
}
			\label{fig:sed_scan_Rb}
		\end{subfigure}

\end{minipage}\end{adjustbox}
\caption[]{
Changes in the one-zone Syn+SSC SED as individual model parameters are varied.
(a) Luminosity distance $D_L$; (b) magnetic field strength $B$; (c) Doppler factor $\delta_D$; (d) electron normalization $k$; and (e) emission-region radius $R_b$.
All other model parameters are held fixed at their baseline values.
For the $B$, $\delta_D$, $k$, and $R_b$ tests, we fix $z=0.1$ and use the same cosmology and baseline SED parameters.
Colors in each panel indicate the values of the parameter being varied.
}
		\label{fig:sed_parameter_scan}
	\end{figure*}

We vary one parameter at a time while holding all others fixed at their baseline values.
Table~\ref{tab:sed_initial_parameter_all_scan} lists the baseline values, parameter ranges, logarithmic step sizes, and number of test points for each parameter.
\begin{table*}[htbp]
		\centering
		\caption[]{
Baseline SED parameter values and settings for the one-parameter-at-a-time tests
}
		\label{tab:sed_initial_parameter_all_scan}

\renewcommand{\arraystretch}{1.15}
		\setlength{\tabcolsep}{5pt}

\resizebox{\textwidth}{!}{
			\begin{tabular}{lccccc}
				\toprule Parameter&Physical quantity (unit)&Initial / fixed value&Test range&Step size&Number of test points\\

$D_L$&Luminosity distance (Gpc)&0.46&$0.10$--$20.00$&$\Delta\log_{10}D_L\simeq4.70\times10^{-2}$&50\\

$B$&Magnetic field strength (G)&$3.95\times10^{-3}$&$1.50\times10^{-3}$--$3.20$&$\Delta\log_{10}B\simeq6.79\times10^{-2}$&50\\

$\delta_D$&Doppler factor&$11.86$&$9.00$--$37.00$&$\Delta\log_{10}\delta_D\simeq1.25\times10^{-2}$&50\\

$k$&Electron-spectrum normalization ($\rm cm^{-3}$)&$0.16$&$8.00\times10^{-2}$--$1.00\times10^{3}$&$\Delta\log_{10}k\simeq8.36\times10^{-2}$&50\\

$R_b$&Emission-region radius ($\rm cm$)&$1.91\times10^{14}$&$1.40\times10^{14}$--$1.00\times10^{16}$&$\Delta\log_{10}R_b\simeq3.78\times10^{-2}$&50\\

$z$&Source redshift&$0.10$&Fixed&--&--\\

$s$&Low-energy power-law index&$1.38$&Fixed&--&--\\

$r$&High-energy spectral curvature&$1.34$&Fixed&--&--\\

$\gamma_0$&Electron-spectrum transition Lorentz factor&$2.79\times10^{3}$&Fixed&--&--\\

$\gamma_{\min}$&Minimum electron Lorentz factor&$48.30$&Fixed&--&--\\

$\gamma_{\max}$&Maximum electron Lorentz factor&$1.66\times10^{5}$&Fixed&--&--\\
				\bottomrule
			\end{tabular}
		}
	\end{table*}
For example, we hold all other parameters fixed, sample 50 logarithmically spaced values of  $B$ over $1.50\times10^{-3}$--$3.20\,\mathrm{G}$, and calculate the corresponding 50 Syn+SSC SEDs.
We apply the same procedure to the other parameters. Figure~\ref{fig:sed_parameter_scan} shows the Syn+SSC SED sequences obtained by varying $D_L$, $B$, $\delta_D$, $k$, and $R_b$ individually.

To quantify the different SED responses in Fig.~\ref{fig:sed_parameter_scan}, we use six  characteristic quantities: the Syn peak frequency $\nu_{\rm syn,peak}$, the SSC peak frequency $\nu_{\rm SSC,peak}$, the Syn peak flux $F_{\rm syn,peak}$, the SSC peak flux $F_{\rm SSC,peak}$, the logarithmic peak-frequency ratio $\log_{10}\!\left(\frac{\nu_{\rm SSC,peak}}{\nu_{\rm syn,peak}}\right)$, and the logarithmic peak-flux ratio $\log_{10}\!\left(\frac{F_{\rm SSC,peak}}{F_{\rm syn,peak}}\right)$. 
These quantities characterize the positions and amplitudes of the two peaks, as well as their frequency separation and relative strength. 
For brevity, we define $F_{\rm syn,peak}\equiv(\nu F_{\nu})_{\rm syn,peak}$ and $F_{\rm SSC,peak}\equiv(\nu F_{\nu})_{\rm SSC,peak}$. 
Table~\ref{tab:sed_scaling_summary} summarizes the approximate scaling relations between the tested parameters and these six quantities. 
The relations for the peak frequencies and their ratio are derived in Appendix~\ref{app:peak_frequency_analysis}, while those for the peak fluxes and their ratio are derived in Appendix~\ref{app:peak_flux}.
\begin{table*}[htbp]
		\centering
		\caption[]{
Parameter scalings of peak frequencies, peak fluxes, and their ratios.
}
		\label{tab:sed_scaling_summary}
		\begingroup
		\small
		\resizebox{\textwidth}{!}{
			\begin{tabular}{c c c c c c c}
			\toprule
			Parameter 
			& $\nu_{\rm syn,peak}$ & $\nu_{\rm SSC,peak}$
			& $\dfrac{\nu_{\rm SSC,peak}}{\nu_{\rm syn,peak}}$
			& $F_{\rm syn,peak}$ & $F_{\rm SSC,peak}$
			& $\dfrac{F_{\rm SSC,peak}}{F_{\rm syn,peak}}$\\[6pt]
			\midrule
			$D_L$ & $D_L^0$ & $D_L^0$ & $D_L^0$ & $D_L^{-2}$ & $D_L^{-2}$ & $D_L^0$\\[4pt]
			$k$ & $k^0$ & $k^0$ & $k^0$ & $k$ & $k^2$ & $k$\\[4pt]
			$R_b$ & $R_b^0$ & $R_b^0$ & $R_b^0$ & $R_b^3$ & $R_b^4$ & $R_b$\\[4pt]
			$\delta_D$ & $\delta_D$ & $\delta_D$ & $\delta_D^0$ & $\delta_D^4$ & $\delta_D^4$ & $\delta_D^0$\\[4pt]
			$B_{\rm low}$ & $B$ & $B$ & $B^0$ & $B^2$ & $B^2$ & $B^0$\\[4pt]
			$B_{\rm high}$ & $B$ & $Bf_\nu(B)$ & $f_\nu(B)$ & $B^2$ & $B^2f_{\rm KN}(B)$ & $f_{\rm KN}(B)$\\
			\bottomrule
			\end{tabular}
		}
		\vspace{0.5em}
		\begin{minipage}{\textwidth}
			\footnotesize
Note: $f_\nu(B)\equiv\frac{\nu_{\rm SSC,peak}(B)}{\nu_{\rm SSC,peak}^{\rm T}(B)}$ and $f_{\rm KN}(B)\equiv\frac{F_{\rm SSC,peak}(B)}{F_{\rm SSC,peak}^{\rm T}(B)}$ are the Klein–Nishina (KN) correction factors for the SSC peak frequency and peak flux, respectively.
The numerators include KN effects, while the denominators are calculated under the Thomson approximation with the same model parameters.
 The superscript ${\rm T}$ denotes the Thomson approximation.
Here, $B_{\rm low}$ and $B_{\rm high}$ denote the regimes $B\le B_{\rm div}$ and $B>B_{\rm div}$, respectively, and the SSC scaling relations in the low-magnetic-field regime are approximate.
\end{minipage}
		\endgroup
	\end{table*}

Table~\ref{tab:sed_scaling_summary} shows that varying $D_L$, $k$, or $R_b$ leaves both peak frequencies unchanged, so their ratio $\frac{\nu_{\rm SSC,peak}}{\nu_{\rm syn,peak}}$ also remains constant.
As $\delta_D$ varies, both $\nu_{\rm syn,peak}$ and $\nu_{\rm SSC,peak}$ are proportional to $\delta_D$, so their ratio $\frac{\nu_{\rm SSC,peak}}{\nu_{\rm syn,peak}}$ remains unchanged.
For $B$, $\nu_{\rm syn,peak}\propto B$, while $\nu_{\rm SSC,peak}\propto Bf_\nu(B)$ when KN effects are included. Therefore, $\frac{\nu_{\rm SSC,peak}}{\nu_{\rm syn,peak}}\propto f_\nu(B)$.
We define $B_{\rm div}$ as the field strength at which, as $B$ increases, the peak-frequency ratio $\frac{\nu_{\rm SSC,peak}}{\nu_{\rm syn,peak}}$ first deviates by $10\%$ from its Thomson-approximation value $\frac{\nu_{\rm SSC,peak}^{\rm T}}{\nu_{\rm syn,peak}}$. This criterion is expressed as $|f_\nu(B_{\rm div})-1|=0.1$.
For the adopted baseline parameters, $B_{\rm div}\simeq0.083\,\mathrm{G}$, which separates the two regimes in which KN effects on this ratio are relatively weak and noticeable.
In the low-magnetic-field regime ($B\le B_{\rm div}$), both peak frequencies increase approximately linearly with $B$, and their ratio remains nearly constant. In the high-magnetic-field regime ($B>B_{\rm div}$) of this scan, $f_\nu(B)$ decreases as $B$ increases, causing $\nu_{\rm SSC,peak}$ to grow more slowly than $\nu_{\rm syn,peak}$ and their ratio to decrease accordingly.

Table~\ref{tab:sed_scaling_summary} shows that both peak fluxes scale as $F_{\rm peak}\propto D_L^{-2}\delta_D^4$, so varying either $D_L$ or $\delta_D$ leaves their ratio unchanged.
For $k$, the peak fluxes satisfy $F_{\rm syn,peak}\propto k$ and $F_{\rm SSC,peak}\propto k^2$, so $\frac{F_{\rm SSC,peak}}{F_{\rm syn,peak}}\propto k$.
At fixed electron number density, the peak fluxes scale as $F_{\rm syn,peak}\propto R_b^3$ and $F_{\rm SSC,peak}\propto R_b^4$, so $\frac{F_{\rm SSC,peak}}{F_{\rm syn,peak}}\propto R_b$.
In both cases, increasing either $k$ or $R_b$ causes $F_{\rm SSC,peak}$ to grow faster than $F_{\rm syn,peak}$, although the individual peak fluxes have different scaling exponents for the two parameters.
For $B$, the peak fluxes satisfy $F_{\rm syn,peak}\propto B^2$ and $F_{\rm SSC,peak}\propto B^2f_{\rm KN}(B)$, so $\frac{F_{\rm SSC,peak}}{F_{\rm syn,peak}}\propto f_{\rm KN}(B)$.
In the low-magnetic-field regime ($B\le B_{\rm div}$), $f_{\rm KN}(B)\simeq1$, so both peak fluxes increase approximately as $B^2$, and their ratio remains nearly constant.
In the high-magnetic-field regime ($B>B_{\rm div}$), KN suppression strengthens and $f_{\rm KN}(B)$ decreases as $B$ increases. This limits the growth of $F_{\rm SSC,peak}$ relative to $F_{\rm syn,peak}$ and reduces the peak-flux ratio.

Overall, varying $D_L$ rescales both $F_{\rm syn,peak}$ and $F_{\rm SSC,peak}$ according to $D_L^{-2}$ through geometric dilution, without directly altering the peak positions or the relative structure of the two peaks.
In contrast, changes in $B$, $\delta_D$, $k$, or $R_b$ produce SED responses that differ from those caused by changes in $D_L$.
These differences involve at least one of three aspects: the peak frequencies, the peak fluxes, or the relative structure of the two peaks.
Based on these six SED features, we find that, within the parameter ranges examined in this work, varying any single intrinsic emission-region model parameter cannot fully reproduce the SED response to changes in $D_L$. 
When fitting the same observed SED data, accounting for uncertainty in $D_L$ may require simultaneous adjustments to multiple Syn+SSC parameters to compensate for distance-induced changes in the model SED.
In these fits, correlations between $D_L$ and the Syn+SSC model parameters may affect both the parameter estimates and their uncertainties.
Assessing these effects requires a comparison between fits with fixed $D_L$ and joint fits that account for uncertainty in $D_L$.

\referencerev{Therefore, under the assumptions of the PAge model adopted below, we explicitly incorporate $D_L^{\rm PAge}(z)$ and its uncertainty into the subsequent joint SED modeling within the PAge+SED+EBL framework to test their effects on SED fit quality and jet parameter inference.}

\section{Constructing the joint PAge+SED+EBL model}
	\label{sec3}

We develop CosmoEBL, a Python software tool for self-consistent joint modeling of cosmological distances, one-zone Syn+SSC emission, and EBL absorption.
As the cosmological parameters vary, CosmoEBL calculates luminosity distances, recalibrates the S21 comoving luminosity density, and computes the EBL optical depth. It also supports uncertainty propagation and joint parameter estimation. 
The CosmoEBL source code and documentation are publicly available.\footnote{For the source code, see the GitHub repository at \mbox{\url{https://github.com/cwnu-astro/CosmoEBL}}.\newline For tutorials and documentation, see the project website at \mbox{\url{https://cwnu-astro.github.io/CosmoEBL/}}.}
The following sections describe the model construction and computational procedure.

\subsection{Joint constraints on the PAge parameters from three cosmological probes}
	\label{subsec:page_constraints}

\begin{figure}[]
		\centering
		\includegraphics[width=\textwidth,keepaspectratio]{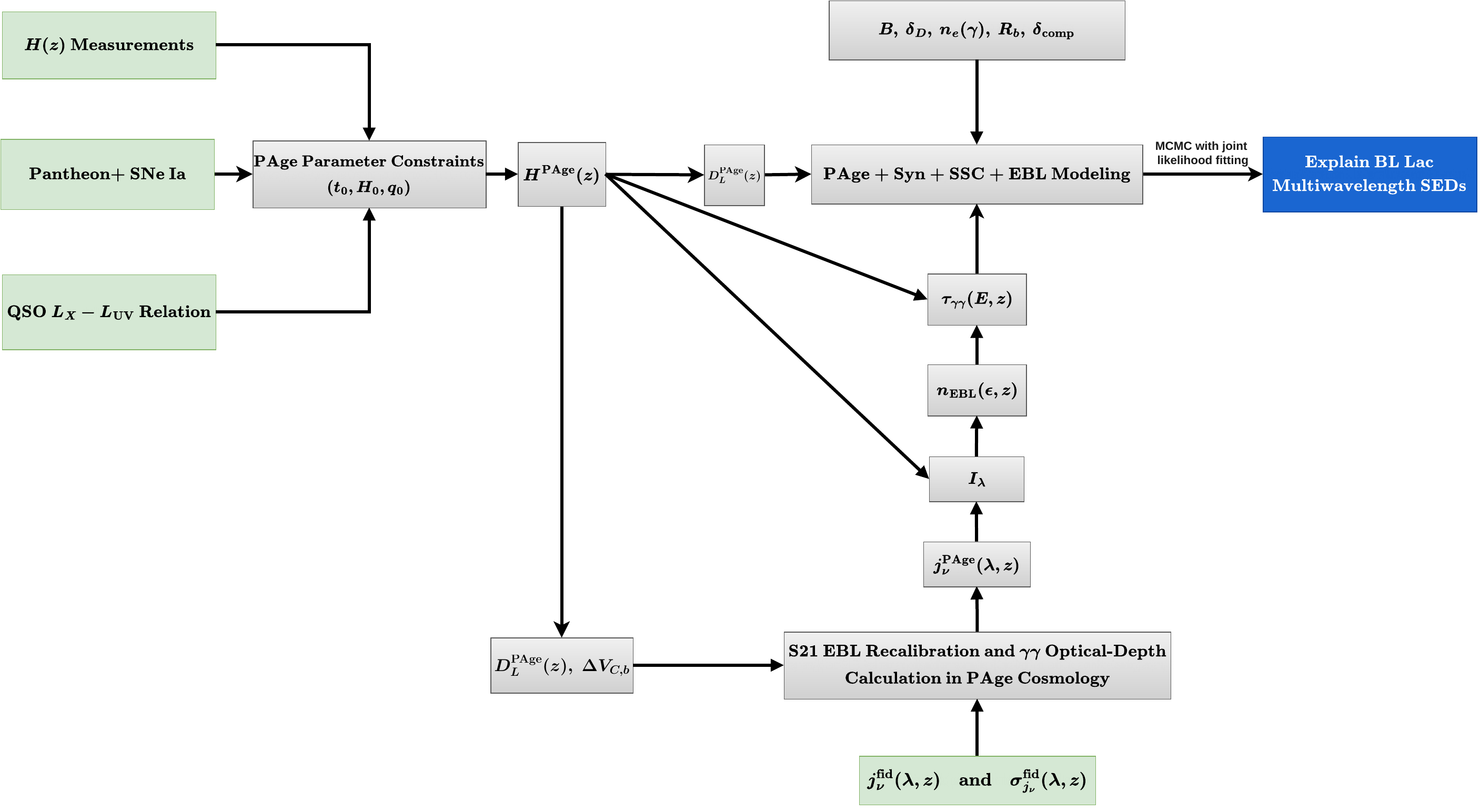}
		\caption[]{
Workflow for modeling the multiwavelength SEDs of BL Lacs within the PAge framework.
Green blocks represent external observational inputs, while gray blocks indicate intermediate steps: constraining the PAge parameters, calculating cosmological geometric quantities, recalibrating the S21 EBL, and calculating the $\gamma\gamma$ optical depth.
The blue block represents the final objective: explaining the multiwavelength SEDs of BL Lacs through MCMC fitting using a joint likelihood.
}
		\label{fig:technical_route}
	\end{figure}

Figure~\ref{fig:technical_route} outlines how cosmological observations constrain the PAge parameters and determine the corresponding cosmological quantities. 
We combine $H(z)$ measurements, Pantheon+ Type Ia supernova data, and the quasar $L_X$--$L_{\rm UV}$ relation to constrain the PAge parameters $\bm{\theta}_{\rm PAge}=(t_0,H_0,q_0)$. 
These probes provide expansion-rate measurements, supernova distances, and quasar distances extending to higher redshifts, respectively. Together, they place complementary constraints on the cosmic expansion history. 
Using the inferred PAge parameters $\bm{\theta}_{\rm PAge}$, we calculate $H(z)$, $D_L^{\rm PAge}(z)$, and the comoving volume increment $\Delta V_{C,b}$ for the $b$th redshift bin. 
These quantities are used in the subsequent SED modeling and EBL calculations. 
Below, we describe how these three probes are used to constrain the PAge parameters.

(1) Hubble parameter $H(z)$ measurements.
We use 32 $H(z)$ measurements, treating 15 correlated measurements using their covariance matrix and the remaining 17 as independent~\cite{Wang2024,Moresco2020}.
Defining the dimensionless time as $x=\frac{t}{t_0}$, we obtain $H_0t=p_{\rm age}x$ from Eq.~\eqref{eq:page_parameters}.
Substituting this relation into Eq.~\eqref{eq:page_Ht} yields the dimensionless PAge expansion rate:
\begin{equation}
	E_{\rm PAge}(x)
	\equiv \frac{H^{\rm PAge}(t_0x)}{H_0}
	=
	1+\frac{2}{3p_{\rm age}}
	(1-\eta x)\left(\frac{1}{x}-1\right).
	\label{eq:page_E_x}
\end{equation}

The Hubble parameter is defined as $H(t)\equiv \frac{\mathrm{d}\ln a}{\mathrm{d}t}$, where $a$ is the cosmic scale factor.
In the PAge model, $\mathrm{d}t=t_0\mathrm{d}x$ gives $\frac{\mathrm{d}\ln a}{\mathrm{d}x}=p_{\rm age}E_{\rm PAge}(x)$.
Writing the scale factor as $a(x)$ and imposing the present-day normalization $a(1)=1$, we integrate the above equation from $1$ to $x$ to obtain 
\begin{equation}
	a(x)
	=
	x^{\frac{2}{3}}
	\exp\left[
	\frac{(x-1)(\eta x+3p_{\rm age}-\eta-2)}{3}
	\right].
	\label{eq:page_scale_factor}
\end{equation}
Using $1+z=[a(x)]^{-1}$ then gives the relation between redshift $z$ and $x$:
\begin{equation}
	1+z
	=
	x^{-\frac{2}{3}}
	\exp\left[
	-\frac{(x-1)(\eta x+3p_{\rm age}-\eta-2)}{3}
	\right].
	\label{eq:page_z_x}
\end{equation}
For a given $(t_0,H_0,q_0)$, we first determine $p_{\rm age}$ and $\eta$ from Eq.~\eqref{eq:page_parameters} and then numerically solve Eq.~\eqref{eq:page_z_x} at the observed $z$ to obtain $x(z)$.
Substituting into Eq.~\eqref{eq:page_E_x} gives
\begin{equation}
	H^{\rm PAge}(z)
	=
	H_0\left[
	1+\frac{2}{3p_{\rm age}}
	\bigl(1-\eta x(z)\bigr)
	\left(\frac{1}{x(z)}-1\right)
	\right].
	\label{eq:page_H_z}
\end{equation}
As shown in Fig.~\ref{fig:technical_route}, this calculation can be summarized as
\begin{equation}
	(t_0,H_0,q_0)
	\longrightarrow x(z)
	\longrightarrow H^{\rm PAge}(z).
	\label{eq:Hz_page_chain}
\end{equation}
We construct the $H(z)$ likelihood for $\bm{\theta}_{\rm PAge}$ by comparing the model prediction $H^{\rm PAge}(z)$ with the measurements $H_{\rm obs}(z)$, accounting for their uncertainties and covariances.

(2) Pantheon+ Type Ia supernovae.
Following the redshift selection criteria in Ref.~\cite{Wang2024}, we exclude Pantheon+ data at $z<0.01$ to reduce the effects of peculiar velocities. We use 1,590 measurements spanning $0.01\leq z\leq2.2613$, together with the full covariance matrix accounting for both statistical and systematic uncertainties~\cite{Brout2022,Wang2024}. 
Type Ia supernovae serve as distance indicators, constraining the cosmic expansion history through the distance modulus–redshift relation. 
Assuming a spatially flat cosmology, we substitute $H^{\rm PAge}(z;t_0,H_0,q_0)$ into the luminosity-distance relation to obtain
\begin{equation}
		D_L^{\rm PAge}(z)
		=
		(1+z)c\int_0^z
		\frac{\mathrm{d}z'}{H^{\rm PAge}(z')}.
		\label{eq:sn_luminosity_distance}
	\end{equation}
Substituting the luminosity distance from Eq.~\eqref{eq:sn_luminosity_distance} into the definition of distance modulus gives
\begin{equation}
		\mu_{\rm th}(z)
		=
		5\log_{10}
		\left[
		\frac{D_L^{\rm PAge}(z)}{\mathrm{Mpc}}
		\right]+25.
		\label{eq:sn_distance_modulus}
	\end{equation}

The connection between the PAge parameters and supernova observations can therefore be summarized as
\[
	(t_0,H_0,q_0)
	\longrightarrow H^{\rm PAge}(z)
	\longrightarrow D_L^{\rm PAge}(z)
	\longrightarrow \mu_{\rm th}(z).
	\]
Comparing $\mu_{\rm th}$ with the observed distance modulus $\mu_{\rm obs}$ using the full covariance matrix constrains the PAge expansion history.

(3) The quasar $L_X$--$L_{\rm UV}$ relation.
To add high-redshift distance information, we use the quasar sample from Ref.~\cite{Lusso2020} and adopt the Type I luminosity relation used in Ref.~\cite{Wang2024}, which includes a redshift-evolution term:
\begin{equation}
		\log_{10}L_X
		=
		\beta+\gamma\log_{10}L_{\rm UV}
		+\alpha\ln(5+z),
		\label{eq:qso-luminosity}
	\end{equation}
where $L_X$ and $L_{\rm UV}$ are the monochromatic luminosities at rest-frame $2\,\mathrm{keV}$ and $2500\,\text{\AA}$, respectively, and $\beta$, $\gamma$, and $\alpha$ are the intercept, slope, and redshift-evolution coefficient, respectively.

Using the monochromatic flux definitions adopted for the sample, we express the corresponding monochromatic luminosities as 
\begin{equation}
		L_X=4\pi D_L^2F_X,
		\qquad
		L_{\rm UV}=4\pi D_L^2F_{\rm UV}.
		\label{eq:qso-luminosity-flux}
	\end{equation}
Substituting Eq.~\eqref{eq:qso-luminosity-flux} into Eq.~\eqref{eq:qso-luminosity} gives
\begin{equation}
		\begin{aligned}
			\log_{10}F_X^{\rm th}
			={}&
			\beta+\gamma\log_{10}F_{\rm UV}
			+\alpha\ln(5+z)
			\\
			&+(\gamma-1)\log_{10}(4\pi D_L^2).
		\end{aligned}
		\label{eq:qso-flux}
	\end{equation}

For a given set of PAge parameters $(t_0,H_0,q_0)$, the corresponding expansion history determines $D_L^{\rm PAge}(z)$. 
Given $D_L^{\rm PAge}(z)$, we use Eq.~\eqref{eq:qso-flux}, the observed quantities $(F_{\rm UV},z)$, and the luminosity-relation parameters $(\alpha,\beta,\gamma)$ to predict the X-ray flux $F_X^{\rm th}$.
We compare $F_X^{\rm th}$ with the observed flux $F_X$ to jointly constrain the cosmological parameters, the luminosity-relation parameters, and the intrinsic scatter.
Since the quasar sample extends to higher redshifts than the Type Ia supernova sample, it allows distance constraints to be extended to higher redshifts.
This calculation can be summarized as
\begin{equation}
		(t_0,H_0,q_0)
		\longrightarrow
		H^{\rm PAge}(z)
		\longrightarrow
		D_L^{\rm PAge}(z)
		\longrightarrow
		F_X^{\rm th}(F_{\rm UV},z).
	\end{equation}
As shown in Fig.~\ref{fig:technical_route}, the three probes constrain $H^{\rm PAge}(z)$  and $D_L^{\rm PAge}(z)$ over different redshift ranges and together constrain the PAge parameters $(t_0,H_0,q_0)$.

\subsection{Luminosity distances and comoving volumes in the PAge cosmology}
	\label{subsec:page-geometry} 
Using the joint constraints on $(t_0,H_0,q_0)$ from Sec.~\ref{subsec:page_constraints} and  $H^{\rm PAge}(z)$ calculated from Eq.~\eqref{eq:page_H_z}, we calculate luminosity distances and comoving volumes to ensure a consistent cosmological treatment of Syn+SSC emission and EBL absorption. 
The \allowbreak{}\texttt{PageCosmology}\allowbreak{} class in the \allowbreak{}\texttt{cosmoebl.\allowbreak{}cosmology.\allowbreak{}page}\allowbreak{} module can compute $H^{\rm PAge}(z)$, $D_L^{\rm PAge}(z)$, and $\Delta V_{C,b}$. 
In a spatially flat cosmology, the radial comoving distance is 
\begin{equation}
		D_C(z)
		=
		c\int_0^z
		\frac{\mathrm{d}z'}{H^{\rm PAge}(z')},
		\label{eq:page_dc}
	\end{equation}
For a spatially flat cosmological model, $D_L^{\rm PAge}(z)$ is related to $D_C(z)$ by
\begin{equation}
		D^{\rm PAge}_L(z)=(1+z)D_C(z).
		\label{eq:page_dl}
	\end{equation}
The full-sky comoving volume increment for the $b$th redshift bin $[z_{b,\rm low},z_{b,\rm high}]$ is
\begin{equation}
		\Delta V_{C,b}
		=
		\frac{4\pi}{3}
		\left[
		D_C^3(z_{b,\rm high})
		-
		D_C^3(z_{b,\rm low})
		\right].
		\label{eq:page_delta_vc}
	\end{equation}
These calculations can be summarized as
\begin{equation}
		(t_0,H_0,q_0)
		\longrightarrow H^{\rm PAge}(z)
		\longrightarrow D_C(z)
		\longrightarrow
		\left\{D^{\rm PAge}_L(z),\,\Delta V_{C,b}\right\}.
	\end{equation}
As shown in Fig.~\ref{fig:technical_route}, $H^{\rm PAge}(z)$, $D_L^{\rm PAge}(z)$, and $\Delta V_{C,b}$ are used in the subsequent Syn+SSC modeling, EBL evolution calculations, and $\gamma\gamma$ optical depth calculations.

\subsection{$D_L^{\rm PAge}(z)$ and intrinsic Syn+SSC emission model}
	\label{subsec:syn-ssc-branch}

Building on the one-zone Syn+SSC model described in Sec.~\ref{subsec:syn-ssc-branchline}, we incorporate $D_L^{\rm PAge}(z)$ to relate the intrinsic emission to the observed flux. 
As illustrated in Fig.~\ref{fig:technical_route}, the Syn and SSC emission from a BL Lac object at redshift $z$ is jointly determined by the emission-region parameters ($B$, $\delta_D$, and $R_b$) and the electron energy distribution $n_e(\gamma)$. 

Unlike the optically thin model adopted in the parameter response analysis, the model  used here incorporates SSA.
We enable SSA by setting \texttt{ssa=True} in \texttt{agnpy}. 
SSA primarily modifies the low-frequency, optically thick part of the spectrum. This  effect is included in the Syn component $F_{\rm syn}(E)$ rather than treated as a separate emission component. 
For a given redshift $z$, the calculation proceeds as 
\begin{equation}
	\left\{
	D^{\rm PAge}_L(z),\,B,\,\delta_D,\,n_e(\gamma),\,R_b
	\right\}
	\longrightarrow
	\left\{
	F_{\rm syn}(E),\,F_{\rm SSC}(E)
	\right\}.
	\end{equation}
The sum of these components forms the intrinsic SED before EBL absorption:
\begin{equation}
		F_{\rm int}(E)
		=
		F_{\rm syn}(E)+F_{\rm SSC}(E),
		\label{eq:syn-ssc-intrinsic-sed}
	\end{equation}
where $E$ is the photon energy in the observer's frame, $F_{\rm syn}(E)$ and $F_{\rm SSC}(E)$ denote the SED energy fluxes of the Syn and SSC components, respectively.

\subsection{S21 recalibration and EBL optical depth calculation in the PAge cosmology}
	\label{subsec:s21-page-ebl-branch}

Using $D_L^{\rm PAge}(z)$ and $\Delta V_{C,b}$ from Sec.~\ref{subsec:page-geometry}, we rescale the S21 comoving luminosity density and its observational uncertainties to the PAge cosmology. We then use these rescaled quantities together with $H^{\rm PAge}(z)$ to construct the EBL radiation field and calculate the $\gamma\gamma$ absorption optical depth.
As shown in Fig.~\ref{fig:technical_route}, the calculation proceeds as
\begin{equation}
		j_{\nu}^{\rm fid}(\lambda,z)
		\longrightarrow
		j_{\nu}^{\rm PAge}(\lambda,z)
		\longrightarrow
		I_{\lambda}
		\longrightarrow
		n_{\rm EBL}(\epsilon,z)
		\longrightarrow
		\tau_{\gamma\gamma}(E,z_s),
		\label{eq:s21-ebl-chain}
	\end{equation}
where $j_{\nu}^{\rm fid}$ and $j_{\nu}^{\rm PAge}$ are the comoving luminosity densities in the S21 reference and PAge cosmologies, respectively. $I_{\lambda}$ is the EBL spectral intensity. $n_{\rm EBL}(\epsilon,z)$ is the EBL target-photon number density at redshift $z$ and energy $\epsilon$, where $\epsilon$ is the local photon energy. 
	$z_s$ is the source redshift, and $z$ is the redshift at any point along the gamma-ray path from the source to the observer, with $0\leq z\leq z_s$.
The  $\tau_{\gamma\gamma}(E,z_s)$ is the absorption optical depth at observed energy $E$ and $z_s$.
Multiplying the intrinsic spectrum $F_{\rm int}(E)$ from Sec.~\ref{subsec:syn-ssc-branch} by the attenuation factor $e^{-\tau_{\gamma\gamma}(E,z_s)}$ gives the predicted observed spectrum including EBL absorption.

(1) Cosmological recalibration of the S21 comoving luminosity density. 
S21 adopts a spatially flat $\Lambda$CDM reference cosmology with $H_0^{\rm fid}=70\ \mathrm{km\ s^{-1}\ Mpc^{-1}}$, $\Omega_m^{\rm fid}=0.3$, and $\Omega_\Lambda^{\rm fid}=0.7$~\cite{SaldanaLopez2021}.
We recalibrate the S21 comoving luminosity density from this reference cosmology to the PAge cosmology.
The comoving spectral luminosity density $j_\nu$ is the emitted luminosity per unit comoving volume per unit frequency. 
The 
\allowbreak{}\texttt{s21\_\allowbreak{}fiducial}\allowbreak{} 
function in the \allowbreak{}\texttt{cosmoebl.\allowbreak{}cosmology.\allowbreak{}lcdm}\allowbreak{} module can construct the spatially flat $\Lambda$CDM cosmology adopted by S21.
The comoving luminosity density and its $1\sigma$ uncertainties used in the rescaling are taken from S21~\cite{SaldanaLopez2021}. The corresponding data tables are stored in \allowbreak{}\texttt{cosmoebl.\allowbreak{}data.\allowbreak{}s21}\allowbreak{}.
These observational uncertainties are rescaled along with the comoving luminosity density and subsequently propagated to the EBL radiation field and the $\gamma\gamma$ absorption optical depth.
For the $b$th S21 redshift bin \submissionrev{$[z_{b,\rm low},z_{b,\rm high}]$}, we define the central redshift as $z_b=\frac{z_{b,\rm low}+z_{b,\rm high}}{2}$.
The comoving luminosity density obtained by summing the luminosities of the galaxies in redshift bin $b$ has the basic form 
\begin{equation}
		j_{\nu}(\lambda,z_b)
		=
		\frac{\displaystyle\sum_{i\in b}L_{\nu,i}(\lambda)}
		{\Delta V_{C,b}},
		\label{eq:s21-jnu-definition}
	\end{equation}
where $z_b$ is the central redshift of bin $b$, and $L_{\nu,i}(\lambda)$ is the monochromatic luminosity of the $i$th galaxy at rest-frame wavelength $\lambda$.
We retain the original S21 sample and its completeness corrections.
We recalibrate only the luminosities and comoving volumes to account for the change from the S21 reference cosmology to the PAge cosmology.

For the same galaxy at redshift $z$, the rest-frame monochromatic luminosity satisfies
\begin{equation}
		L_{\nu}(\nu)
		=
		\frac{4\pi D_L^2(z)}{1+z}
		F_{\nu,\rm obs}\!\left(\frac{\nu}{1+z}\right),
		\qquad \nu=\frac{c}{\lambda},
		\label{eq:s21-luminosity-flux}
	\end{equation}
where $F_{\nu,\rm obs}$ is the flux density at the corresponding observed frequency $\nu$.
Since the observed flux density and redshift are independent of the adopted cosmology, the luminosities inferred under the two cosmologies satisfy 
\begin{equation}
		\frac{L_{\nu}^{\rm PAge}}{L_{\nu}^{\rm fid}}
		=
		\left[
		\frac{D_L^{\rm PAge}(z)}
		{D_L^{\rm fid}(z)}
		\right]^2.
		\label{eq:s21-luminosity-ratio}
	\end{equation}
We adopt the binned recalibration method of Ref.~\cite{Dominguez2024} to account for changes in luminosity distance and comoving volume when moving from the S21 reference cosmology to the PAge cosmology. 
 Combining Eqs.~\eqref{eq:s21-jnu-definition} and~\eqref{eq:s21-luminosity-ratio} gives
\begin{equation}
		\frac{j_{\nu}^{\rm PAge}(\lambda,z_b)}
		{j_{\nu}^{\rm fid}(\lambda,z_b)}
		=
		\left[
		\frac{D_L^{\rm PAge}(z_b)}
		{D_L^{\rm fid}(z_b)}
		\right]^2
		\frac{\Delta V_{C,b}^{\rm fid}}
		{\Delta V_{C,b}^{\rm PAge}}.
		\label{eq:s21-jnu-ratio}
	\end{equation}
We further define the dimensionless recalibration factor
\begin{equation}
		\mathcal S_b
		\equiv
		\left[
		\frac{D_L^{\rm PAge}(z_b)}
		{D_L^{\rm fid}(z_b)}
		\right]^2
		\frac{\Delta V_{C,b}^{\rm fid}}
		{\Delta V_{C,b}^{\rm PAge}},
		\label{eq:s21-rescaling-factor}
	\end{equation}
where the superscript ${\rm fid}$ denotes the S21 reference cosmology.

Using Eq.~\eqref{eq:s21-rescaling-factor}, we write Eq.~\eqref{eq:s21-jnu-ratio} as
\begin{equation}
		j_{\nu}^{\rm PAge}(\lambda,z_b)
		=
		\mathcal S_b\,j_{\nu}^{\rm fid}(\lambda,z_b).
		\label{eq:s21-jnu-page}
	\end{equation}
For a given set of PAge parameters, $\mathcal{S}_b$ is a fixed positive number, so the $1\sigma$ uncertainty in the S21 comoving luminosity density scales as
\begin{equation}
		\sigma_{j_{\nu}}^{\rm PAge}(\lambda,z_b)
		=
		\mathcal S_b\,
		\sigma_{j_{\nu}}^{\rm fid}(\lambda,z_b).
		\label{eq:s21-jnu-error-page}
	\end{equation}
This cosmological recalibration of the comoving luminosity density and its uncertainty can be performed with the \allowbreak{}\texttt{rescale\_\allowbreak{}to\_\allowbreak{}cosmology}\allowbreak{} function in \allowbreak{}\texttt{cosmoebl.\allowbreak{}ebl.\allowbreak{}luminosity\_\allowbreak{}density}\allowbreak{}.

(2) Calculation of the EBL spectral intensity in the PAge cosmology.
After recalibrating the comoving luminosity density, we calculate the comoving-normalized EBL spectral intensity $\lambda I_{\lambda}(\lambda,z_{\rm obs})$, where $\lambda$ is the wavelength measured by an observer at redshift $z_{\rm obs}$.
For radiation emitted at redshift $z$, the emitted wavelength corresponding to an observed wavelength $\lambda$ at redshift $z_{\rm obs}$ is 
\begin{equation}
		\lambda_{\rm em}
		=
		\lambda
		\frac{1+z_{\rm obs}}{1+z}.
		\label{eq:s21-emitted-wavelength}
	\end{equation}
The comoving luminosity density contributing to the EBL at observed wavelength $\lambda$ from redshift $z$ is therefore $j_\nu^{\rm PAge}(\lambda_{\rm em},z)$.

Taking the absolute value of the reciprocal of Eq.~\eqref{eq:page_z_t} gives the differential relation between cosmic time and redshift:
\begin{equation}
		\left|
		\frac{\mathrm{d}t}{\mathrm{d}z}
		\right|
		=
		\frac{1}
		{(1+z)H^{\rm PAge}(z)}.
		\label{eq:s21-page-dtdz}
	\end{equation}
The EBL spectral intensity at $z_{\rm obs}$ can then be written as
\begin{equation}
		\lambda I_\lambda(\lambda,z_{\rm obs})
		=
		\frac{c^2}{4\pi\lambda}
		\int_{z_{\rm obs}}^{z_{\max}}
		j_\nu^{\rm PAge}(\lambda_{\rm em},z)
		\left|
		\frac{\mathrm{d}t}{\mathrm{d}z}
		\right|
		\mathrm{d}z.
		\label{eq:s21-ebl-general}
	\end{equation}
Substituting Eqs.~\eqref{eq:s21-emitted-wavelength} and~\eqref{eq:s21-page-dtdz} gives
\begin{equation}
		\lambda I_{\lambda}(\lambda,z_{\rm obs})
		=
		\frac{c^2}{4\pi\lambda}
		\int_{z_{\rm obs}}^{z_{\max}}
		j_{\nu}^{\rm PAge}
		\left(
		\lambda\frac{1+z_{\rm obs}}{1+z},
		z
		\right)
		\frac{\mathrm{d}z}
		{(1+z)H^{\rm PAge}(z)},
		\label{eq:s21-page-evolving-ebl}
	\end{equation}
where $z$ denotes the emission redshift and serves as the integration variable. The EBL radiation field is evaluated at redshift $z_{\rm obs}$, and $z_{\max}$ is the upper redshift limit of the comoving luminosity density integral. 
We adopt $z_{\max}=6$, following S21 and the redshift coverage of the adopted luminosity-density tables~\cite{SaldanaLopez2021}.
The \allowbreak{}\texttt{ebl\_\allowbreak{}intensity}\allowbreak{}
function in the \allowbreak{}\texttt{cosmoebl.\allowbreak{}ebl.\allowbreak{}spectrum}\allowbreak{}
module can compute $\lambda I_{\lambda}(\lambda,z_{\rm obs})$
as given in Eq.~\eqref{eq:s21-page-evolving-ebl}.

(3) Calculation of the EBL photon field and $\gamma\gamma$ optical depth.
We first calculate $\lambda I_\lambda(\lambda,z)$ using Eq.~\eqref{eq:s21-page-evolving-ebl} and then convert it into the EBL photon number density used to calculate absorption via $\gamma\gamma\rightarrow e^{+}e^{-}$.
The EBL photon energy $\epsilon$ and wavelength $\lambda$ satisfy
\begin{equation}
		\epsilon=\frac{hc}{\lambda},
		\label{eq:s21-photon-energy}
	\end{equation}
where $h$ is Planck's constant and $c$ is the speed of light.
The corresponding proper photon number density per unit energy is
\begin{equation}
		n_{\rm EBL}(\epsilon,z)
		=
		\frac{4\pi(1+z)^3}{c\,\epsilon^2}
		\left.
		\lambda I_{\lambda}(\lambda,z)
		\right|_{\lambda=\frac{hc}{\epsilon}}.
		\label{eq:s21-photon-density}
	\end{equation}
The factor $(1+z)^3$ converts the comoving photon number density inferred from $\lambda I_{\lambda}(\lambda,z)$ into the proper photon number density at redshift $z$.
$n_{\rm EBL}(\epsilon,z)$ describes the EBL photon energy distribution at redshift $z$ and provides the target photon field for the $\gamma\gamma$ absorption calculation.

For a $\gamma$ ray with observed energy $E$, the local energy at redshift $z$ is
\begin{equation}
		E'=E(1+z).
		\label{eq:s21-gamma-energy}
	\end{equation}
We define the collision-angle variable
\begin{equation}
		\mu=1-\cos\theta,
		\label{eq:s21-collision-angle}
	\end{equation}
where $\theta$ is the angle between the propagation directions of the $\gamma$ ray and the EBL photon, so $0\leq\mu\leq2$.
The minimum EBL photon energy required for $\gamma\gamma\rightarrow e^{+}e^{-}$ is
\begin{equation}
		\epsilon_{\rm th}
		=
		\frac{2m_e^2c^4}{E'\mu},
		\label{eq:s21-pair-threshold}
	\end{equation}
where $m_e$ is the electron rest mass.

For $\epsilon\geq\epsilon_{\rm th}$, we define
\begin{equation}
		\beta
		=
		\sqrt{
			1-\frac{\epsilon_{\rm th}}{\epsilon}
		}.
		\label{eq:s21-beta}
	\end{equation}
The Breit--Wheeler cross section is then
\begin{equation}
		\begin{split}
			\sigma_{\gamma\gamma}(\beta)
			={}&
			\frac{3\sigma_T}{16}
			(1-\beta^2)
			\\
			&\times
			\left[
			(3-\beta^4)
			\ln\left(
			\frac{1+\beta}{1-\beta}
			\right)
			-
			2\beta(2-\beta^2)
			\right],
		\end{split}
		\label{eq:s21-breit-wheeler-cross-section}
	\end{equation}
where $\sigma_T$ is the Thomson cross section; for $\epsilon<\epsilon_{\rm th}$, $\sigma_{\gamma\gamma}=0$.

Thus, for a BL Lac at redshift $z_s$, the $\gamma\gamma$ optical depth
for a gamma ray traveling from the source to the observer and observed
at energy $E$ is 
\begin{equation}
		\begin{split}
			\tau_{\gamma\gamma}(E,z_s)
			={}&
			\int_0^{z_s}
			\frac{c\,\mathrm{d}z}
			{(1+z)H^{\rm PAge}(z)}
			\int_0^2
			\frac{\mu}{2}\,
			\mathrm{d}\mu
			\\
			&\times
			\int_{\epsilon_{\rm th}}^{\infty}
			n_{\rm EBL}(\epsilon,z)\,
			\sigma_{\gamma\gamma}(\beta)
			\,\mathrm{d}\epsilon ,
		\end{split}
		\label{eq:s21-page-gammagamma-opacity}
	\end{equation}
where $z_s$ is the source redshift and $z$ is the redshift along
the gamma-ray propagation path, with $0\leq z\leq z_s$.
The EBL photon number density $n_{\rm EBL}(\epsilon,z)$ and the local
gamma-ray energy $E'$ are given by
Eqs.~\eqref{eq:s21-photon-density}
and~\eqref{eq:s21-gamma-energy}, respectively.
The quantities $\epsilon_{\rm th}$, $\beta$, and $\sigma_{\gamma\gamma}$
are given by Eqs.~\eqref{eq:s21-pair-threshold},
\eqref{eq:s21-beta}, and~\eqref{eq:s21-breit-wheeler-cross-section}, respectively. 
$\tau_{\gamma\gamma}(E,z_s)$ can be calculated using the \allowbreak{}\texttt{optical\_\allowbreak{}depth}\allowbreak{} function in the \allowbreak{}\texttt{cosmoebl.\allowbreak{}ebl.\allowbreak{}opacity}\allowbreak{} module.

(4) Calculation of the Syn+SSC spectrum after EBL absorption.
After calculating $\tau_{\gamma\gamma}(E,z_s)$ using Eq.~\eqref{eq:s21-page-gammagamma-opacity}, we multiply the intrinsic Syn+SSC spectrum from Sec.~\ref{subsec:syn-ssc-branch} by  $\exp[-\tau_{\gamma\gamma}(E,z_s)]$  to obtain the model spectrum reaching the observer:
\begin{equation}
		F_{\rm model}(E)
		=
		F_{\rm int}(E)
		\exp
		\left[
		-\tau_{\gamma\gamma}(E,z_s)
		\right],
		\label{eq:s21-ebl-attenuated-sed}
	\end{equation}
where $ F_{\rm int}(E) = F_{\rm syn}(E) + F_{\rm SSC}(E). $ 
In Eq.~\eqref{eq:s21-ebl-attenuated-sed}, EBL absorption is treated as attenuation during propagation, without modifying the intrinsic Syn+SSC emission model.

As shown in Fig.~\ref{fig:technical_route}, these calculations combine PAge cosmology, intrinsic Syn+SSC emission, and EBL absorption within a consistent framework. The resulting model spectrum $F_{\rm model}(E)$ is used in the joint likelihood analysis.

\subsection{Joint likelihood, S21 uncertainty propagation, and posterior distribution construction}
	\label{subsec:joint-likelihood}
\submissionrev{The joint likelihood combines four datasets:
$H(z)$ measurements, Pantheon+ Type Ia supernova data,
quasar data, and the BL Lac multiwavelength SED.
The S21 comoving luminosity density is used to calculate
the EBL optical depth, and its uncertainties are propagated
to the model flux and included in the SED likelihood.} 
We use a common set of PAge parameters $(t_0,H_0,q_0)$ to calculate the model predictions for the observables and rescale the S21 comoving luminosity density. 
We define the full parameter vector as
\begin{equation}
		\bm{\Theta}
		=
		\left(
		\bm{\theta}_{\rm PAge},
		M_B,
		\bm{\theta}_{\rm QSO},
		\bm{\theta}_{\rm SSC},
		\delta_{\rm comp}
		\right),
		\label{eq:joint-parameter-vector}
	\end{equation}
where $M_B$ is the Type Ia supernova absolute magnitude. The quasar luminosity-relation parameters are
\begin{equation}
		\bm{\theta}_{\rm QSO}
		=
		(\delta_{\rm QSO},\beta,\gamma,\alpha).
	\end{equation}
The one-zone Syn+SSC parameters are
\begin{equation}
		\bm{\theta}_{\rm SSC}
		=
		\left(
		\log_{10}k,\,
		s,\,
		r,\,
		\log_{10}\gamma_0,\,
		\log_{10}\gamma_{\min},\,
		\log_{10}\gamma_{\max},\,
		\delta_D,\,
		\log_{10}B,\,
		\log_{10}R_b
		\right).
		\label{eq:joint-ssc-parameters}
	\end{equation}
	
Given the parameter vector $\bm{\Theta}$, we assume that the four datasets are conditionally independent and combine their individual likelihoods in a common parameter space. 

(1) Likelihood for the $H(z)$ measurements. 
Following the structure of the $H(z)$ dataset described in Sec.~\ref{subsec:page_constraints}, we define the residual for the $i$th of the 17 independent measurements as
\begin{equation}
		\Delta H_i
		=
		H_i^{\rm obs}
		-
		H^{\rm PAge}(z_i;t_0,H_0,q_0).
		\label{eq:joint-hubble-residual}
	\end{equation}
For the remaining 15 correlated measurements, we define the residual vector as
\begin{equation}
		\Delta\bm H
		=
		\bm H^{\rm obs}
		-
		\bm H^{\rm PAge}.
	\end{equation}
The log-likelihood of the $H(z)$ data is therefore
\begin{equation}
		\ln\mathcal L_H
		=
		-\frac{1}{2}
		\left[
		\sum_{i=1}^{17}
		\frac{\Delta H_i^2}{\sigma_{H,i}^2}
		+
		\Delta\bm H^{\mathsf T}
		\bm C_H^{-1}
		\Delta\bm H
		\right]
		+\mathrm{const},
		\label{eq:joint-hubble-likelihood}
	\end{equation}
where $\sigma_{H,i}$ is the observational uncertainty of the $i$th independent measurement, and $\bm{C}_H$ is the covariance matrix of the 15 correlated $H(z)$ measurements.
The log-likelihood in Eq.~\eqref{eq:joint-hubble-likelihood} can be calculated with the \allowbreak{}\texttt{cosmoebl.\allowbreak{}likelihood.\allowbreak{}hz}\allowbreak{} module.

(2) Likelihood for the Pantheon+ Type Ia supernovae.
The predicted distance modulus $\mu_i^{\rm th}$ for the $i$th Type Ia supernova in the Pantheon+ sample is calculated from Eq.~\eqref{eq:sn_distance_modulus}.
For the $i$th supernova, the observed distance modulus is
\begin{equation}
		\mu_i^{\rm obs}
		=
		m_{B,i}^{\rm corr}
		-
		M_B,
		\label{eq:joint-sn-observed-mu}
	\end{equation}
where $m_{B,i}^{\rm corr}$ is the corrected $B$-band apparent magnitude of the $i$th Type Ia supernova, and $M_B$ is the $B$-band absolute magnitude of Type Ia supernovae.
We further define the distance-modulus residual vector
\begin{equation}
		\Delta\bm{\mu}
		=
		\bm{\mu}^{\rm obs}
		-
		\bm{\mu}^{\rm th},
		\label{eq:joint-sn-residual}
	\end{equation}
and denote by $\bm C_{\rm SN}$ the full covariance matrix including both statistical and systematic uncertainties. 
The log-likelihood of the Pantheon+ Type Ia supernova data is then
\begin{equation}
		\ln\mathcal L_{\rm SN}
		=
		-\frac{1}{2}
		\Delta\bm{\mu}^{\mathsf T}
		\bm C_{\rm SN}^{-1}
		\Delta\bm{\mu}
		+
		\mathrm{const}.
		\label{eq:joint-sn-likelihood}
	\end{equation}
The log-likelihood in Eq.~\eqref{eq:joint-sn-likelihood} can be calculated with the \allowbreak{}\texttt{cosmoebl.\allowbreak{}likelihood.\allowbreak{}sn}\allowbreak{} module.

(3) Likelihood for the quasar $L_X$--$L_{\rm UV}$ relation.
For the $i$th quasar, the predicted X-ray flux $F_{X,i}^{\rm th}$ is given by Eq.~\eqref{eq:qso-flux}.
We define the residual between the observation and model prediction as
\begin{equation}
		\Delta_{Q,i}
		=
		\log_{10}F_{X,i}^{\rm obs}
		-
		\log_{10}F_{X,i}^{\rm th}.
		\label{eq:joint-qso-residual}
	\end{equation}
Its total variance is
\begin{equation}
		s_{Q,i}^2
		=
		\delta_{\rm QSO}^2
		+
		\sigma_{\log F_X,i}^2
		+
		\gamma^2
		\sigma_{\log F_{\rm UV},i}^2,
		\label{eq:joint-qso-variance}
	\end{equation}
where $\delta_{\rm QSO}$ is the intrinsic scatter of the $L_X$--$L_{\rm UV}$ relation.
With the D'Agostini likelihood \cite{DAgostini2005}, the quasar log-likelihood can be written as
\begin{equation}
		\ln\mathcal L_{\rm QSO}
		=
		-\frac{1}{2}
		\sum_i
		\left[
		\frac{\Delta_{Q,i}^2}{s_{Q,i}^2}
		+
		\ln\left(2\pi s_{Q,i}^2\right)
		\right].
		\label{eq:joint-qso-likelihood}
	\end{equation}
The log-likelihood in Eq.~\eqref{eq:joint-qso-likelihood} can be calculated with the \allowbreak{}\texttt{cosmoebl.\allowbreak{}likelihood.\allowbreak{}qso}\allowbreak{} module.

(4) Likelihood for the BL Lac multiwavelength SED.
To approximate the effect of uncertainties in the S21 completeness correction on $\tau_{\gamma\gamma}(E,z_s)$, we adopt an optical-depth scaling approach~\cite{Ackermann2012,HESS2013,MAGIC2016,Abdollahi2018,MAGIC2019,Biasuzzi2019} and introduce a dimensionless amplitude parameter $A_{\rm comp}$, defined as
\begin{equation}
		A_{\rm comp}
		=
		1+\delta_{\rm comp},
		\label{eq:joint-comp-amplitude}
	\end{equation}
where $\delta_{\rm comp}$ describes the overall amplitude shift relative to the $A_{\rm comp}=1$ baseline,  with $\delta_{\rm comp}=0$ leaving the baseline optical depth unchanged.

The corrected effective optical depth and its uncertainty are
\begin{equation}
		\tau_{\rm eff}
		=
		A_{\rm comp}\,
		\tau_{\gamma\gamma},
		\qquad
		\sigma_{\tau,\rm eff}
		=
		|A_{\rm comp}|\,
		\sigma_\tau.
		\label{eq:joint-effective-tau}
	\end{equation}
The model spectrum after EBL absorption satisfies
\begin{equation}
	F_{\rm model}=F_{\rm int}\exp(-\tau_{\rm eff}).
	\label{eq:joint-attenuated-spectrum}
\end{equation}
Equation~\eqref{eq:joint-attenuated-spectrum} can be evaluated using the \allowbreak{}\texttt{apply\_\allowbreak{}attenuation}\allowbreak{} function in the \allowbreak{}\texttt{cosmoebl.\allowbreak{}sed.\allowbreak{}model}\allowbreak{} module.

Holding the intrinsic spectrum $F_{\rm int}$ fixed, we Taylor-expand the model spectrum $F_{\rm model}$ in perturbations of $\tau_{\rm eff}$.
For sufficiently small perturbations in the optical depth, second- and higher-order terms can be neglected. 
We therefore use first-order error propagation to estimate the resulting uncertainty in the model flux. 
Under this approximation, the S21 uncertainty propagated to the model flux at the $i$th SED point is 
\begin{equation}
		\sigma_{F,\rm S21,i}^{2}
		=
		\left(
		\frac{\partial F_{\rm model}}
		{\partial \tau_{\rm eff}}
		\right)_i^2
		\sigma_{\tau,\rm eff,i}^{2}.
		\label{eq:joint-s21-error-propagation}
	\end{equation}
Taking the partial derivative with respect to $\tau_{\rm eff}$ gives
\begin{equation}
		\frac{\partial F_{\rm model}}
		{\partial \tau_{\rm eff}}
		=
		-F_{\rm model}.
 \label{eq:joint-flux-tau-derivative}
	\end{equation}
Substituting Eq.~\eqref{eq:joint-flux-tau-derivative} into Eq.~\eqref{eq:joint-s21-error-propagation} and taking the square root gives
	\begin{equation}
		\sigma_{F,\rm S21,i}
		=
		F_{\rm model,i}\,
		\sigma_{\tau,\rm eff,i}.
		\label{eq:joint-s21-flux-error}
	\end{equation}

The SED observational uncertainty $\sigma_{{\rm obs},i}$ arises from BL Lac flux measurements, while $\sigma_{F,\rm S21,i}$ represents the uncertainty in the model flux propagated from the S21 comoving luminosity density.
Since $\sigma_{{\rm obs},i}$ and $\sigma_{F,\rm S21,i}$ arise from different observational datasets and processing procedures, we treat the corresponding errors as approximately independent at fixed model parameters.
Under this assumption, the total variance of the $i$th BL Lac SED point is

\begin{equation}
		s_i^2
		=
		\sigma_{{\rm obs},i}^2
		+
		F_{{\rm model},i}^2
		\sigma_{\tau,\rm eff,i}^2.
		\label{eq:joint-sed-total-variance}
	\end{equation}
The log-likelihood of the BL Lac multiwavelength SED is then
\begin{equation}
		\ln\mathcal L_{\rm SED}
		=
		-\frac{1}{2}
		\sum_i
		\left[
		\frac{
			\left(
			F_i^{\rm obs}
			-
			F_{{\rm model},i}
			\right)^2
		}{
			s_i^2
		}
		+
		\ln
		\left(
		2\pi s_i^2
		\right)
		\right].
		\label{eq:joint-sed-likelihood}
	\end{equation}
The log-likelihood in Eq.~\eqref{eq:joint-sed-likelihood} can be calculated with the \allowbreak{}\texttt{cosmoebl.\allowbreak{}likelihood.\allowbreak{}sed}\allowbreak{} module.

(5) Joint likelihood and posterior distribution.
Given the model parameters $\bm{\Theta}$, we assume that the four datasets are  conditionally independent. Their joint likelihood is therefore the product of the individual likelihoods. 
Taking the logarithm of the joint likelihood and summing the individual log-likelihoods in Eqs.~\eqref{eq:joint-hubble-likelihood}, \eqref{eq:joint-sn-likelihood}, \eqref{eq:joint-qso-likelihood}, and~\eqref{eq:joint-sed-likelihood} gives
\begin{equation}
		\ln\mathcal L_{\rm joint}
		=
		\ln\mathcal L_H
		+
		\ln\mathcal L_{\rm SN}
		+
		\ln\mathcal L_{\rm QSO}
		+
		\ln\mathcal L_{\rm SED}.
		\label{eq:joint-log-likelihood}
	\end{equation}
The joint log-likelihood in Eq.~\eqref{eq:joint-log-likelihood} can be calculated with the \allowbreak{}\texttt{cosmoebl.\allowbreak{}likelihood.\allowbreak{}base}\allowbreak{} module.
Let $\pi(\bm{\Theta})$ be the prior probability density of the full parameter vector $\bm{\Theta}$.
By Bayes' theorem, the joint posterior probability density satisfies
\begin{equation}
		P(\bm\Theta\mid\bm d)
		\propto
		\mathcal L_{\rm joint}(\bm\Theta)
		\pi(\bm\Theta),
		\label{eq:joint-posterior}
	\end{equation}
where $\bm{d}$ represents all observational data.
The target log-posterior density for the subsequent MCMC sampling is therefore
\begin{equation}
		\ln P(\bm\Theta\mid\bm d)
		=
		\ln\mathcal L_{\rm joint}
		+
		\ln\pi(\bm\Theta)
		+
		\mathrm{const}.
		\label{eq:joint-log-posterior}
	\end{equation}
If parameter values fall outside the specified prior ranges, we set their prior probability density to zero and reject them during sampling. 

\section{Model application}
	\label{sec4}

We apply the joint PAge+SED+EBL model to fit the multiwavelength SEDs of high-redshift BL Lac objects. We compare fits with the parameters associated with $D_L^{\rm PAge}(z)$ either fixed or allowed to vary, assessing their effects on SED fit quality and parameter estimates.

\subsection{Setting the prior ranges}
	\label{subsec:prior_setting}

We adopt prior ranges based on previous studies, as listed in Table~\ref{tab:joint_parameters}.
The priors for the PAge, Type Ia supernova, and quasar parameters follow those adopted in Ref.~\cite{Wang2024}.
For the one-zone leptonic Syn+SSC model, the priors are primarily based on the parameter distributions obtained by fitting the broadband SEDs of a large BL Lac sample~\cite{Xiao2025}. 
We moderately broaden these prior ranges to allow greater flexibility in fitting and reduce the influence of overly restrictive bounds on parameter estimates.
These prior ranges and initial parameter values can be loaded from
configuration files and managed using the
\allowbreak{}\texttt{load\_\allowbreak{}priors}\allowbreak{} function
and \allowbreak{}\texttt{PriorSet}\allowbreak{} class in the
\allowbreak{}\texttt{cosmoebl.\allowbreak{}inference.\allowbreak{}priors}\allowbreak{}
module.

For the S21 EBL optical-depth correction parameter $\delta_{\rm comp}$ defined above, we adopt the prior range $[-0.9,0.9]$. 
This range allows the effective EBL optical depth to deviate from its baseline value by up to $90\%$ in either direction. 
To ensure a non-negative effective optical depth, we require
\begin{equation}
	\tau_{\rm eff}
	=
	(1+\delta_{\rm comp})\tau_{\gamma\gamma}
	\geq 0.
	\label{eq:effective-optical-depth}
\end{equation}
This condition implies $\delta_{\rm comp}\geq-1$, with $\delta_{\rm comp}=-1$ corresponding to the limit of no EBL absorption ($\tau_{\rm eff}=0$).
The adopted prior range \submissionrev{$[-0.9,0.9]$} satisfies this physical constraint. 
Preliminary fits further indicate that this range covers the fitting intervals required for most sources.

\begin{table}[htbp]
		\centering
		\caption[]{
Initial parameter values and adopted prior ranges for the joint PAge+SED+EBL model.
}
		\label{tab:joint_parameters}
		\scriptsize
		\renewcommand{\arraystretch}{1.15}
		\begin{tabularx}{\textwidth}{
				>{\centering\arraybackslash}p{2.7cm}
				>{\centering\arraybackslash}X
				>{\centering\arraybackslash}p{1.2cm}
				>{\centering\arraybackslash}p{2.0cm}
				>{\centering\arraybackslash}p{1.6cm}}
			\toprule Parameter&Physical quantity (unit)&Initial value&Adopted prior range&Reference\\
			\midrule

$t_0$&Cosmic age ($\mathrm{Gyr}$)&13.72&$[11.5,15.5]$&\cite{Wang2024}\\

$H_0$&Hubble constant ($\mathrm{km\,s^{-1}\,Mpc^{-1}}$)&69.1&$[50,90]$&\cite{Wang2024}\\

$q_0$&Present-day deceleration parameter&$-0.471$&$[-1.2,0.5]$&\cite{Wang2024}\\

$M_B$&Type Ia supernova absolute $B$-band magnitude&$-19.377$&$[-20.2,-18.6]$&\cite{Wang2024}\\

$\delta_{\rm QSO}$&Intrinsic scatter of the quasar luminosity relation&0.2248&$[0.01,0.50]$&\cite{Wang2024}\\

$\beta$&Quasar luminosity-relation intercept&7.68&$[4,15]$&\cite{Wang2024}\\

$\gamma$&Slope of the $L_X$--$L_{\rm UV}$ relation&0.579&$[0.40,0.80]$&\cite{Wang2024}\\

$\alpha$&Quasar redshift-evolution parameter&0.672&$[-1,3]$&\cite{Wang2024}\\

$\log_{10}(k)$&Electron-spectrum normalization ($\mathrm{cm^{-3}}$)&$-5.885$&$[-14,4]$&\cite{Xiao2025}\\

$s$&Low-energy electron spectral index&2.558&$[1,5]$&\cite{Xiao2025}\\

$r$&High-energy electron spectral curvature&0.645&$[0.01,2.0]$&\cite{Xiao2025}\\

$\log_{10}\gamma_0$&Electron-spectrum transition Lorentz factor&4.253&$[2,7]$&\cite{Xiao2025}\\

$\log_{10}\gamma_{\min}$&Minimum electron Lorentz factor&1.631&$[0,4]$&\cite{Xiao2025}\\

$\log_{10}\gamma_{\max}$&Maximum electron Lorentz factor&7.295&$[4,8.5]$&\cite{Xiao2025}\\

$\delta_D$&Doppler factor&29.005&$[5,80]$&\cite{Xiao2025}\\

$\log_{10}(B)$&Magnetic field strength ($\mathrm{G}$)&$-0.584$&$[-4,1]$&\cite{Xiao2025}\\

$\log_{10}(R_b)$&Emission-region radius ($\mathrm{cm}$)&16.7&$[14,20]$&\cite{Xiao2025}\\

$\delta_{\rm comp}$&EBL optical-depth correction parameter&0&$[-0.9,0.9]$&---\\

\bottomrule
		\end{tabularx}
	\end{table}

\subsection{Collection and preparation of redshift and multiwavelength SED for BL Lacs}
	\label{subsec:sed_data_preparation}

We use Firmamento~\cite{Tripathi2024} to search for redshift information on the 1,825 BL Lacs in the FL16Y catalog~\cite{Ballet2026}.
For sources with no redshift information in Firmamento, we manually search NED, SIMBAD~\cite{NED,Wenger2000}, and the relevant literature.
	A source may have multiple candidate redshifts. 
	In such cases, we prioritize spectroscopic redshifts supported by reliable spectral-line identifications and clearly documented in the literature.
We record the adopted redshift and its reference for each source.

Then we retrieve multiwavelength SED data for these sources through Firmamento~\cite{Tripathi2024}.
The platform integrates blazar data from public catalogs, providing SEDs spanning the radio to $\gamma$-ray bands.
We inspect the wavelength coverage of each source and retain only those with relatively complete observational coverage from radio to $\gamma$-ray wavelengths. 
	We combine repeated low-energy measurements ($E<100\,\mathrm{MeV}$) using an inverse-variance-weighted mean. 	
	For high-energy $\gamma$ rays ($E\geq100\ \mathrm{MeV}$), we directly use the Fermi-LAT measurements from the FL16Y catalog~\cite{Ballet2026}.
The catalog is based on observations collected over a long period. 
The reported energy fluxes and spectral parameters characterize each source’s average emission state over this period.
We therefore do not further combine Fermi-LAT measurements from different epochs. 
We use the \allowbreak{}\texttt{cosmoebl.\allowbreak{}io.\allowbreak{}sed\_\allowbreak{}preparation}\allowbreak{} module to load the SED data and combine repeated low-energy measurements.

Given our focus on high-redshift BL Lac objects, we retain only sources with $z>1.4$.
This threshold is motivated by the redshift division used in Ref.~\cite{Wang2024} for the quasar sample.
Applying the redshift and multiwavelength coverage criteria yields a sample of 332 high-redshift BL Lac objects for subsequent analysis.
The compiled redshifts are provided in \texttt{high-red-shift-332.xlsx}, as described in  Sec.~\ref{sec:data_availability}.

\subsection{Automatic optimization of initial parameter values}
\label{subsec:initial_parameter_optimization}

Appropriate initial parameter values allow MCMC sampling to start in regions that satisfy the prior constraints and have relatively high posterior probability density. 
This may reduce the number of iterations needed to reach stable sampling and improve computational efficiency.
The joint PAge+SED+EBL model has 18 free parameters, and BL Lac objects exhibit diverse SED shapes. 
Consequently, a single manually chosen set of initial parameter values is unlikely to suit all sources.
Manually adjusting multiple coupled parameters for each source is also time-consuming.
Before MCMC sampling, we use the Nelder--Mead algorithm~\cite{NelderMead1965} to optimize the initial parameter values.
This optimization searches for parameter combinations that satisfy the physical constraints and yield high SED likelihoods.
We implement this optimization using \texttt{scipy.optimize.minimize} with \texttt{method='Nelder-Mead'}. 
We use \texttt{emcee} to sample the posterior distribution.

\subsection{Fitting schemes with fixed and free PAge parameters}
\label{subsec:analysis_strategy}

Both fitting schemes use the same SED data, Syn+SSC emission model, and EBL treatment but differ in their free parameters and observational constraints. The two schemes are described below:

\noindent\textbf{Scheme 1 (S1): SED fitting with fixed PAge parameters.}
We fix the PAge, Type Ia supernova, and quasar parameters at the initial reference values listed in Table~\ref{tab:joint_parameters}. 
We then fit each of the 332 BL Lacs, sampling only its Syn+SSC parameters and $\delta_{\rm comp}$.
This scheme yields SED fitting results under a fixed PAge cosmological background, which serve as the baseline for the subsequent joint analysis. The results are presented in Table~\ref{tab:scheme_1_sed_fit}.

\noindent\textbf{Scheme 2 (S2): Full joint fitting with free PAge parameters.}
In S2, we also allow the PAge, Type Ia supernova, and quasar parameters to vary. We sample them jointly with the Syn+SSC parameters and $\delta_{\rm comp}$.
The joint log-likelihood in Eq.~\eqref{eq:joint-log-likelihood} includes constraints from $H(z)$ measurements, Type Ia supernovae, quasars, and the BL Lac multiwavelength SED.
The results are listed in Table~\ref{tab:scheme3_sed_fit}.

\begin{turnpage}

\begin{table}[p]
			\centering
			\caption[]{
SED fitting results for 332 BL Lac objects under S1.
}
			\label{tab:scheme_1_sed_fit}

\setlength{\tabcolsep}{3.2pt}
			\renewcommand{\arraystretch}{1.15}

\resizebox{\linewidth}{!}{
				\begin{tabular}{lrrrrrrrrrrrrrrr}
					\toprule Source Name&$\log_{10} k$&$s$&$r$&$\log_{10}\gamma_{\mathrm{0}}$&$\log_{10}\gamma_{\min}$&$\log_{10}\gamma_{\max}$&$\delta_{\mathrm{D}}$&$\log_{10}B$&$\log_{10}R_b$&$\delta_{\rm comp}$&$N_{\mathrm{SED}}$&$\nu_{\mathrm{SED}}$&$\chi^{2}_{\mathrm{SED,MAP}}$&$\chi^{2}_{\nu,\mathrm{SED,MAP}}$&$\mathrm{BIC}_{\mathrm{SED,MAP}}$\\

\midrule

FL16Y J0000.0+3145&-6.31&2.87&0.33&4.41&3.34&8.47&29.04&-0.63&16.45&-0.85&56&46&1409.77&30.65&-1892.02\\

FL16Y J0001.2-0747&-8.50&1.91&0.01&3.88&2.73&5.53&40.02&-4.00&19.43&0.49&74&64&1611.48&25.18&-3059.78\\

FL16Y J0003.2-5248&-7.25&2.67&0.01&4.91&3.21&5.65&51.18&-0.87&16.22&-0.90&87&77&2217.67&28.80&-3196.03\\

$\ldots$&$\ldots$&$\ldots$&$\ldots$&$\ldots$&$\ldots$&$\ldots$&$\ldots$&$\ldots$&$\ldots$&$\ldots$&$\ldots$&$\ldots$&$\ldots$&$\ldots$&$\ldots$\\

\bottomrule
				\end{tabular}
			}

\parbox{\linewidth}{
				\footnotesize 

Note: Results for only the first three sources are shown here, with the complete results provided in \texttt{table4.xlsx} (see Sec.~\ref{sec:data_availability} for access details).
In S1, each source is fitted with 10 free parameters: nine Syn+SSC parameters and $\delta_{\rm comp}$. 
Here, $N_{\mathrm{SED}}$ is the number of observational data points included in the SED likelihood. 
In S1, the degrees of freedom are defined as $\nu_{\rm SED}=N_{\mathrm{SED}}-10$.
The normalized SED chi-square is defined as $\chi^{2}_{\nu,\mathrm{SED,MAP}}=\chi^{2}_{\mathrm{SED,MAP}}/\nu_{\rm SED}$.
The BIC-based SED diagnostic $\mathrm{BIC}_{\rm SED,MAP}$ is defined in Eq.~\eqref{eq:sed-bic-map-diagnostic} and evaluated at the maximum a posteriori (MAP) parameter values.
}

\end{table}

\end{turnpage}

\begin{turnpage}

\begin{table}[p]
			\centering
			\caption[]{
SED fitting results for 332 BL Lac objects under S2.
}
			\label{tab:scheme3_sed_fit}

\setlength{\tabcolsep}{2.5pt}
			\renewcommand{\arraystretch}{1.15}

\resizebox{\linewidth}{!}{
				\begin{tabular}{l*{23}{r}}
					\toprule
					\multicolumn{1}{c}{Source Name}
					& \multicolumn{8}{c}{PAge and cosmology--quasar parameters}
					& \multicolumn{10}{c}{Syn+SSC and EBL parameters}
					& \multicolumn{5}{c}{SED-only fit diagnostics} \\
					\cmidrule(lr){2-9}
					\cmidrule(lr){10-19}
					\cmidrule(lr){20-24}
					&$t_{0}$&$H_{0}$&$q_{0}$&$M_{B}$&$\delta_{\rm QSO}$&$\beta$&$\gamma$&$\alpha$&$\log_{10}k$&$s$&$r$&$\log_{10}\gamma_{\mathrm{0}}$&$\log_{10}\gamma_{\min}$&$\log_{10}\gamma_{\max}$&$\delta_{\mathrm{D}}$&$\log_{10}B$&$\log_{10}R_b$&$\delta_{\mathrm{comp}}$&$N_{\mathrm{SED}}$&$\nu_{\mathrm{SED}}$&$\chi^{2}_{\mathrm{SED,MAP}}$&$\chi^{2}_{\nu,\mathrm{SED,MAP}}$&$\mathrm{BIC}_{\mathrm{SED,MAP}}$\\
					\midrule

FL16Y J0000.0+3145&13.79&69.14&-0.47&-19.38&0.22&7.71&0.58&0.67&-6.30&2.87&0.33&4.40&3.33&8.47&29.00&-0.63&16.45&-0.78&56&46&1410.79&30.67&-1891.00\\

FL16Y J0001.2-0747&13.69&69.03&-0.47&-19.38&0.23&7.70&0.58&0.65&-7.92&2.20&0.18&4.00&3.06&5.43&34.51&-3.50&19.11&-0.16&74&64&2404.86&37.58&-2266.46\\

FL16Y J0003.2-5248&13.70&69.04&-0.47&-19.38&0.23&7.64&0.58&0.69&-7.25&2.67&0.01&4.91&3.21&5.64&50.97&-0.86&16.23&-0.90&87&77&2217.66&28.80&-3196.04\\

$\ldots$&$\ldots$&$\ldots$&$\ldots$&$\ldots$&$\ldots$&$\ldots$&$\ldots$&$\ldots$&$\ldots$&$\ldots$&$\ldots$&$\ldots$&$\ldots$&$\ldots$&$\ldots$&$\ldots$&$\ldots$&$\ldots$&$\ldots$&$\ldots$&$\ldots$&$\ldots$&$\ldots$\\

\bottomrule
				\end{tabular}
			}

\vspace{1.5mm}

\parbox{\linewidth}{
				\footnotesize 
				Note: The complete S2 parameter estimates for all 332 sources are provided in \texttt{table5.xlsx}, and the corresponding SED plots in \texttt{best\_fit\_sed\_images.zip} (see Sec.~\ref{sec:data_availability} for access details). 
In S2, the joint PAge+SED+EBL model contains 18 free parameters for each source.
The SED-only diagnostics follow the definitions in Table~\ref{tab:scheme_1_sed_fit}.
Parameter definitions are given in Tables~\ref{tab:joint_parameters} and~\ref{tab:scheme_1_sed_fit}.
}

\end{table}

\end{turnpage}

\section{Discussion and conclusions}
	\label{sec5}

We combine the degeneracy analysis and the high-redshift BL Lac fitting results to address the three questions raised in Sec.~\ref{sec1}.

\subsection{Why incorporate $D^{\rm PAge}_L(z)$ and $\delta_{\rm comp}$ into  BL Lac SED modeling?}
	\label{subsec:discussion_distance}

To address question (1) in Sec.~\ref{sec1}, we compare the effects of $D_L$ and the Syn+SSC parameters on the SED by varying one parameter at a time.
With all other model parameters fixed, varying $D_L$ mainly changes the overall observed flux through geometric dilution. The  $\nu_{\rm SSC,peak}$, $\nu_{\rm syn,peak}$, $\frac{\nu_{\rm SSC,peak}}{\nu_{\rm syn,peak}}$, and $\frac{F_{\rm SSC,peak}}{F_{\rm syn,peak}}$ remain nearly constant.
By contrast, $B$, $\delta_D$, $k$, and $R_b$ affect the peak frequencies, peak fluxes, and relative peak structure to varying degrees.
Thus, in these controlled tests, varying a single emission-region parameter cannot readily reproduce the full SED response to changes in $D_L$.

Moreover, the effects of $\delta_{\rm comp}$ on the SED span a different energy range from those of $D_L$ and the Syn+SSC parameters.
We combine the analysis in Sec.~\ref{subsec:sed-parameter-degeneracy} with independent visual tests of the LPPL model parameters. Within the parameter ranges examined, variations in $D_L$ and the Syn+SSC parameters can affect the SED across the full energy range. By contrast, the effects of $\delta_{\rm comp}$ are mainly concentrated at energies above approximately $10\,\mathrm{GeV}$.
Within the parameter range examined here, varying $\delta_{\rm comp}$ alone leaves the SED below $10\,\mathrm{GeV}$ nearly unchanged but alters the strength of EBL attenuation above this energy. The magnitude of this effect depends on the photon energy and the value of $\delta_{\rm comp}$.

The SED responses to changes in $D_L$ and $\delta_{\rm comp}$ differ from those caused by varying any single Syn+SSC parameter. 
However, coordinated changes in multiple emission-region parameters may still compensate for the changes in SED flux or shape induced by $D_L$ and $\delta_{\rm comp}$. 
Such compensation can lead to degeneracies and parameter shifts in joint fits. 
In S2, we therefore allow the parameters that determine $D_L^{\rm PAge}(z)$ to vary and fit them jointly with the Syn+SSC parameters and $\delta_{\rm comp}$. \referencerev{By comparing S1 and S2, we assess whether the SED parameter estimates and derived jet quantities exhibit systematic shifts.}

\subsection{\texorpdfstring{\textcolor{black}{Comparison of SED fits and inferred physical quantities between S1 and S2}}{Comparison of SED fits and inferred physical quantities between S1 and S2}}
\label{subsec:discussion_joint_constraint}

To address question (2) in Sec.~\ref{sec1}, we compare the fitting results from S1 and S2, as defined in Sec.~\ref{subsec:analysis_strategy}.
We assess the effects of allowing the PAge parameters to vary in \referencerev{two respects}:

(a) whether the quality of the  multiwavelength SED fits improves;

(b) whether the Syn+SSC parameter estimates and derived jet quantities exhibit systematic shifts between S1 and S2;

The results of these comparisons are presented below:

1. Comparison of fit quality: We compare the SED fit quality between S1 and S2 for each of the 332 sources.
For the $j$th source, we define the difference between the S1 and S2 SED chi-square values, evaluated at their respective MAP estimates, as
\begin{equation}
		\Delta\chi^{2}_{{\rm SED},j}
		=
		\chi^{2}_{{\rm SED,S2},j}
		-
		\chi^{2}_{{\rm SED,S1},j},
	\end{equation}
where $\chi^{2}_{\rm SED}$ measures the discrepancy between the predicted and observed SEDs, with smaller values indicating a better fit.

To compare the SED fit quality, we use a BIC-based SED diagnostic:
\begin{equation}
		\mathrm{BIC}_{\rm SED,MAP}
		=
		10\ln N_{\rm SED}
		-
		2\ln\mathcal{L}_{\rm SED}\submissionrev{,}
		\label{eq:sed-bic-map-diagnostic}
	\end{equation}
where $N_{\rm SED}$ is the number of fitted SED data points, 10 is the number of Syn+SSC and EBL parameters used in both schemes, and $\mathcal{L}_{\rm SED}$ is the value of the SED likelihood function evaluated at the corresponding MAP parameter estimates.
This quantity is used as a descriptive diagnostic of SED fit performance. For the same SED data and parameter count, a lower value indicates a higher $\mathcal{L}_{\rm SED}$. 
For the $j$th source, we define the BIC-based SED diagnostic difference as
\begin{equation}
		\Delta\mathrm{BIC}_{{\rm SED,MAP},j}
		=
		\mathrm{BIC}_{{\rm SED,MAP,S2},j}
		-
		\mathrm{BIC}_{{\rm SED,MAP,S1},j}.
		\label{eq:sed-bic-map-difference}
	\end{equation}
Thus, $\Delta\mathrm{BIC}_{{\rm SED,MAP},j}<0$ favors S2 in terms of $\mathcal{L}_{\rm SED}$ at the respective MAP estimates, whereas $\Delta\mathrm{BIC}_{{\rm SED,MAP},j}>0$ favors S1.

To assess model–data agreement relative to the observational uncertainties while accounting for the degrees of freedom, we define the reduced chi-square as
\begin{equation}
		\chi_{\nu,\rm SED}^{2}
		=
		\frac{\chi_{\rm SED}^{2}}{\nu_{\rm SED}},
	\end{equation}
where $\nu_{\rm SED}=N_{\rm SED}-10$ denotes the nominal number of degrees of freedom adopted specifically for the $\mathcal{L}_{\rm SED}$ in both S1 and S2.
In general, values of $\chi_{\nu,\rm SED}^{2}$ closer to 1 indicate better agreement between the model and observations.
To compare how close the reduced  chi-square values for the $j$th source under the two schemes are to 1, we define the difference between their absolute deviations from 1 as
\begin{equation}
		D_{\chi_\nu,j}
		=
		\left|
		\chi^{2}_{\nu,{\rm SED,S2},j}-1
		\right|
		-
		\left|
		\chi^{2}_{\nu,{\rm SED,S1},j}-1
		\right|,
	\end{equation}
where  $D_{\chi_\nu,j}<0$ means that the S2 value of $\chi_{\nu,\rm SED}^{2}$ is closer to 1, whereas $D_{\chi_\nu,j}>0$ means that the S1 value is closer to 1.

Under these definitions, negative values of $\Delta\mathrm{BIC}_{{\rm SED,MAP},j}$ and $D_{\chi_\nu,j}$ favor S2, positive values favor S1, and values near zero indicate similar performance.
Table~\ref{tab:scheme2_scheme3_fit_comparison} summarizes the full-sample comparison.
The sample medians of $D_{\chi_\nu,j}$ and  $\Delta\mathrm{BIC}_{{\rm SED,MAP},j}$ are $0.034$ and $1.51$, respectively.
Both medians are positive, indicating that S1 generally has  reduced chi-square values closer to 1 than S2 and a higher  $\mathcal{L}_{\rm SED}$ at the respective MAP estimates.
However, both $\widetilde{X}$ values are small and close to zero, suggesting broadly similar SED  fitting performance in S1 and S2.
For each statistic, $N(X_j<0)=7$, corresponding to $f(X_j<0)=2.11\%$. 
Thus, the BIC-based SED diagnostic favors S2 for only a small fraction of sources. In addition, only seven sources ($2.11\%$) have reduced chi-square values closer to 1 under S2 than under S1.
Overall, given the precision of the current data, S1 and S2 provide similar SED fit quality for this sample.

\begin{table}[htbp]
		\centering
		\caption[]{
Comparison of SED fitting performance between S1 and S2.
}
		\label{tab:scheme2_scheme3_fit_comparison}

\setlength{\tabcolsep}{8pt}
		\renewcommand{\arraystretch}{1.2}

\begin{tabular}{lccc}
			\toprule Statistic&$\widetilde{X}$&$N(X_j<0)$&$f(X_j<0)$\\
			\midrule

$D_{\chi_\nu,j}$&0.034&7&2.11\%\\

$\Delta\mathrm{BIC}_{{\rm SED,MAP},j}$&1.51&7&2.11\%\\

\bottomrule
		\end{tabular}

\vspace{1.5mm}

\parbox{\linewidth}{
			\footnotesize 
Note: $X_j$ denotes the corresponding statistic for the $j$th source, and $\widetilde{X}$ is its median across the 332 BL Lac objects. The quantities $N(X_j<0)$ and $f(X_j<0)$ are the number and fraction of sources with $X_j<0$, respectively.
}

\end{table}

2. Assessing systematic parameter shifts between S1 and S2: 
We compare the S1 and S2 parameter estimates for each of the 332 high-redshift BL Lac objects.
This comparison assesses whether allowing the PAge parameters to vary leads to systematic shifts in the Syn+SSC parameter estimates and derived jet quantities.
For the $j$th BL Lac and parameter $\theta$, we define the shift between S1 and S2 as
\begin{equation}
		\Delta\theta_j
		=
		\theta_{{\rm S2},j}
		-
		\theta_{{\rm S1},j},
	\end{equation}
where $j=1,2,\ldots,332$.
In addition to the PAge+SED+EBL parameters, we compare the physical jet quantities derived from these parameters.
These derived quantities include the magnetic energy density $U_B$, the electron energy density $U_e$, their ratio $\frac{U_e}{U_B}$, and the total electron number density $n_{e,\rm total}$.
We also compare the jet powers carried by the magnetic field, electrons, and protons ($P_B$, $P_e$, and $P_p$, respectively), and the total jet power $P_{\rm jet}$.
The $U_B$, $U_e$, and $n_{e,\rm total}$ are defined as
\begin{equation}
		U_B=\frac{B^2}{8\pi},
		\qquad
		U_e=m_ec^2
		\int_{\gamma_{\min}}^{\gamma_{\max}}
		\gamma n_e(\gamma)\,\mathrm{d}\gamma,
		\qquad
		n_{e,\rm total}
		=
		\int_{\gamma_{\min}}^{\gamma_{\max}}
		n_e(\gamma)\,\mathrm{d}\gamma,
	\end{equation}
where $n_e(\gamma)$ denotes the LPPL electron distribution  defined in Eq.~\eqref{eq:electron_distribution}.
Assuming one cold proton for each radiating electron, we define the proton energy density as
\begin{equation}
		U_p=m_pc^2 n_{e,\rm total}.
	\end{equation}
We define the magnetic, electron, and proton powers for one side of the jet as
\begin{equation}
		P_i=\pi R_b^2\Gamma^2\beta c\,U_i,
		\qquad i=B,e,p,
	\end{equation}
where we adopt $\Gamma=\delta_D$, with $\beta=\sqrt{1-\Gamma^{-2}}$. The  $P_{\rm jet}$ is
\begin{equation}
		P_{\rm jet}=P_B+P_e+P_p.
	\end{equation}
We also use $\frac{U_e}{U_B}$ to describe the relative electron and magnetic energy densities.
The jet quantities derived under S1 and S2 are provided in \texttt{table4.xlsx} and \texttt{table5.xlsx}, respectively, as described in Sec.~\ref{sec:data_availability}.

Because these quantities often span several orders of magnitude, we compare their logarithmic shifts between S1 and S2 for each source:
\begin{equation}
		\Delta\log_{10}X_j
		=
		\log_{10}X_{{\rm S2},j}
		-
		\log_{10}X_{{\rm S1},j}.
	\end{equation}
We use the median and $P_{16}$--$P_{84}$ interval of the distribution of $\Delta\log_{10}X_j$ across sources to assess whether freeing the PAge parameters leads to systematic shifts in the parameter estimates and derived jet quantities.
A median shift near zero and a $P_{16}$--$P_{84}$ interval spanning zero suggest no pronounced  systematic shift across the sample.

Table~\ref{tab:scheme1_scheme2_parameter_comparison} shows that the median estimates of the model parameters and jet quantities in S2, $\widetilde{\theta}_{\rm S2}$, are generally close to their S1 baseline values, $\theta_{\rm S1}$.
The medians $\widetilde{\Delta\theta}$ of the source-by-source shifts are also generally near zero, and all $[\Delta\theta^{16},\,\Delta\theta^{84}]$ percentile intervals include zero.
These results suggest that freeing the PAge parameters does not produce a pronounced overall shift in these parameter estimates or derived jet quantities.
\begin{longtable}{lcccc}
		\caption[]{
Comparison of the joint-analysis parameters, Syn+SSC parameters, and derived jet quantities between S1 and S2.
}
		\label{tab:scheme1_scheme2_parameter_comparison}\\

\toprule Parameter&$\theta_{\rm S1}$&$\widetilde{\theta}_{\rm S2}$&$\widetilde{\Delta\theta}$&$[\Delta\theta^{16},\,\Delta\theta^{84}]$\\
		\midrule
		\endfirsthead

\multicolumn{5}{c}{\tablename~\thetable\ continued} \\
		\toprule Parameter&$\theta_{\rm S1}$&$\widetilde{\theta}_{\rm S2}$&$\widetilde{\Delta\theta}$&$[\Delta\theta^{16},\,\Delta\theta^{84}]$\\
		\midrule
		\endhead

\midrule
		\multicolumn{5}{r}{Continued on next page} \\
		\endfoot

\bottomrule
		\endlastfoot

\multicolumn{5}{c}{PAge and SN/QSO parameters} \\
		\midrule

$t_0$&13.72&13.7168&$-0.0032$&$[-0.0439,\,0.0284]$\\

$H_0$&69.1&69.0491&$-0.0509$&$[-0.0708,\,0.0459]$\\

$q_0$&$-0.471$&$-0.4683$&$0.0027$&$[-0.0041,\,0.0044]$\\

$M_B$&$-19.377$&$-19.3772$&$-0.0002$&$[-0.0026,\,0.0036]$\\

$\delta_{\rm QSO}$&0.2248&0.2254&$0.0006$&$[-0.0017,\,0.0020]$\\

$\beta$&7.68&7.6617&$-0.0183$&$[-0.0421,\,0.0321]$\\

$\gamma$&0.579&0.5797&$0.0007$&$[-0.0010,\,0.0015]$\\

$\alpha$&0.672&0.6751&$0.0031$&$[-0.0094,\,0.0149]$\\

\midrule
		\multicolumn{5}{c}{Syn+SSC parameters} \\
		\midrule

$\log_{10}k$&$-7.4141$&$-7.3739$&$0.0042$&$[-0.0041,\,0.1131]$\\

$s$&$2.1578$&$2.1659$&$0.0005$&$[-0.0038,\,0.0309]$\\

$r$&$0.5934$&$0.5972$&$0.0001$&$[-0.0049,\,0.0208]$\\

$\log_{10}\gamma_{\rm 0}$&$4.1899$&$4.1907$&$0.0002$&$[-0.0072,\,0.0095]$\\

$\log_{10}\gamma_{\min}$&$2.6393$&$2.6443$&$-0.0002$&$[-0.0077,\,0.0179]$\\

$\log_{10}\gamma_{\max}$&$7.8334$&$7.7566$&$-0.0001$&$[-0.0645,\,0.0173]$\\

$\delta_{\rm D}$&$27.8489$&$27.8772$&$0.0066$&$[-0.2313,\,0.2537]$\\

$\log_{10}B$&$-2.4799$&$-2.4242$&$0.0002$&$[-0.0026,\,0.0658]$\\

$\log_{10}R_b$&$18.5389$&$18.4664$&$-0.0013$&$[-0.0933,\,0.0021]$\\

\midrule
		\multicolumn{5}{c}{EBL optical-depth correction parameter} \\
		\midrule

$\delta_{\rm comp}$&$-0.7492$&$-0.6621$&$0.0161$&$[-0.0937,\,0.3329]$\\

\midrule
		\multicolumn{5}{c}{Jet physical quantities} \\
		\midrule

$\log_{10}U_B$&$-6.3600$&$-6.2487$&$0.0001$&$[-0.0052,\,0.1311]$\\

$\log_{10}U_e$&$-4.7508$&$-4.6392$&$0.0039$&$[-0.0041,\,0.1125]$\\

$\log_{10}(\frac{U_e}{U_B})$&$1.9880$&$1.9701$&$0.0023$&$[-0.0321,\,0.0398]$\\

$\log_{10}n_{e,\mathrm{total}}$&$-2.0811$&$-2.0099$&$0.0043$&$[-0.0047,\,0.1566]$\\

$\log_{10}U_p$&$-4.9031$&$-4.8342$&$0.0044$&$[-0.0043,\,0.1561]$\\

$\log_{10}P_B$&$43.9540$&$43.9588$&$-0.0010$&$[-0.0283,\,0.0177]$\\

$\log_{10}P_e$&$45.9720$&$45.9511$&$0.0014$&$[-0.0323,\,0.0141]$\\

$\log_{10}P_p$&$45.8506$&$45.8225$&$0.0018$&$[-0.0221,\,0.0162]$\\

$\log_{10}P_{\rm jet}$&$46.3384$&$46.3021$&$0.0009$&$[-0.0251,\,0.0125]$\\

\end{longtable}

\noindent
	{\scriptsize 
Note: $\theta_{\rm S1}$ denotes the S1 baseline value of the corresponding parameter.
For the PAge and SN/QSO parameters, $\theta_{\rm S1}$ denotes the corresponding fixed reference value from the Type I model in Ref.~\cite{Wang2024}.
For each Syn+SSC parameter, $\theta_{\rm S1}$ denotes the median of its S1 estimates across the 332 BL Lac objects.
For each parameter, $\widetilde{\theta}_{\rm S2}$ denotes the median of its S2 estimates across the 332 BL Lac objects.
$\widetilde{\Delta\theta}$ is the median of the distribution of  $\Delta\theta_j$, and $[\Delta\theta^{16},\,\Delta\theta^{84}]$ denotes its 16th–84th percentile interval.
For the derived jet quantities, we similarly calculate the median and the 16th–84th percentile interval of the distribution of $\Delta\log_{10}X_j$ across sources.
For each source, we calculate the jet quantities using the best-fitting parameter values from the corresponding scheme.
}

\subsection{Statistical properties and possible origins of negative $\delta_{\rm comp}$ values in S1 and S2}

\subsubsection{Negative $\delta_{\rm comp}$ preference and degeneracy tests} \label{sec:delta_comp_negative_bias_degeneracy}

\begin{figure}[htbp]
	\centering

\begin{subfigure}[t]{0.48\textwidth}
		\centering
		\includegraphics[width=\textwidth]
		{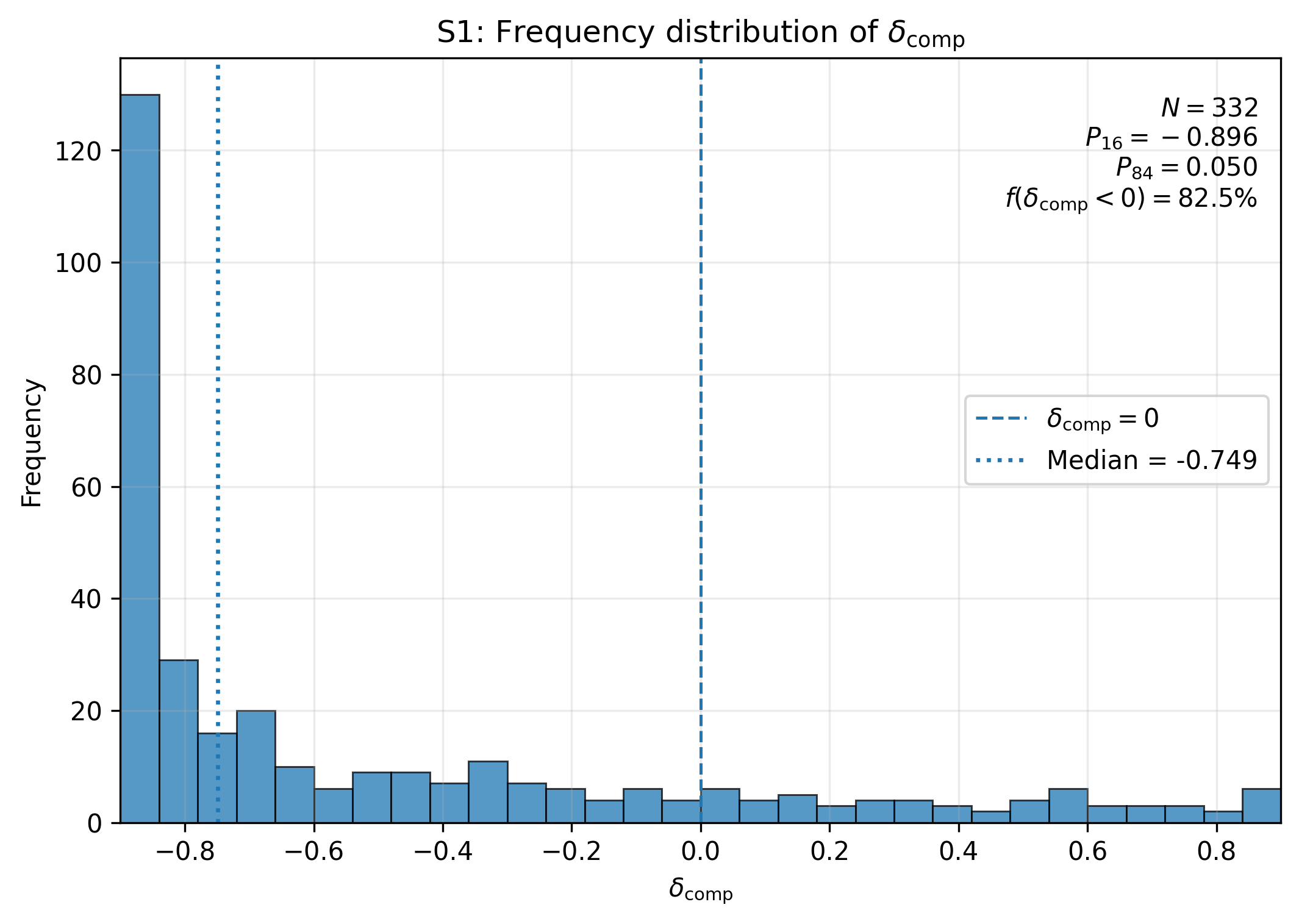}
		\caption[]{}
		\label{fig:delta_comp_S1}
	\end{subfigure}
	\hfill
	\begin{subfigure}[t]{0.48\textwidth}
		\centering
		\includegraphics[width=\textwidth]
		{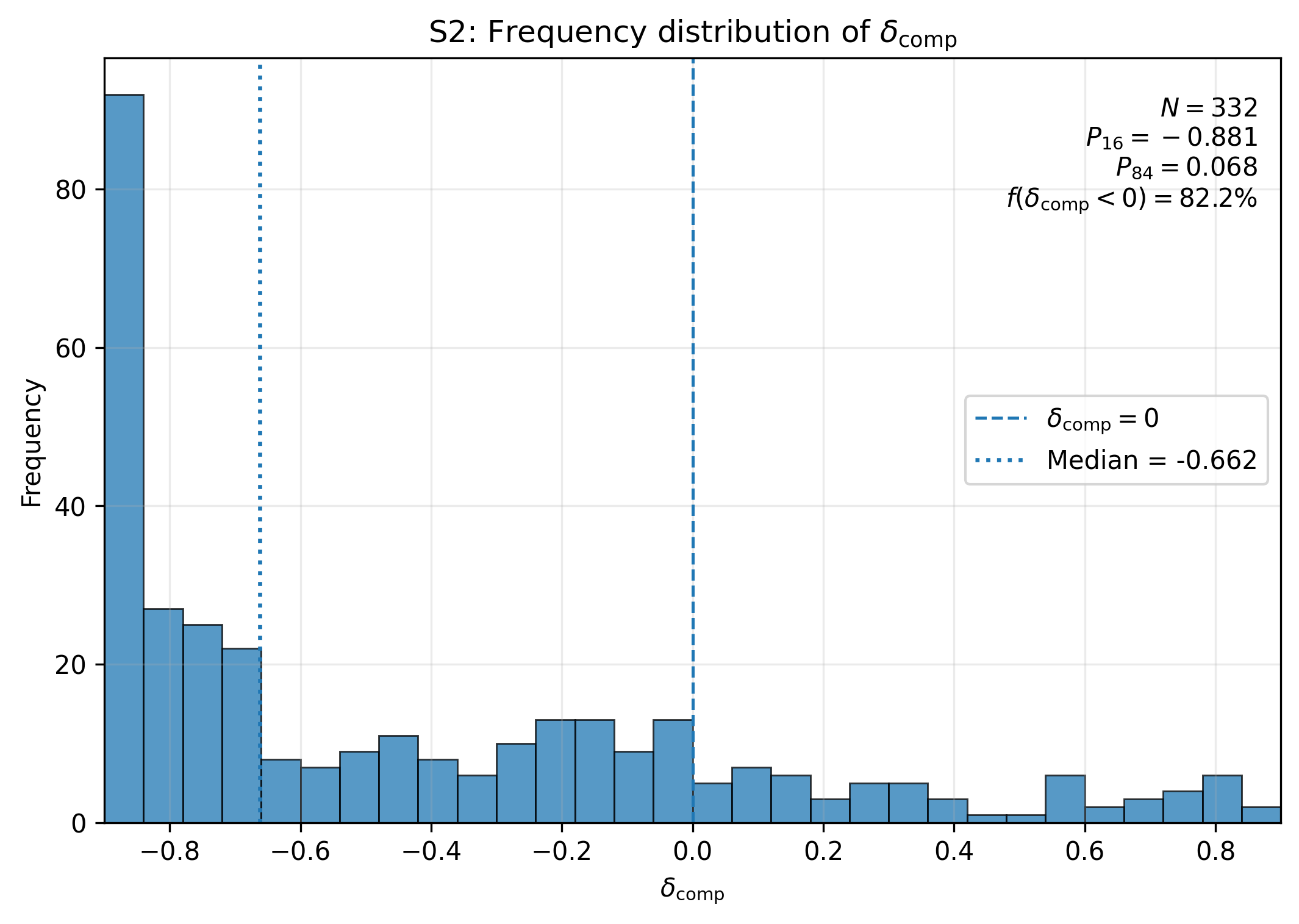}
		\caption[]{}
		\label{fig:delta_comp_S2}
	\end{subfigure}

\caption[]{
Frequency distributions of $\delta_{\rm comp}$ for the 332 BL Lacs under S1 and S2.
		(a) S1; (b) S2.
Vertical dashed lines mark $\delta_{\rm comp}=0$, while vertical dotted lines mark the sample median of $\delta_{\rm comp}$ in each scheme.
}
	\label{fig:delta_comp_S1S2}
\end{figure}

Figure~\ref{fig:delta_comp_S1S2} compares the distributions of $\delta_{\rm comp}$ for the 332 BL Lacs in S1 and S2.
Both schemes show a clear tendency toward negative values.
In S1, the median value of $\delta_{\rm comp}$ is $-0.749$, the 16th--84th percentile interval is $[-0.896,\,0.050]$, and $82.5\%$ of the sources have $\delta_{\rm comp}<0$. In S2, the corresponding values are $-0.662$, $[-0.881,\,0.068]$, and $82.2\%$, respectively. 
Although the medians differ slightly, the fractions of sources with $\delta_{\rm comp}<0$ and the overall distribution shapes are similar. 
These results indicate that the tendency of $\delta_{\rm comp}$ toward negative values remains largely unchanged when the PAge parameters are freed, allowing $D_L^{\rm PAge}(z)$ to vary within the adopted cosmological model during fitting. This trend is therefore insensitive to the treatment of luminosity distance and is unlikely to arise from allowing $D_L^{\rm PAge}(z)$ to vary.
Equations~\eqref{eq:joint-effective-tau} and~\eqref{eq:joint-comp-amplitude} show that $\delta_{\rm comp}<0$ corresponds to an effective EBL optical depth below the S21 baseline. In both fitting schemes, approximately $82\%$ of the sources have negative estimates of $\delta_{\rm comp}$,
 indicating that, within the current model framework, this BL Lac sample as a whole favors lower effective EBL optical depths than predicted by the S21 baseline.

To test whether the tendency of $\delta_{\rm comp}$ toward negative values in S1 and S2 reflects a genuine need to modify the EBL absorption, rather than arising from degeneracies between the intrinsic Syn+SSC emission parameters and $\delta_{\rm comp}$, we perform additional control fits with $\delta_{\rm comp}$ fixed.
This test aims to determine whether adjusting the Syn+SSC parameters alone can account for the high-energy discrepancies between the model and the data when EBL absorption is held fixed.
The preceding results show that the $\delta_{\rm comp}$ distributions in S1 and S2 exhibit similar tendencies toward negative values, indicating that allowing $D_L^{\rm PAge}(z)$ to vary during fitting does not alter this tendency.
We therefore adopt S1 as the representative fitting scheme, with $D_L^{\rm PAge}(z)$ fixed by the adopted cosmological background.
This setup allows us to assess whether adjusting the intrinsic Syn+SSC parameters can produce high-energy spectral changes similar to those induced by $\delta_{\rm comp}$.
Specifically, under S1, we fix $\delta_{\rm comp}=0$, refit only the Syn+SSC parameters, and evaluate the corresponding SED likelihood. 
For each source, we then compare the fits with fixed and free $\delta_{\rm comp}$, focusing on fit quality at energies above approximately $10\,\mathrm{GeV}$.\submissionrev{\footnote{\submissionrev{Since EBL absorption of $\gamma$ rays is generally negligible below $10\ \mathrm{GeV}$~\cite{Dominguez2024}, we adopt this energy as the lower threshold for comparing fit quality.}}}

\begin{figure*}[htbp]
	\centering

\begin{minipage}[t]{0.48\textwidth}
		\centering
		\includegraphics[width=\linewidth]
		{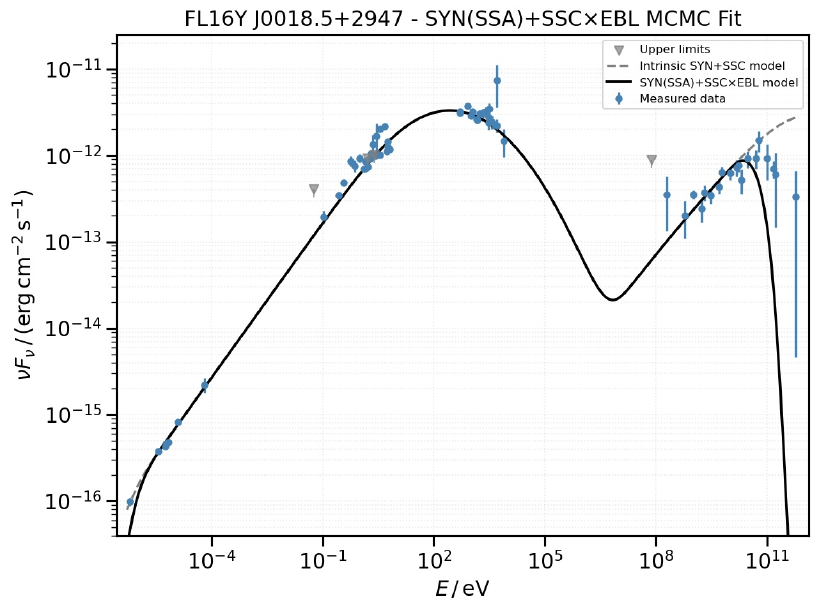}

\vspace{1mm}
		{\small (a) $\delta_{\rm comp}=0$}
	\end{minipage}
	\hfill
	\begin{minipage}[t]{0.48\textwidth}
		\centering
		\includegraphics[width=\linewidth]
		{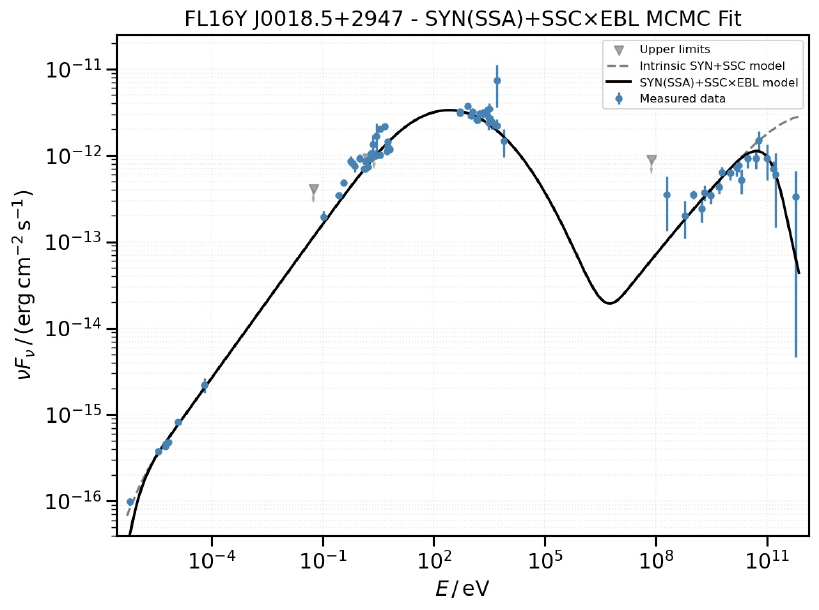}

\vspace{1mm}
		{\small (b) $\delta_{\rm comp}$ free}
	\end{minipage}

\caption{
SED fits for FL16Y J0018.5+2947 with $\delta_{\rm comp}$ fixed or free.
Using the S1 fit as a baseline, we refit the Syn+SSC model parameters with $\delta_{\rm comp}$ either fixed or free.
(a) With $\delta_{\rm comp}$ fixed at zero, the model underpredicts the observed high-energy fluxes.
(b) With $\delta_{\rm comp}$ free, the best fit yields $\delta_{\rm comp}<0$, and the model agrees more closely with the high-energy observations.
}
	\label{fig:sed_delta_comp_control}
\end{figure*}

First, we visually compare the model and observed SEDs above $10\,\mathrm{GeV}$ to assess whether the S21 EBL model produces excessive attenuation, resulting in predicted fluxes below the observed values.
With $\delta_{\rm comp}$ fixed at zero and the Syn+SSC parameters refitted, some BL Lac objects still show clear discrepancies between the predicted and observed fluxes above $10\,\mathrm{GeV}$.
Allowing $\delta_{\rm comp}$ to vary generally yields negative best-fit values and substantially improves the fit quality above $10\,\mathrm{GeV}$. 
To illustrate this finding, we select 27 representative sources with best-fit $\delta_{\rm comp}\in(-0.9,-0.65)$ when $\delta_{\rm comp}$ is free. 
With $\delta_{\rm comp}$ fixed at zero, these sources show clear discrepancies between the model and observed SEDs above $10\,\mathrm{GeV}$.
Taking FL16Y J0018.5+2947 as an example, we fix $\delta_{\rm comp}=0$ under S1 and refit the Syn+SSC parameters. 
The model predicts strong attenuation above approximately \submissionrev{$10^{11}\,\mathrm{eV}$}, leading to fluxes below the observed values [Fig.~\ref{fig:sed_delta_comp_control}(a)].
Allowing $\delta_{\rm comp}$ to vary yields a best-fit value of $\delta_{\rm comp}\simeq-0.80$ and markedly improves agreement with the high-energy observations [Fig.~\ref{fig:sed_delta_comp_control}(b)].
The remaining 26 sources show similar trends, with detailed results available in \texttt{SED\_free\_vs\_fixed.pdf} (see Sec.~\ref{sec:data_availability}).

\begin{table}[htbp]
	\centering
	\caption{Comparison of the high-energy residual chi-square
		between the fixed and free $\delta_{\rm comp}$ cases.}
	\label{tab:he_chi2_comparison}

\setlength{\tabcolsep}{8pt}
	\renewcommand{\arraystretch}{1.2}

\begin{tabular}{lrrr}
		\toprule
		\submissionrev{Source Name}
		& $\chi^2_{\rm HE,fix}$
		& $\chi^2_{\rm HE,free}$
		& $\Delta\chi^2_{\rm HE}$ \\
		\midrule
		FL16Y J0000.0+3145
		& \submissionrev{6.38} & \submissionrev{3.30} & \submissionrev{3.08} \\

FL16Y J0003.2-5248
		& \submissionrev{67.38} & \submissionrev{24.43} & \submissionrev{42.95} \\

FL16Y J0018.5+2947
		& \submissionrev{38.57} & \submissionrev{5.30} & \submissionrev{33.27} \\

$\cdots$ & $\cdots$ & $\cdots$ & $\cdots$ \\
		\bottomrule
	\end{tabular}

\vspace{1.5mm}

\parbox{\linewidth}{
		\footnotesize
\textit{Note:}
Only the first three sources are shown. \submissionrev{Values are rounded to two decimal places.} The complete dataset is provided in
\texttt{Fit\_Comparison\_above\_10GeV.xlsx}
(see Sec.~\ref{sec:data_availability}). 
$\chi^2_{\rm HE,fix}$ and $\chi^2_{\rm HE,free}$ denote the residual chi-square values for fits with $\delta_{\rm comp}$ fixed at zero and free, respectively.
Both are evaluated at the corresponding MAP estimates
using data at observed energies $E>10\,\mathrm{GeV}$.
The difference is defined as
$\Delta\chi^2_{\rm HE}=\chi^2_{\rm HE,fix}-\chi^2_{\rm HE,free}$.
Positive values indicate better agreement with the high-energy observations
when $\delta_{\rm comp}$ is free, whereas negative values indicate better
agreement when $\delta_{\rm comp}$ is fixed at zero.
	}
\end{table}

Second, we compare fits with $\delta_{\rm comp}$ fixed at zero and free to assess whether freeing this parameter improves the high-energy fits.
For each case, we evaluate the residual chi-square at the corresponding MAP parameter estimates using data with observed energies $E>10\ \mathrm{GeV}$.
These quantities are denoted by $\chi^2_{\rm HE,fix}$ and $\chi^2_{\rm HE,free}$ for the fixed and free cases, respectively, and are defined as follows:
\begin{equation}
	\chi^2_{{\rm HE},m}
	=
	\sum_{i:\,E_i>10\,\mathrm{GeV}}
	\frac{\left(F_i^{\rm obs}-F_{i,m}^{\rm mod}\right)^2}
	{\sigma_{i,\rm obs}^{2}},
	\qquad m\in\{\mathrm{fix},\mathrm{free}\}\submissionrev{,}
\end{equation}
where $F_i^{\rm obs}$ and $\sigma_{i,\rm obs}$ denote the observed flux and its uncertainty, respectively. 
$F_{i,m}^{\rm mod}$ denotes the EBL-attenuated model flux evaluated at the MAP parameter estimates for fitting scheme $m$.
The sum includes only valid flux measurements at observed energies $E>10\ \mathrm{GeV}$ and excludes upper limits.
The results are presented in Table~\ref{tab:he_chi2_comparison}.
 Of the 328 sources with SED data at observed energies $E>10\ \mathrm{GeV}$, 306 ($93.29\%$) have $\chi^2_{\rm HE,free}<\chi^2_{\rm HE,fix}$.
  This indicates that allowing $\delta_{\rm comp}$ to vary improves the high-energy fits for the vast majority of these sources.
For the remaining 22 sources ($6.71\%$), the median $\Delta\chi^2_{\rm HE}$ is only $-0.444$, and the mean is approximately $-1.253$.
These values indicate that the high-energy residual levels under the two fitting schemes are relatively close.
Because $\delta_{\rm comp}$ and the other model parameters are jointly constrained by the broadband data, 
 the fitting procedure does not aim solely to minimize $\chi^2_{\rm HE,free}$ in the high-energy band.
We therefore consider the small negative $\Delta\chi^2_{\rm HE}$ values for these 22 objects \submissionrev{to be expected}. 
This result indicates that, with the Syn+SSC parameters allowed to vary freely, introducing $\delta_{\rm comp}$ can further improve the goodness of fit between the model and the observations at $E>10\ \mathrm{GeV}$ for the vast majority of BL Lac objects.

These results indicate that adjusting the intrinsic Syn+SSC emission parameters alone is insufficient to fully eliminate the high-energy discrepancies between the model and the observations when $\delta_{\rm comp}$ is fixed at zero.
Therefore, the tendency of $\delta_{\rm comp}$ toward negative values in S1 and S2 cannot be simply  attributed to degeneracies between the Syn+SSC parameters and $\delta_{\rm comp}$.
In other words, adjustments to the intrinsic Syn+SSC emission parameters cannot fully substitute for the EBL absorption correction described by $\delta_{\rm comp}$.
Within the current PAge+SED+EBL model framework, most BL Lac objects in this sample still favor weaker effective EBL absorption than predicted by the S21 baseline.

\subsubsection{Possible physical interpretations of $\delta_{\rm comp}<0$}

Possible explanation 1: The S21 baseline optical depth may be overestimated in the relevant energy--redshift range, leading to excessive $\gamma$-ray absorption. 
The derivation in Sec.~\ref{subsec:s21-page-ebl-branch} gives the following relation among these physical quantities:
\begin{equation}
	j_{\nu}^{\rm fid}(\lambda,z)
	\uparrow
	\quad\Longrightarrow\quad
	I_{\rm EBL}(\lambda,z)
	\uparrow
	\quad\Longrightarrow\quad
	n_{\rm EBL}(\epsilon,z)
	\uparrow
	\quad\Longrightarrow\quad
	\tau_{\gamma\gamma}(E,z_s)
	\uparrow .
\end{equation}
With other conditions fixed, increasing $j_{\nu}^{\rm fid}(\lambda,z)$ raises $I_{\rm EBL}(\lambda,z)$ and $n_{\rm EBL}(\epsilon,z)$, thereby increasing $\tau_{\gamma\gamma}(E,z_s)$.
Refs.~\cite{SaldanaLopez2021,Dominguez2024} note that observational incompleteness continues to limit EBL reconstruction at high redshifts and at mid- to far-infrared wavelengths.
For galaxies detected only in the Spitzer/MIPS $24\ \mu{\rm m}$ band, S21 estimates the total $8$--$1000\ \mu{\rm m}$ infrared luminosity from the $24\ \mu{\rm m}$ flux density and redshift.
For galaxies without infrared detections, S21 uses the dust attenuation of UV emission to estimate the energy absorbed by dust and re-emitted in the infrared, and then uses this energy estimate to infer the total infrared luminosity.
The infrared SED is then reconstructed using a dust emission template matched to the inferred total infrared luminosity~\cite{CharyElbaz2001,SaldanaLopez2021,Dominguez2024}.

In addition, S21 uses the stellar mass function to estimate the number of faint, low-mass galaxies undetected by the survey.
 It then estimates their contribution to the EBL using the average SED of detected galaxies just above the mass completeness limit.
As redshift increases, the CANDELS sample provides increasingly incomplete coverage of low-mass galaxies due to the limited survey depth.
 Therefore, completeness corrections to account for the emission from undetected galaxies become more important~\cite{SaldanaLopez2021,Dominguez2024}.

Overestimating the dust emission from galaxies with limited infrared observations, or the number or average emission of undetected galaxies, could lead to an overestimate of $j_{\nu}^{\rm fid}(\lambda,z)$ at the relevant wavelengths and redshifts, thereby biasing the predicted $\tau_{\gamma\gamma}(E,z)$ upward.
These potential biases may explain why our analysis favors weaker effective EBL absorption than predicted by the S21 baseline.

Future studies could combine deep galaxy surveys with $\gamma$-ray absorption observations to further test the S21 EBL reconstruction.
On the one hand, deep JWST surveys can detect more faint, low-mass galaxies at high redshifts. This can reduce reliance on extrapolation when estimating the number of undetected galaxies and their contribution to the EBL~\cite{Rieke2023,Hainline2024,Curti2024,Weibel2024}.
Combining these surveys with infrared and submillimeter observations could further constrain dust emission and improve the reconstruction of $j_{\nu}(\lambda,z)$~\cite{Gruppioni2013,SaldanaLopez2021}.
On the other hand, 
complementary $\gamma$-ray absorption measurements from large blazar samples can constrain the EBL optical depth~\cite{Abdollahi2018}.
More sensitive TeV observations with the future Cherenkov Telescope Array Observatory (CTAO) could further improve the precision of EBL optical depth measurements~\cite{Dominguez2024}.
If $j_{\nu}(\lambda,z)$ reconstructed from galaxy observations is lower than the S21 estimate, and the corresponding optical depth predictions agree with $\gamma$-ray observations, this would support the interpretation that S21 may overestimate $\tau_{\gamma\gamma}(E,z_s)$ over the relevant energy and redshift ranges.

Possible explanation 2: The one-zone Syn+SSC model may underestimate the intrinsic high-energy emission. 
Although this model can describe the multiwavelength SEDs of many BL Lac objects, it generally assumes that the high-energy emission is dominated by SSC radiation from relativistic electrons within the same emission region. It also adopts relatively simplified descriptions of the jet structure and particle distribution.
Therefore, for some BL Lac objects with complex jet environments or high-energy emission features, the one-zone Syn+SSC model may not fully describe their intrinsic high-energy emission.
For example, the systematic study by Ref.~\cite{Bottcher2013} indicates that simple leptonic models may not fully explain the high-energy emission of some blazars. More complex models involving both leptonic and hadronic emission may be needed.
In addition, studies of hadronic models suggest that proton synchrotron emission, photomeson processes, and electromagnetic cascades produced by secondary particles may all contribute additional high-energy emission in BL Lac objects~\cite{Mucke2003,Zech2017,Petropoulou2015}.
Therefore, if some BL Lac objects have an additional hadronic emission component not included in the one-zone Syn+SSC model, the model may underestimate their intrinsic high-energy flux.
In this case, the SED fit may compensate for the model's limitations by reducing the effective EBL optical depth, resulting in $\delta_{\rm comp}<0$.

\subsection{Summary}

We develop CosmoEBL using the PAge cosmology, one-zone Syn+SSC emission model, and the S21 comoving luminosity-density data.
Using this software, we perform a self-consistent joint analysis of high-redshift BL Lacs and draw three main conclusions:

\begin{enumerate}

\item 
The controlled-parameter analysis shows that luminosity distance primarily affects the overall SED flux, and its effect is difficult to reproduce by varying a single Syn+SSC parameter.
Therefore, explicitly incorporating $D_L^{\rm PAge}(z)$ and its uncertainty into high-redshift BL Lac SED modeling helps provide a more comprehensive assessment of the inferred emission parameters.

\item 
\referencerev{Freeing the PAge parameters (S2) yields SED fits of broadly similar quality to those with fixed parameters (S1) for most sources, and the best-fit Syn+SSC parameters and derived jet quantities show no pronounced overall shifts.}

\item 
About $82\%$ of the 332 BL Lac objects have $\delta_{\rm comp}<0$, suggesting that the sample generally favors lower effective EBL optical depths than predicted by the S21 baseline within the PAge+SED+EBL framework.
Negative $\delta_{\rm comp}$ values weaken high-energy EBL absorption and increase the model-predicted flux,  reducing the discrepancy between the model predictions and the observations.
This may indicate that S21 overestimates the optical depth over the relevant energy and redshift ranges, but it may also reflect additional intrinsic high-energy emission not fully described by the one-zone Syn+SSC model.

\end{enumerate}

\begin{acknowledgments}
Yunchuan Xiang acknowledges support from the Doctoral Initiation Fund of China West Normal University (Grant No.~22kE040), the Open Fund of the Key Laboratory of Astroparticle Physics of Yunnan Province (Grant No.~2022Zibian3), and the National Natural Science Foundation of China (NSFC; Grant No.~12303048).

\submissionrev{We thank the Firmamento team for providing access to multiwavelength information used in this study.
We acknowledge the use of the NASA/IPAC Extragalactic Database (NED), maintained at IPAC, California Institute of Technology, with funding from NASA, and the SIMBAD database, operated by the Centre de Donn\'ees astronomiques de Strasbourg (CDS), France.
We thank the Fermi-LAT Collaboration and the Fermi Science Support Center for providing public access to the catalog data and documentation, and the DESI and SDSS collaborations for making their spectroscopic data publicly available.}

\par\noindent
\submissionrev{\textit{Facilities:} Fermi (LAT), DESI, SDSS.}

\par\noindent
\submissionrev{\textit{Software:} NumPy~\cite{Harris2020}, SciPy~\cite{Virtanen2020}, Astropy~\cite{Astropy2022}, agnpy~\cite{Nigro2022}, emcee~\cite{ForemanMackey2013}, Matplotlib~\cite{Hunter2007}, pandas~\cite{McKinney2010}, openpyxl~\cite{OpenpyxlDocs}, and PyYAML~\cite{PyYAMLDocs}.}
\end{acknowledgments}

\section{Data availability}
\label{sec:data_availability}

The data products associated with this study are listed below.
\begin{enumerate}
	\renewcommand{\labelenumi}{(\roman{enumi})}

\item 
\texttt{high-red-shift-332.xlsx}: source names, associated object names, adopted redshifts, and redshift references for the 332 high-redshift BL Lacs. See Sec.~\ref{subsec:sed_data_preparation} for details.

\item 
\texttt{table4.xlsx} provides the PAge+SED+EBL parameter values, derived jet quantities, and fit statistics for the 332 sources under S1. See Table~\ref{tab:scheme_1_sed_fit} in Sec.~\ref{subsec:analysis_strategy} and the discussion in Sec.~\ref{subsec:discussion_joint_constraint} for details.

\item 
\texttt{table5.xlsx} provides the PAge+SED+EBL parameter values, derived jet quantities, and fit statistics for the 332 sources under S2. See Table~\ref{tab:scheme3_sed_fit} in Sec.~\ref{subsec:analysis_strategy} and the discussion in Sec.~\ref{subsec:discussion_joint_constraint} for details.

\item 
\texttt{best\_fit\_sed\_images.zip}: SED fitting plots for all 332 sources under S2. See Sec.~\ref{subsec:analysis_strategy} for details.

\item 
\texttt{SED\_free\_vs\_fixed.pdf}: SED fit comparisons for 27 representative sources under S1, with $\delta_{\rm comp}$ fixed at zero or allowed to vary. See Sec.~\ref{sec:delta_comp_negative_bias_degeneracy} for details.

\item 
\texttt{Fit\_Comparison\_above\_10GeV.xlsx}: residual chi-square values and their differences at observed energies $E>10\ \mathrm{GeV}$ for fits with fixed and free $\delta_{\rm comp}$ under S1. See Table~\ref{tab:he_chi2_comparison} in Sec.~\ref{sec:delta_comp_negative_bias_degeneracy} for details.
\end{enumerate}

See \texttt{Readme.txt} for detailed descriptions and usage instructions of the datasets.

\appendix

\section{One-zone Syn+SSC emission and observer-frame transformations}
	\label{sec:radiation_basics}

We adopt a one-zone Syn+SSC model with a homogeneous, spherical, optically thin emission region. We assume that the electron distribution and radiation field are isotropic in the comoving frame and that the electrons are ultrarelativistic.
In each controlled test, all model parameters are held fixed except the one being examined.
Primes denote quantities in the comoving frame, and the peak flux refers to the maximum of $\nu F_\nu$ for the corresponding emission component.
We first present the transformations to the observer frame, then calculate the Syn emission, seed photon field, and SSC emission from the electron distribution. These expressions provide the basis for deriving the scaling relations in Appendixes~\ref{app:peak_frequency_analysis} and~\ref{app:peak_flux}.
The comoving and observed frequencies are related by
\begin{equation}
		\nu_{\rm obs}=\frac{\delta_D}{1+z}\nu'.
		\label{eq:syn_frequency_doppler}
	\end{equation}
Converting the comoving SED, expressed as $\nu' L'_{\nu'}$, to the observed SED, $\nu F_\nu$, introduces a factor of $\frac{\delta_D^4}{4\pi D_L^2}$.
Since this factor is independent of frequency and the frequency mapping is one-to-one, the corresponding SED peaks in the two frames satisfy
\begin{align}
		F_{\rm syn,peak}
		&=
		\frac{\delta_D^4}{4\pi D_L^2}
		\left(\nu'L'_{\rm syn,\nu'}\right)_{\rm syn,peak},
		\label{eq:syn_peak_flux_transform_k}
		\\
		F_{\rm SSC,peak}
		&=
		\frac{\delta_D^4}{4\pi D_L^2}
		\left(\nu'L'_{\rm SSC,\nu'}\right)_{\rm SSC,peak}.
		\label{eq:ssc_peak_flux_transform_k}
	\end{align}
where $L'_{\rm syn,\nu'}$ and $L'_{\rm SSC,\nu'}$ are the comoving Syn and SSC spectral luminosities, respectively. The subscripts outside the brackets indicate evaluation at the peaks of the Syn and SSC SEDs, respectively.

To separate the normalization factor from the spectral shape of the electron number density, we rewrite Eq.~\eqref{eq:electron_distribution} as
\begin{equation}
		n_e(\gamma)=k f(\gamma),
		\label{eq:electron_distribution_k}
	\end{equation}
where $n_e(\gamma)$ is the number of electrons per unit volume per unit Lorentz factor, $k$ corresponds to $N_0$ in Eq.~\eqref{eq:electron_distribution}, and $f(\gamma)$ describes the shape of the LPPL electron spectrum.
In the following controlled tests, we keep $f(\gamma)$ and the integration limits $\gamma_{\min}$ and $\gamma_{\max}$ fixed.
For a given pitch angle $\alpha$, the single-electron Syn spectral power is
\begin{equation}
		P'_{\rm syn,\nu'}(\gamma,\alpha)
		=
		\frac{\sqrt{3}e^3B\sin\alpha}{m_ec^2}
		F\left(\frac{\nu'}{\nu'_c}\right),
		\label{eq:syn_spectral_power_k}
	\end{equation}
where the critical frequency and the Syn spectral function are given by
\begin{align}
		\nu'_c
		&=
		\frac{3eB\sin\alpha}{4\pi m_ec}\gamma^2,
		\label{eq:syn_critical_frequency_k}
		\\
		F(x)
		&=
		x\int_x^\infty K_{\frac{5}{3}}(\xi)\,{\rm d}\xi.
		\label{eq:synchrotron_function_k}
	\end{align}
where $x=\frac{\nu'}{\nu'_c}$, $\xi$ is a dimensionless integration variable, and $K_{\frac{5}{3}}$ is the modified Bessel function of the second kind of order $\frac{5}{3}$.
The quantities $e$, $m_e$, and $c$ are the magnitude of the electron charge, the electron rest mass, and the speed of light, respectively.
For isotropic electron directions, the pitch-angle probability density is $p(\alpha)=\frac{\sin\alpha}{2}$ over $\alpha\in[0,\pi]$. Averaging the single-electron Syn spectral power over pitch angle gives
\begin{equation}
		P'_{\rm syn,\nu'}(\gamma)
		=
		\frac12\int_0^\pi
		P'_{\rm syn,\nu'}(\gamma,\alpha)
		\sin\alpha\,{\rm d}\alpha.
		\label{eq:syn_pitch_angle_average_k}
	\end{equation}
In the comoving frame, the Syn emissivity for the electron spectrum $n_e(\gamma)$ is
\begin{equation}
		j'_{\rm syn,\nu'}
		=
		\frac{1}{4\pi}
		\int_{\gamma_{\min}}^{\gamma_{\max}}
		n_e(\gamma)P'_{\rm syn,\nu'}(\gamma)
		\,{\rm d}\gamma.
		\label{eq:syn_emissivity_k}
	\end{equation}
Under these assumptions, the comoving Syn spectral luminosity is
\begin{equation}
		L'_{\rm syn,\nu'}=4\pi V'j'_{\rm syn,\nu'}.
		\label{eq:syn_luminosity_k}
	\end{equation}
For a spherical emission region of radius $R_b$, the volume is
\begin{equation}
		V'=\frac{4}{3}\pi R_b^3.
		\label{eq:emission_region_volume_k}
	\end{equation}
Syn photons form the seed photon field for SSC emission. With the steady-state photon-escape approximation $t'_{\rm esc}\simeq \frac{R_b}{c}$, the comoving spectral energy density is
\begin{equation}
		u'_{\rm syn,\nu'}
		\simeq
		\frac{L'_{\rm syn,\nu'}t'_{\rm esc}}{V'}
		\simeq
		\frac{3L'_{\rm syn,\nu'}}{4\pi R_b^2c}.
		\label{eq:syn_photon_spectral_energy_density_k}
	\end{equation}
Dividing the spectral energy density by the energy of one photon gives the seed photon number-density spectrum:
\begin{equation}
		n'_{\rm ph}(\nu'_{\rm seed})
		=
		\frac{u'_{\rm syn,\nu'_{\rm seed}}}
		{h\nu'_{\rm seed}},
		\label{eq:photon_density_energy_relation_k}
	\end{equation}
where $h$ is Planck's constant and $\nu'_{\rm seed}$ is the seed photon frequency.

For the seed photon field in Eq.~\eqref{eq:photon_density_energy_relation_k}, the comoving single-electron inverse-Compton spectral power is
\begin{equation}
		P'_{\rm IC,\nu'}(\gamma)
		=
		c\int_0^\infty
		n'_{\rm ph}(\nu'_{\rm seed})
		\Psi_{\rm IC}(\gamma,\nu'_{\rm seed},\nu')
		\,{\rm d}\nu'_{\rm seed},
		\label{eq:IC_spectral_power_general_k}
	\end{equation}
where the energy-weighted scattering kernel is defined as
\begin{equation}
		\Psi_{\rm IC}(\gamma,\nu'_{\rm seed},\nu')
		=
		h\nu'
		\frac{{\rm d}\overline{\sigma}_{\rm IC}}{{\rm d}\nu'}
		(\gamma,\nu'_{\rm seed},\nu')\submissionrev{,}
		\label{eq:IC_kernel_definition_k}
	\end{equation}
where $\frac{{\rm d}\overline{\sigma}_{\rm IC}}{{\rm d}\nu'}$ is the effective differential scattering cross section for an isotropic seed photon field, obtained by averaging over the incident photon directions and integrating over the outgoing photon directions.
We adopt the isotropic inverse Compton scattering kernel from Ref.~\cite{Finke2008}, which includes both the Thomson limit and Klein--Nishina effects.
Combining $P'_{\rm IC,\nu'}(\gamma)$ from Eq.~\eqref{eq:IC_spectral_power_general_k} with $n_e(\gamma)$ from Eq.~\eqref{eq:electron_distribution} gives the comoving SSC spectral luminosity:
\begin{equation}
		L'_{\rm SSC,\nu'}
		= V'\int_{\gamma_{\min}}^{\gamma_{\max}}
		n_e(\gamma) P'_{\rm IC,\nu'}(\gamma)\,{\rm d}\gamma.
		\label{eq:ssc_spectral_luminosity_k}
	\end{equation}

\clearpage
	\section{Responses of $\nu_{\rm syn,peak}$, $\nu_{\rm SSC,peak}$, and $\frac{\nu_{\rm SSC,peak}}{\nu_{\rm syn,peak}}$ to parameter variations}
	\label{app:peak_frequency_analysis}

\begin{figure*}[p]
		\centering

\captionsetup[subfigure]{ font=scriptsize, skip=0.5mm }

\begin{adjustbox}{ max width=\textwidth, max totalheight=0.80\textheight, center }

\begin{minipage}{0.995\textwidth}
				\centering

\begin{subfigure}[t]{0.495\textwidth}
					\centering
					\includegraphics[
					width=\linewidth,
					trim=8 6 8 6,
					clip
					]{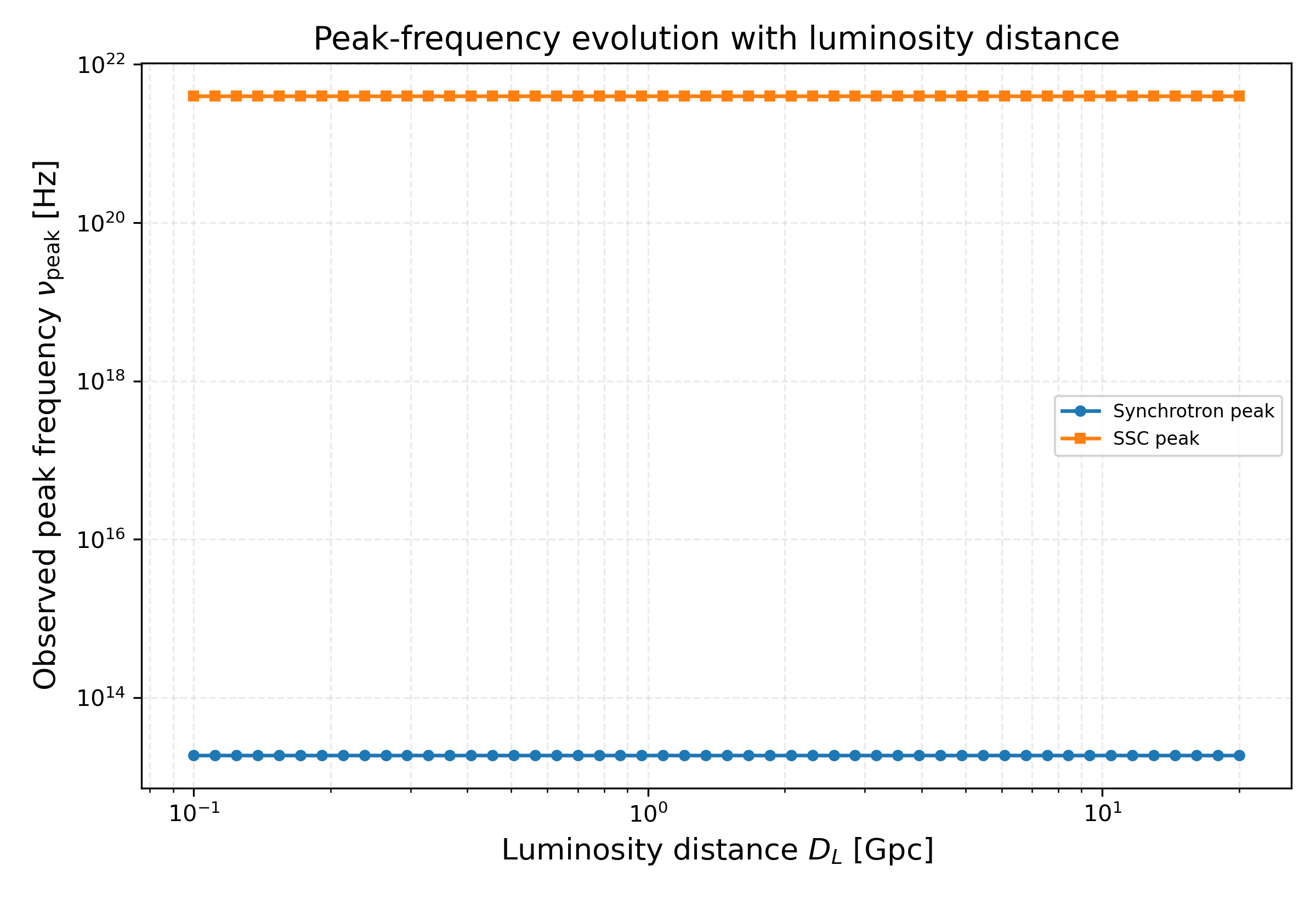}
					\caption[]{$D_L$}
					\label{fig:peak_frequency_DL}
				\end{subfigure}
\hfill
\begin{subfigure}[t]{0.495\textwidth}
					\centering
					\includegraphics[
					width=\linewidth,
					trim=8 6 8 6,
					clip
					]{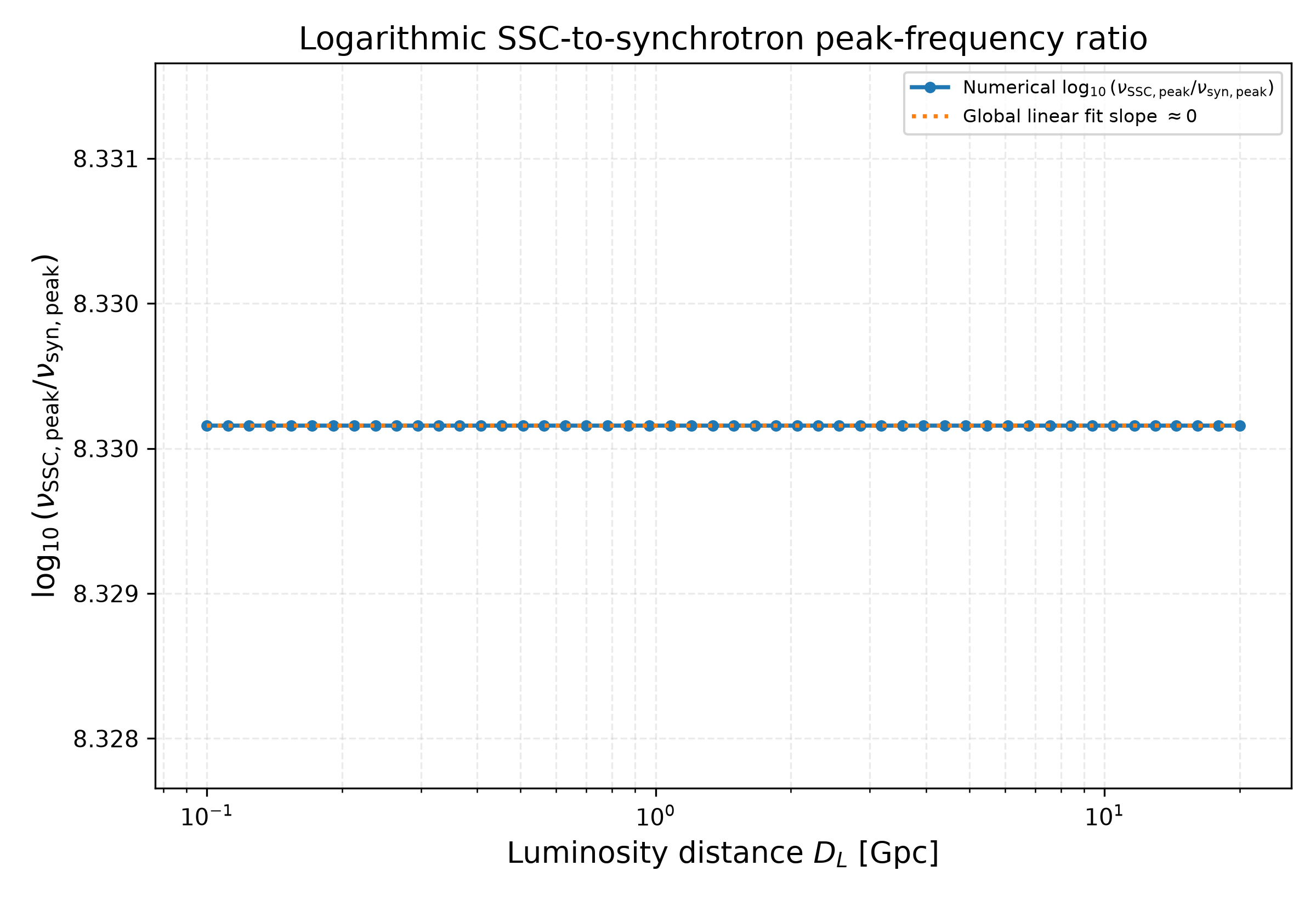}
					\caption[]{$D_L$}
					\label{fig:log_peak_frequency_ratio_DL}
				\end{subfigure}

\par \vspace{0.5mm}

\begin{subfigure}[t]{0.495\textwidth}
					\centering
					\includegraphics[
					width=\linewidth,
					trim=8 6 8 6,
					clip
					]{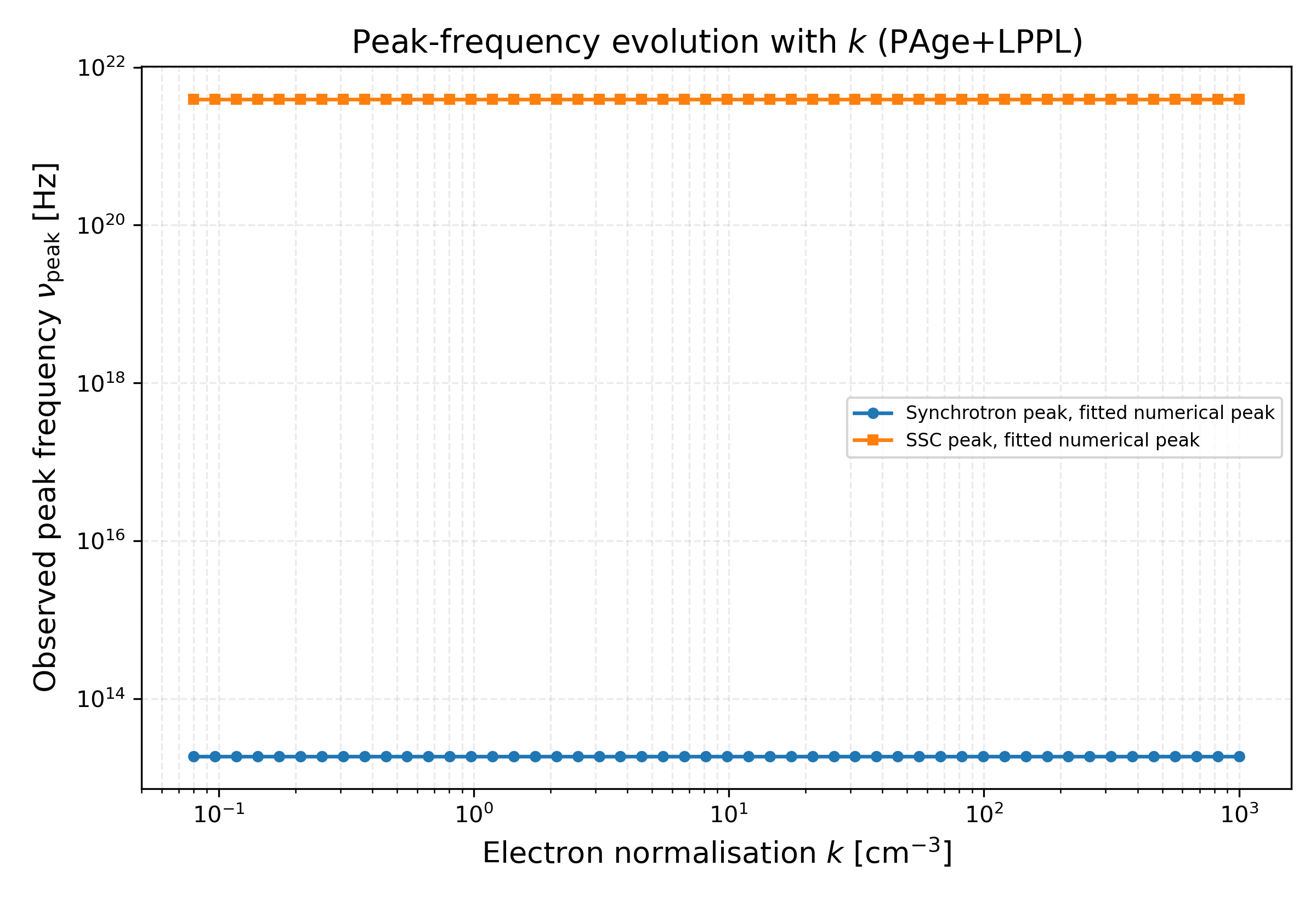}
					\caption[]{$k$}
					\label{fig:peak_frequency_k}
				\end{subfigure}
\hfill
\begin{subfigure}[t]{0.495\textwidth}
					\centering
					\includegraphics[
					width=\linewidth,
					trim=8 6 8 6,
					clip
					]{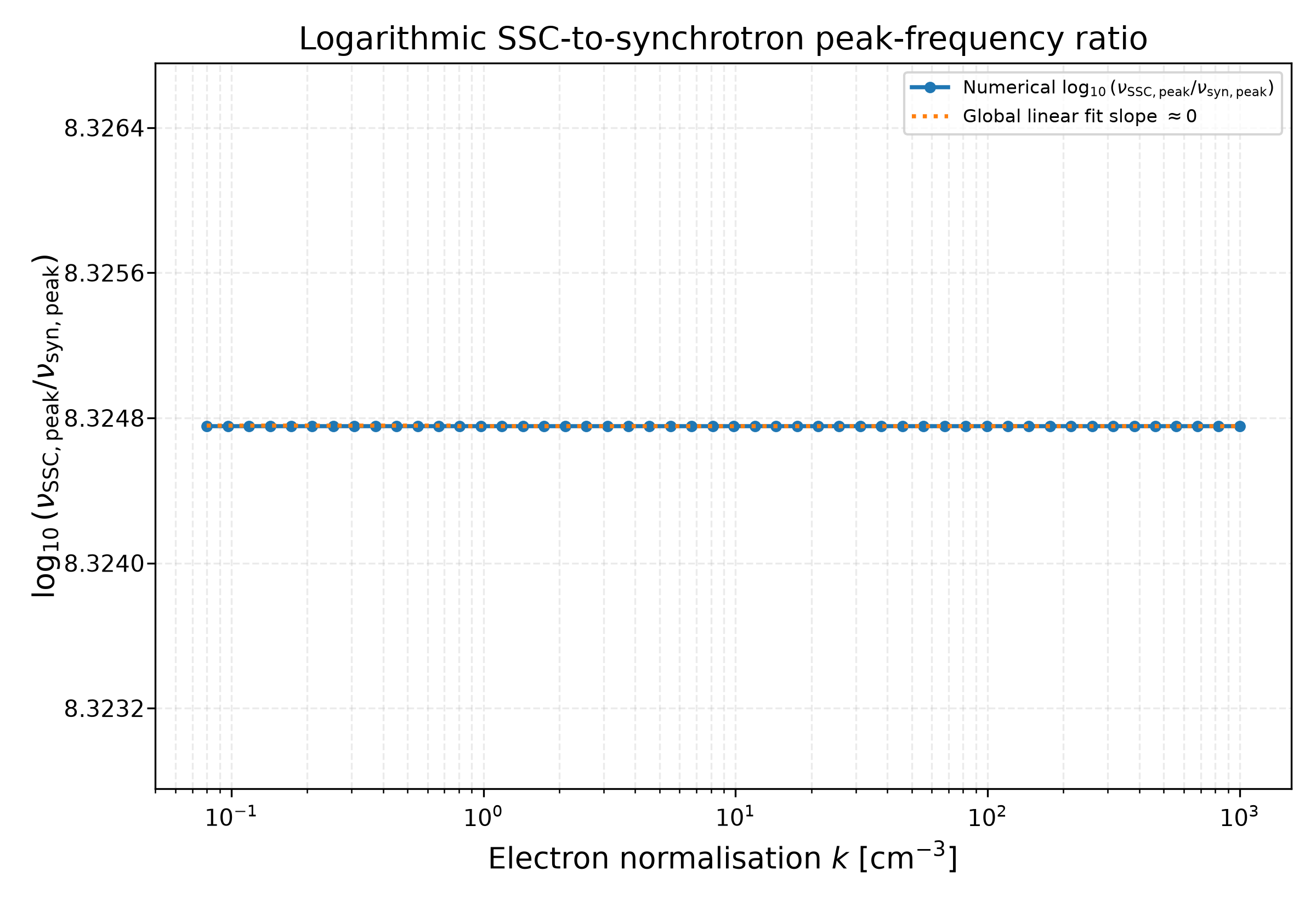}
					\caption[]{$k$}
					\label{fig:log_peak_frequency_ratio_k}
				\end{subfigure}

\par \vspace{0.5mm}

\begin{subfigure}[t]{0.495\textwidth}
					\centering
					\includegraphics[
					width=\linewidth,
					trim=8 6 8 6,
					clip
					]{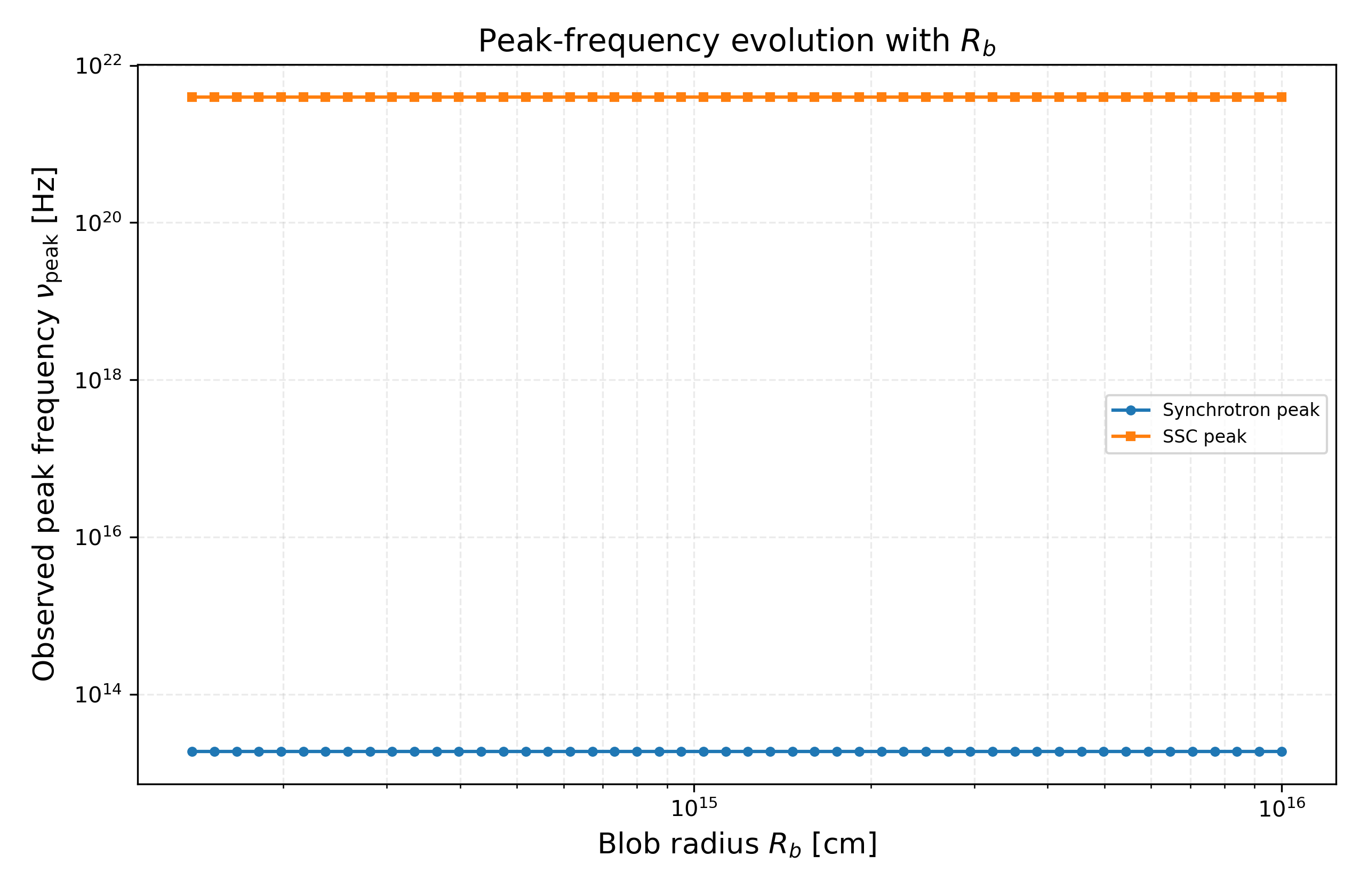}
					\caption[]{$R_b$}
					\label{fig:peak_frequency_Rb}
				\end{subfigure}
\hfill
\begin{subfigure}[t]{0.495\textwidth}
					\centering
					\includegraphics[
					width=\linewidth,
					trim=8 6 8 6,
					clip
					]{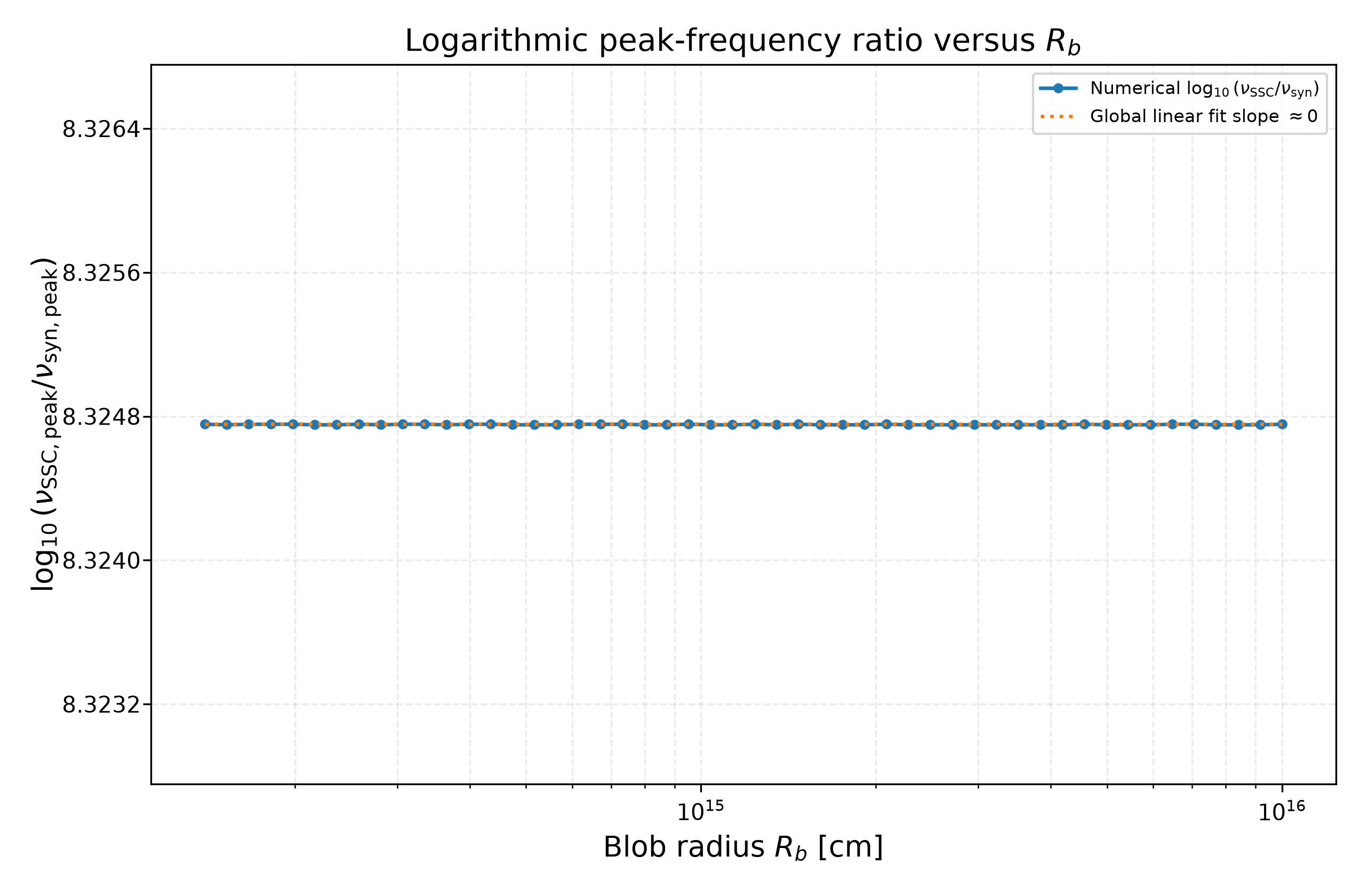}
					\caption[]{$R_b$}
					\label{fig:log_peak_frequency_ratio_Rb}
				\end{subfigure}

\par \vspace{0.5mm}

\begin{subfigure}[t]{0.495\textwidth}
					\centering
					\includegraphics[
					width=\linewidth,
					trim=8 6 8 6,
					clip
					]{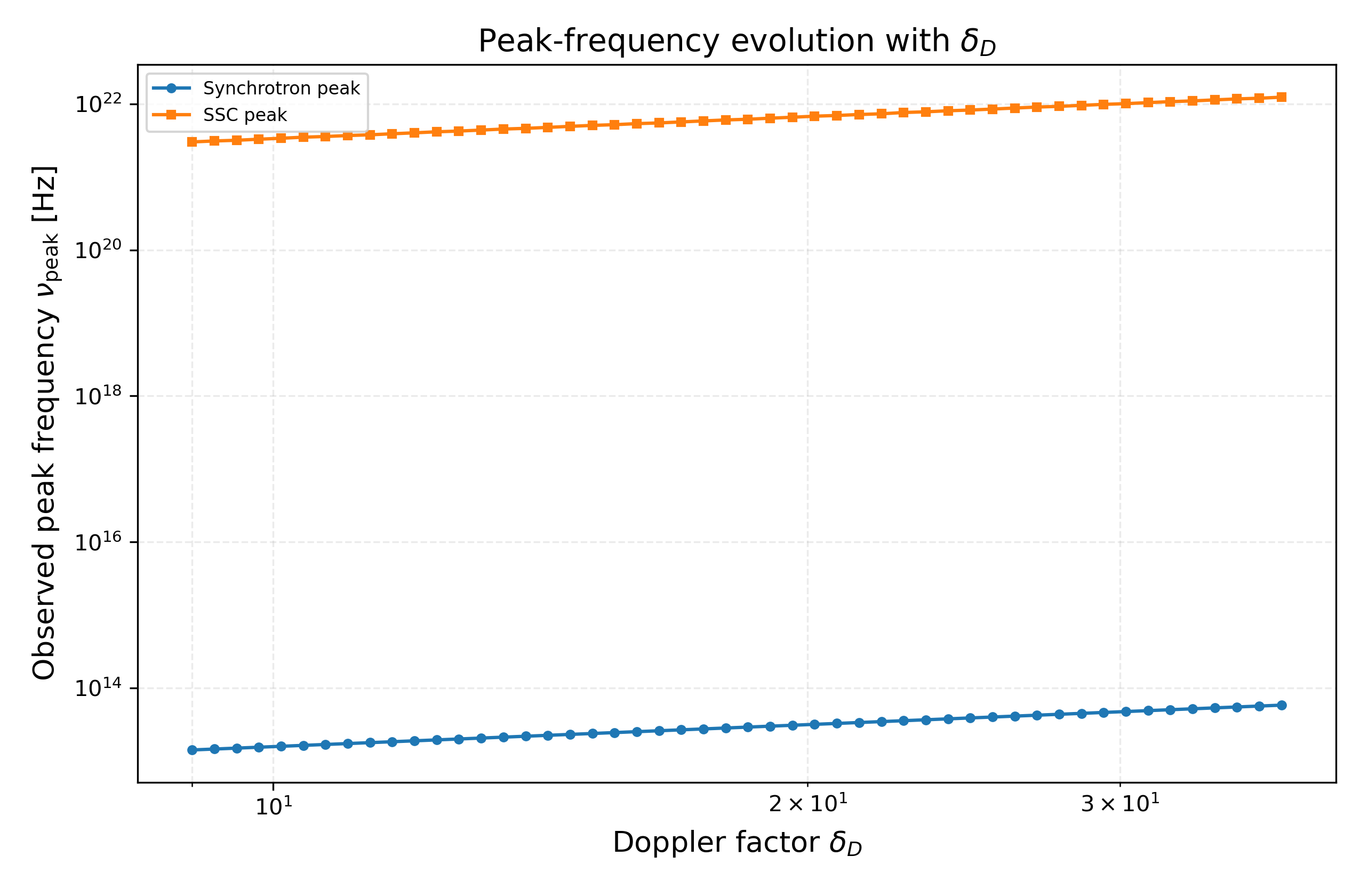}
					\caption[]{$\delta_D$}
					\label{fig:peak_frequency_deltaD}
				\end{subfigure}
\hfill
\begin{subfigure}[t]{0.495\textwidth}
					\centering
					\includegraphics[
					width=\linewidth,
					trim=8 6 8 6,
					clip
					]{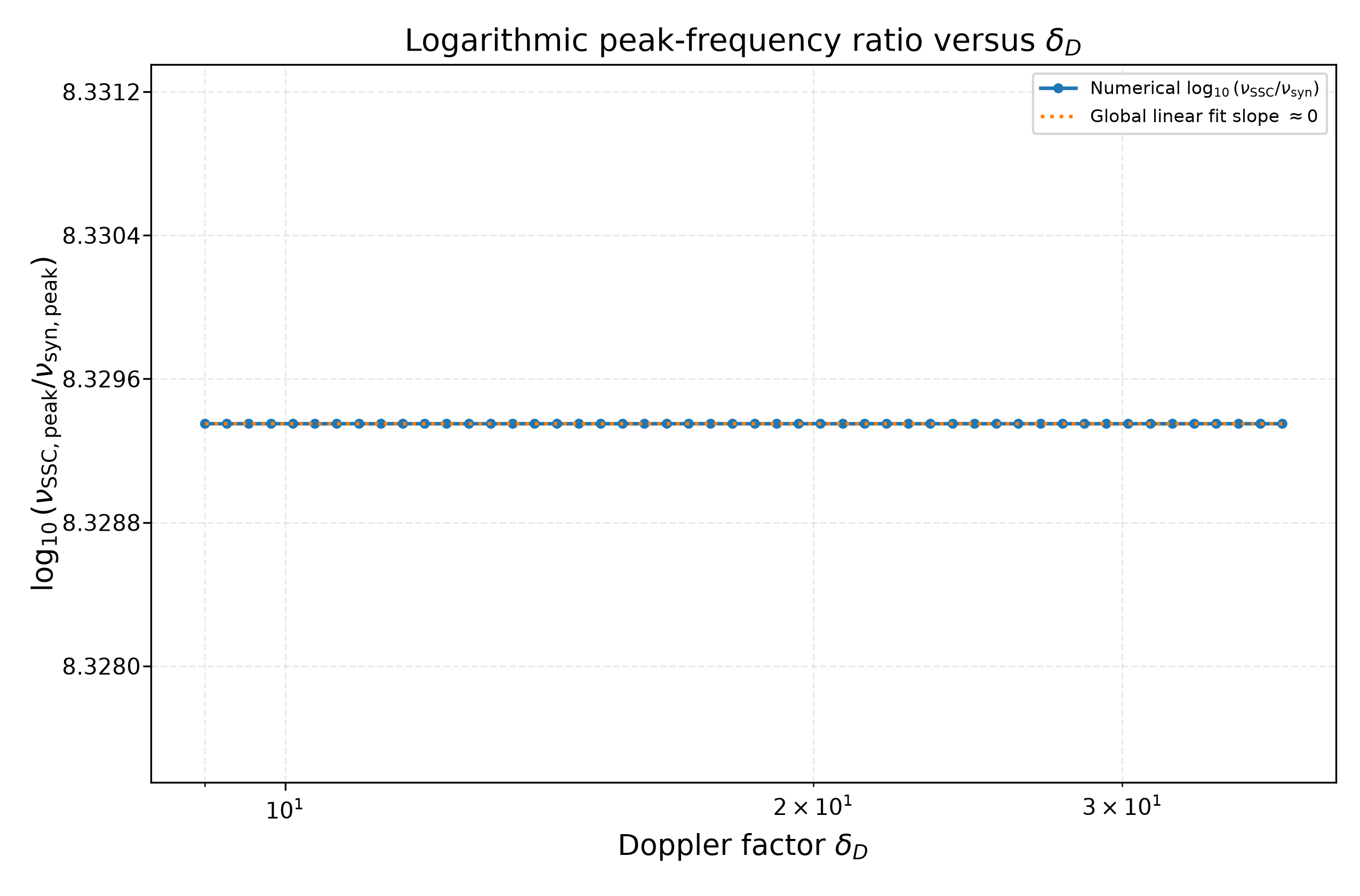}
					\caption[]{$\delta_D$}
					\label{fig:log_peak_frequency_ratio_deltaD}
				\end{subfigure}

\par \vspace{0.5mm}

\begin{subfigure}[t]{0.495\textwidth}
					\centering
					\includegraphics[
					width=\linewidth,
					trim=8 6 8 6,
					clip
					]{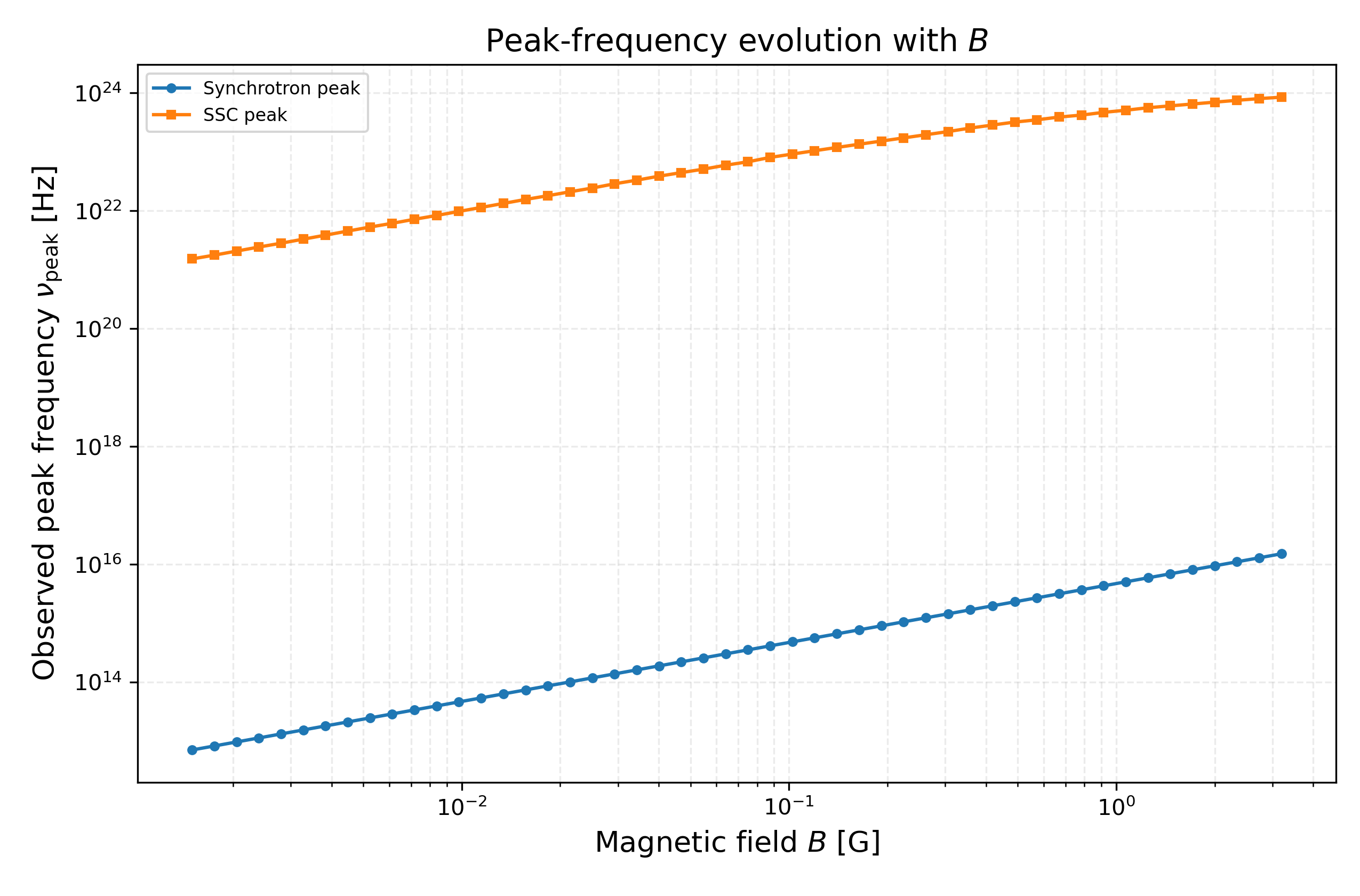}
					\caption[]{$B$}
					\label{fig:peak_frequency_B}
				\end{subfigure}
\hfill
\begin{subfigure}[t]{0.495\textwidth}
					\centering
					\includegraphics[
					width=\linewidth,
					trim=8 6 8 6,
					clip
					]{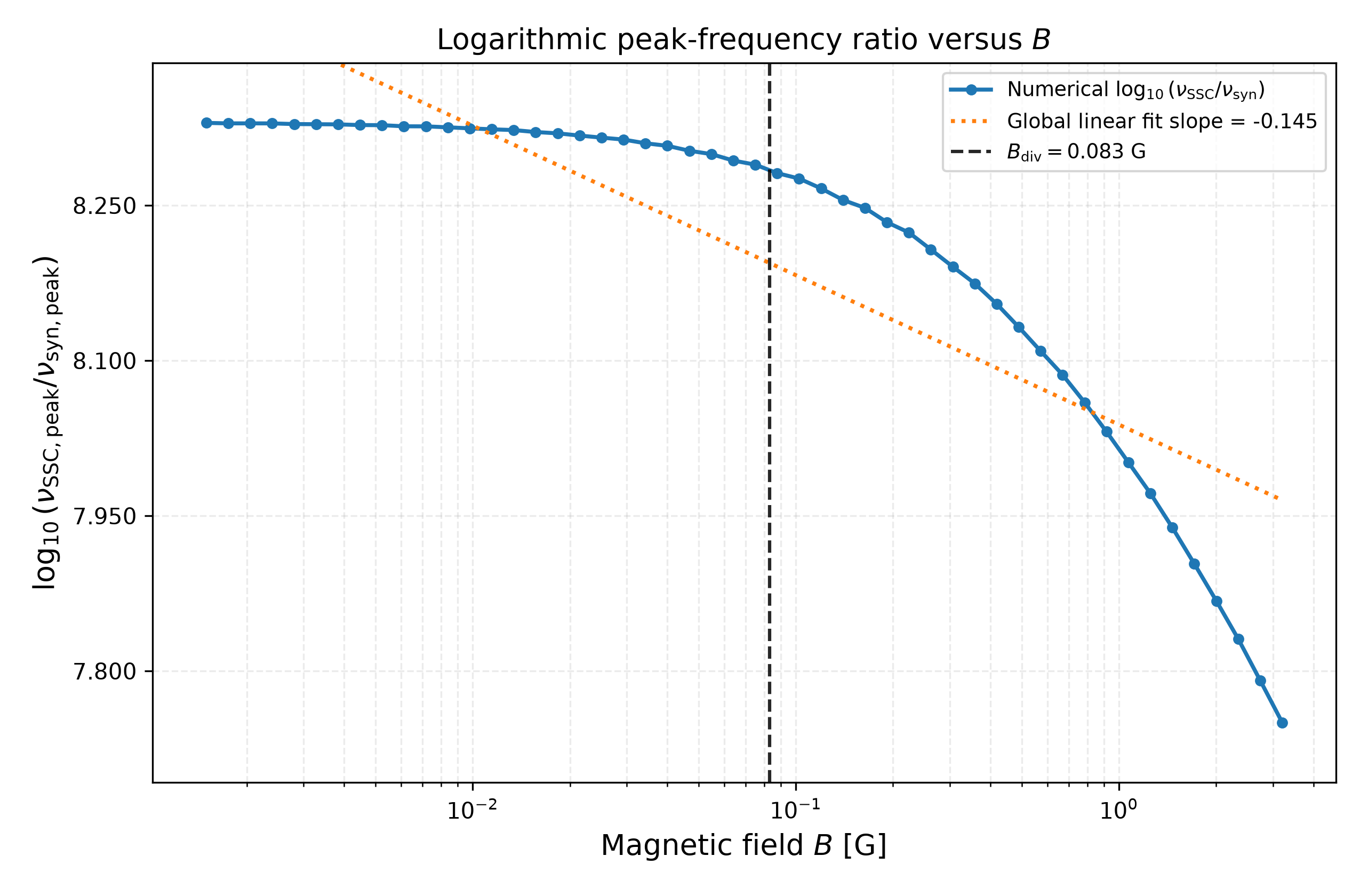}
					\caption[]{$B$}
					\label{fig:log_peak_frequency_ratio_B}
				\end{subfigure}

\end{minipage}
		\end{adjustbox}

\vspace{-1mm}

\captionsetup{font=small}
		\caption[]{
Effects of individual parameters on the two SED peak frequencies and their ratio.
The left column shows $\nu_{\rm syn,peak}$ and $\nu_{\rm SSC,peak}$ as functions of each parameter. The right column shows the corresponding $\log_{10}\!\left(\frac{\nu_{\rm SSC,peak}}{\nu_{\rm syn,peak}}\right)$.
The vertical dashed line in panel (j) marks $B_{\rm div}\simeq0.083\,{\rm G}$, where the peak-frequency ratio is $10\%$ below its Thomson reference value. The orange \submissionrev{dotted} line is a linear fit over the full scan range.
}

\label{fig:peak_frequency_all}
	\end{figure*}

Under the model assumptions in Appendix~\ref{sec:radiation_basics}, we vary one emission-region model parameter at a time while keeping the others fixed. We examine its effects on $\nu_{\rm syn,peak}$, $\nu_{\rm SSC,peak}$, and $\frac{\nu_{\rm SSC,peak}}{\nu_{\rm syn,peak}}$.

\subsection{Effects of $D_L$, $k$, and $R_b$ on $\nu_{\rm syn,peak}$ and $\nu_{\rm SSC,peak}$}

We examine the individual effects of $D_L$, $k$, and $R_b$ on $\nu_{\rm syn,peak}$ and $\nu_{\rm SSC,peak}$, keeping all other independent parameters fixed.
For Syn emission, we substitute Eq.~\eqref{eq:electron_distribution_k} into Eq.~\eqref{eq:syn_emissivity_k}. Using Eqs.~\eqref{eq:syn_luminosity_k} and~\eqref{eq:emission_region_volume_k} then gives
\begin{equation}
		\begin{aligned}
			L'_{\rm syn,\nu'}
			&=
			V'\int_{\gamma_{\min}}^{\gamma_{\max}}
			kf(\gamma)P'_{\rm syn,\nu'}(\gamma)
			\,{\rm d}\gamma
			\\[4pt]
			&=
			\frac{4\pi}{3}kR_b^3
			\int_{\gamma_{\min}}^{\gamma_{\max}}
			f(\gamma)P'_{\rm syn,\nu'}(\gamma)
			\,{\rm d}\gamma
			\\[4pt]
			&\propto kR_b^3\submissionrev{,}
		\end{aligned}
		\label{eq:syn_spectral_shape_DkRb}
	\end{equation}
where  $P'_{\rm syn,\nu'}(\gamma)$ has been averaged over the pitch-angle distribution.
We keep the magnetic field, electron spectral shape, and integration limits fixed. At a given frequency, the integral is then independent of $k$ and $R_b$.
These parameters therefore change only the Syn amplitude through the frequency-independent factor $kR_b^3$.

For SSC emission, Eqs.~\eqref{eq:syn_photon_spectral_energy_density_k} and~\eqref{eq:photon_density_energy_relation_k} together with Eq.~\eqref{eq:syn_spectral_shape_DkRb} give
\begin{equation}
		\begin{aligned}
			n'_{\rm ph}(\nu'_{\rm seed})
			&=
			\frac{u'_{\rm syn,\nu'_{\rm seed}}}
			{h\nu'_{\rm seed}}
			\\[4pt]
			&\simeq
			\frac{3L'_{\rm syn,\nu'_{\rm seed}}}
			{4\pi R_b^2ch\nu'_{\rm seed}}
			\\[4pt]
			&\propto
			\frac{kR_b^3}{R_b^2}
			=kR_b.
		\end{aligned}
		\label{eq:seed_spectral_shape_DkRb}
	\end{equation}
	This scaling holds at every fixed seed photon frequency, so only the normalization of the seed photon spectrum changes, while its shape remains unchanged.

At fixed electron energy and incident and outgoing photon frequencies, the scattering kernel in Eq.~\eqref{eq:IC_kernel_definition_k} is independent of $k$ and $R_b$.
Equations~\eqref{eq:IC_spectral_power_general_k} and~\eqref{eq:seed_spectral_shape_DkRb} give
\begin{equation}
		\begin{aligned}
			P'_{\rm IC,\nu'}(\gamma)
			&=
			c\int_0^\infty
			n'_{\rm ph}(\nu'_{\rm seed})
			\Psi_{\rm IC}(\gamma,\nu'_{\rm seed},\nu')
			\,{\rm d}\nu'_{\rm seed}
			\\[4pt]
			&\propto kR_b.
		\end{aligned}
		\label{eq:IC_spectral_power_scaling_DkRb}
	\end{equation}
Substituting Eq.~\eqref{eq:IC_spectral_power_scaling_DkRb} into Eq.~\eqref{eq:ssc_spectral_luminosity_k} gives
\begin{equation}
		\begin{aligned}
			L'_{\rm SSC,\nu'}
			&=
			V'\int_{\gamma_{\min}}^{\gamma_{\max}}
			kf(\gamma)P'_{\rm IC,\nu'}(\gamma)
			\,{\rm d}\gamma
			\\[4pt]
			&=
			\frac{4\pi}{3}kR_b^3
			\int_{\gamma_{\min}}^{\gamma_{\max}}
			f(\gamma)P'_{\rm IC,\nu'}(\gamma)
			\,{\rm d}\gamma
			\\[4pt]
			&\propto
			kR_b^3(kR_b)
			=k^2R_b^4.
		\end{aligned}
		\label{eq:ssc_spectral_shape_DkRb}
	\end{equation}
The scaling factors in Eqs.~\eqref{eq:syn_spectral_shape_DkRb} and~\eqref{eq:ssc_spectral_shape_DkRb} are independent of frequency. Therefore, varying $k$ or $R_b$ changes only the SED amplitude, while the comoving peak frequencies $\nu'_{\rm syn,peak}$ and $\nu'_{\rm SSC,peak}$ remain unchanged.
Because the scattering kernel does not depend on $k$ or $R_b$, this conclusion remains valid when KN effects are included.

In the observer frame, the factor $D_L^{-2}$ in Eqs.~\eqref{eq:syn_peak_flux_transform_k} and~\eqref{eq:ssc_peak_flux_transform_k} changes only the flux normalization and leaves the peak frequencies unchanged.
From Eq.~\eqref{eq:syn_frequency_doppler}, $\nu_{\rm syn,peak}$ and $\nu_{\rm SSC,peak}$ satisfy
\begin{equation}
		\nu_{\rm syn,peak}
		=
		\frac{\delta_D}{1+z}\nu'_{\rm syn,peak},
		\qquad
		\nu_{\rm SSC,peak}
		=
		\frac{\delta_D}{1+z}\nu'_{\rm SSC,peak}.
		\label{eq:peak_frequency_mapping_DkRb}
	\end{equation}
With $\delta_D$ and $z$ fixed, unchanged $\nu'_{\rm syn,peak}$ and $\nu'_{\rm SSC,peak}$ give unchanged $\nu_{\rm syn,peak}$ and $\nu_{\rm SSC,peak}$. Thus,
\begin{equation}
		\nu_{\rm syn,peak}\propto x^0,
		\qquad
		\nu_{\rm SSC,peak}\propto x^0,
		\qquad
		x\in\{D_L,k,R_b\}.
		\label{eq:peak_frequency_scaling_DkRb}
	\end{equation}
The common frequency transformation factor for the two peaks therefore cancels in their ratio, giving
\begin{equation}
		\frac{\nu_{\rm SSC,peak}}
		{\nu_{\rm syn,peak}}
		=
		\frac{\nu'_{\rm SSC,peak}}
		{\nu'_{\rm syn,peak}}
		\propto x^0,
		\qquad
		x\in\{D_L,k,R_b\}.
		\label{eq:peak_frequency_ratio_scaling_DkRb}
	\end{equation}
Equation~\eqref{eq:peak_frequency_scaling_DkRb} explains the nearly horizontal trends of $\nu_{\rm syn,peak}$ and $\nu_{\rm SSC,peak}$ in Fig.~\ref{fig:peak_frequency_all}\subref{fig:peak_frequency_DL}, \subref{fig:peak_frequency_k}, and \subref{fig:peak_frequency_Rb}. Equation~\eqref{eq:peak_frequency_ratio_scaling_DkRb} explains the nearly constant peak-frequency ratio $\frac{\nu_{\rm SSC,peak}}{\nu_{\rm syn,peak}}$ in Fig.~\ref{fig:peak_frequency_all}\subref{fig:log_peak_frequency_ratio_DL}, \subref{fig:log_peak_frequency_ratio_k}, and \subref{fig:log_peak_frequency_ratio_Rb}.

\subsection{Effects of Doppler factor $\delta_D$ on $\nu_{\rm syn,peak}$ and $\nu_{\rm SSC,peak}$}
When $\delta_D$ is varied, Eq.~\eqref{eq:peak_frequency_mapping_DkRb} gives
\begin{equation}
		\nu_{\rm syn,peak}\propto\delta_D,
		\qquad
		\nu_{\rm SSC,peak}\propto\delta_D.
		\label{eq:peak_frequency_scaling_deltaD}
	\end{equation}
Equation~\eqref{eq:peak_frequency_scaling_deltaD} shows that both peak frequencies are proportional to $\delta_D$, with log--log slopes of $1$. This agrees with the shift of both peaks to higher frequencies as $\delta_D$ increases in Fig.~\ref{fig:peak_frequency_all}\subref{fig:peak_frequency_deltaD}.

The observer-frame peak-frequency ratio $\frac{\nu_{\rm SSC,peak}}{\nu_{\rm syn,peak}}$ therefore remains constant:
\begin{equation}
		\frac{\nu_{\rm SSC,peak}}
		{\nu_{\rm syn,peak}}
		\propto\delta_D^0.
		\label{eq:frequency_ratio_deltaD}
	\end{equation}
Equation~\eqref{eq:frequency_ratio_deltaD} shows that $\frac{\nu_{\rm SSC,peak}}{\nu_{\rm syn,peak}}$ is independent of $\delta_D$, giving a log--log slope of $0$. This agrees with the horizontal trend in Fig.~\ref{fig:peak_frequency_all}\subref{fig:log_peak_frequency_ratio_deltaD}.

\subsection{Effects of the magnetic field strength $B$ on $\nu_{\rm syn,peak}$ and $\nu_{\rm SSC,peak}$}
	\label{subsec:peak_frequency_B}
We now derive how the peak frequencies and their ratio vary with $B$ to explain the trends in Fig.~\ref{fig:peak_frequency_all}\subref{fig:peak_frequency_B} and~\subref{fig:log_peak_frequency_ratio_B}.
Taking a reference magnetic field strength $B_0>0$, we set $B=\lambda B_0$, where $\lambda>0$.
Equation~\eqref{eq:syn_critical_frequency_k} gives
\begin{equation}
		\begin{aligned}
			\nu'_c(B)
			&=
			\frac{3e(\lambda B_0)\sin\alpha}{4\pi m_ec}\gamma^2
			\\
			&=
			\lambda\nu'_c(B_0).
		\end{aligned}
		\label{eq:syn_critical_frequency_rescaling_B}
	\end{equation}
	To compare corresponding positions in the spectra before and after the magnetic field changes, we set $\nu'_B=\lambda\nu'_0$, so that $\frac{\nu'}{\nu'_c}$ remains unchanged.
Substituting $B=\lambda B_0$ and Eq.~\eqref{eq:syn_critical_frequency_rescaling_B} into Eq.~\eqref{eq:syn_spectral_power_k} gives
\begin{equation}
		\begin{aligned}
			P'_{\rm syn,\nu'_B}(\gamma,\alpha;B)
			&=
			\frac{\sqrt{3}e^3\lambda B_0\sin\alpha}{m_ec^2}
			F\left(
			\frac{\lambda\nu'_0}{\lambda\nu'_c(B_0)}
			\right)
			\\[4pt]
			&=
			\lambda
			\frac{\sqrt{3}e^3B_0\sin\alpha}{m_ec^2}
			F\left(
			\frac{\nu'_0}{\nu'_c(B_0)}
			\right)
			\\[4pt]
			&=
			\lambda P'_{\rm syn,\nu'_0}(\gamma,\alpha;B_0).
		\end{aligned}
		\label{eq:syn_spectral_power_rescaling_B}
	\end{equation}
Substituting Eq.~\eqref{eq:syn_spectral_power_rescaling_B} into Eq.~\eqref{eq:syn_pitch_angle_average_k} gives
\begin{equation}
		\begin{aligned}
			P'_{\rm syn,\nu'_B}(\gamma;B)
			&=
			\frac{1}{2}\int_0^\pi
			P'_{\rm syn,\nu'_B}(\gamma,\alpha;B)
			\sin\alpha\,{\rm d}\alpha
			\\[4pt]
			&=
			\frac{\lambda}{2}\int_0^\pi
			P'_{\rm syn,\nu'_0}(\gamma,\alpha;B_0)
			\sin\alpha\,{\rm d}\alpha
			\\[4pt]
			&=
			\lambda P'_{\rm syn,\nu'_0}(\gamma;B_0).
		\end{aligned}
		\label{eq:syn_pitch_average_rescaling_B}
	\end{equation}
Substituting Eq.~\eqref{eq:syn_pitch_average_rescaling_B} into Eq.~\eqref{eq:syn_emissivity_k}, and then substituting the result into Eq.~\eqref{eq:syn_luminosity_k}, gives
\begin{equation}
		\begin{aligned}
			L'_{\rm syn,\nu'_B}(B)
			&=
			V'\int_{\gamma_{\min}}^{\gamma_{\max}}
			n_e(\gamma)P'_{\rm syn,\nu'_B}(\gamma;B)
			\,{\rm d}\gamma
			\\[4pt]
			&=
			\lambda V'
			\int_{\gamma_{\min}}^{\gamma_{\max}}
			n_e(\gamma)P'_{\rm syn,\nu'_0}(\gamma;B_0)
			\,{\rm d}\gamma
			\\[4pt]
			&=
			\lambda L'_{\rm syn,\nu'_0}(B_0).
		\end{aligned}
		\label{eq:syn_luminosity_scaling_B}
	\end{equation}
Multiplying both sides of Eq.~\eqref{eq:syn_luminosity_scaling_B} by their corresponding frequencies gives the SED scaling:
\begin{equation}
		\begin{aligned}
			\nu'_B L'_{\rm syn,\nu'_B}(B)
			&=
			(\lambda\nu'_0)
			\left[\lambda L'_{\rm syn,\nu'_0}(B_0)\right]
			\\[4pt]
			&=
			\lambda^2
			\nu'_0 L'_{\rm syn,\nu'_0}(B_0).
		\end{aligned}
		\label{eq:syn_sed_rescaling_B}
	\end{equation}
Equation~\eqref{eq:syn_sed_rescaling_B} scales the SED frequency and amplitude by $\lambda$ and $\lambda^2$, respectively. The peak frequency therefore satisfies
\begin{equation}
		\nu'_{\rm syn,peak}(B)
		=
		\lambda\nu'_{\rm syn,peak}(B_0).
		\label{eq:syn_comoving_peak_rescaling_B}
	\end{equation}
With $\delta_D$ and $z$ fixed, Eq.~\eqref{eq:peak_frequency_mapping_DkRb} gives
\begin{equation}
		\begin{aligned}
			\nu_{\rm syn,peak}(B)
			&=
			\frac{\delta_D}{1+z}\nu'_{\rm syn,peak}(B)
			\\[4pt]
			&=
			\lambda\frac{\delta_D}{1+z}
			\nu'_{\rm syn,peak}(B_0)
			\\[4pt]
			&=
			\frac{B}{B_0}\nu_{\rm syn,peak}(B_0).
		\end{aligned}
		\label{eq:syn_peak_rescaling_B}
	\end{equation}
Therefore,
\begin{equation}
		\nu_{\rm syn,peak}\propto B.
		\label{eq:syn_peak_scaling_B}
	\end{equation}
For SSC emission, we compare the seed photon frequencies $\nu'_{s,0}$ at $B_0$ and $\nu'_{s,B}=\lambda\nu'_{s,0}$ at $B=\lambda B_0$.
Substituting Eq.~\eqref{eq:syn_luminosity_scaling_B} into Eq.~\eqref{eq:syn_photon_spectral_energy_density_k} gives the scaling relation for the seed-photon spectral energy density:
\begin{equation}
		\begin{aligned}
			u'_{\rm syn,\nu'_{s,B}}(B)
			&=
			\frac{3L'_{\rm syn,\nu'_{s,B}}(B)}
			{4\pi R_b^2c}
			\\[4pt]
			&=
			\lambda
			\frac{3L'_{\rm syn,\nu'_{s,0}}(B_0)}
			{4\pi R_b^2c}
			\\[4pt]
			&=
			\lambda u'_{\rm syn,\nu'_{s,0}}(B_0).
		\end{aligned}
		\label{eq:seed_energy_density_rescaling_B}
	\end{equation}
Substituting Eq.~\eqref{eq:seed_energy_density_rescaling_B} into Eq.~\eqref{eq:photon_density_energy_relation_k} gives
\begin{equation}
		\begin{aligned}
			n'_{\rm ph}(\nu'_{s,B};B)
			&=
			\frac{u'_{\rm syn,\nu'_{s,B}}(B)}
			{h\nu'_{s,B}}
			\\[4pt]
			&=
			\frac{\lambda u'_{\rm syn,\nu'_{s,0}}(B_0)}
			{h\lambda\nu'_{s,0}}
			\\[4pt]
			&=
			n'_{\rm ph}(\nu'_{s,0};B_0).
		\end{aligned}
		\label{eq:seed_spectrum_rescaling_B}
	\end{equation}
Thus, the photon number density per unit frequency remains unchanged at corresponding frequencies.
Below, we  derive the SSC scaling relations in the Thomson limit and use ${\rm T}$ to label quantities evaluated in this limit.
For an isotropic seed photon field and ultrarelativistic electrons, the effective differential scattering cross section is
\begin{equation}
		\frac{{\rm d}\overline{\sigma}_{\rm T}}{{\rm d}\nu'}
		(\gamma,\nu'_s,\nu')
		=
		\frac{3\sigma_{\rm T}}{4\gamma^2\nu'_s}
		G_{\rm T}(q),
		\label{eq:Thomson_differential_cross_section_B}
	\end{equation}
where $q=\frac{\nu'}{4\gamma^2\nu'_s}$, and $\nu'_s$ and $\nu'$ are the seed and scattered photon frequencies in the comoving frame, respectively. The function $G_{\rm T}(q)$ is given by
\begin{equation}
		G_{\rm T}(q)=
		\begin{cases}
			2q\ln q+(1+2q)(1-q),
			& \displaystyle\frac{1}{4\gamma^2}\le q\le1,
			\\[4pt]
			0, & \text{otherwise}.
		\end{cases}
		\label{eq:Thomson_spectral_function_B}
	\end{equation}
Substituting the corresponding scattered photon frequency $\nu'_B=\lambda\nu'_0$ and seed photon frequency $\nu'_{s,B}=\lambda\nu'_{s,0}$ into the definition of the Thomson variable $q_{\rm T}$ gives
	\begin{equation}
		q_{\rm T}
		=\frac{\nu'_B}{4\gamma^2\nu'_{\rm s,B}}
		=\frac{\lambda\nu'_0}{4\gamma^2\lambda\nu'_{s,0}}
		=\frac{\nu'_0}{4\gamma^2\nu'_{s,0}}.
	\label{eq:Thomson_q_rescaling_B}
\end{equation}
Let $q_0\equiv\frac{\nu'_0}{4\gamma^2\nu'_{s,0}}$ denote the Thomson scattering variable at the reference magnetic field strength $B_0$.
Equation~\eqref{eq:Thomson_q_rescaling_B} gives $q_{\rm T}=q_0$ at the corresponding frequencies, so the value of the kernel $G_{\rm T}$ remains unchanged.
Substituting $q_{\rm T}=q_0$ and $\nu'_{s,B}=\lambda\nu'_{s,0}$ into Eq.~\eqref{eq:Thomson_differential_cross_section_B} gives
\begin{equation}
		\begin{aligned}
			\left.
			\frac{{\rm d}\overline{\sigma}_{\rm T}}{{\rm d}\nu'}
			(\gamma,\nu'_{s,B},\nu')
			\right|_{\nu'=\nu'_B}
			&=
			\frac{3\sigma_{\rm T}}
			{4\gamma^2\lambda\nu'_{s,0}}
			G_{\rm T}(q_0)
			\\[4pt]
			&=
			\frac{1}{\lambda}
			\left.
			\frac{{\rm d}\overline{\sigma}_{\rm T}}{{\rm d}\nu'}
			(\gamma,\nu'_{s,0},\nu')
			\right|_{\nu'=\nu'_0}.
		\end{aligned}
		\label{eq:Thomson_cross_section_rescaling_B}
	\end{equation}
In Eq.~\eqref{eq:IC_kernel_definition_k}, we set $\nu'_{\rm seed}=\nu'_{s,B}$ and $\nu'=\nu'_B$. Substituting Eq.~\eqref{eq:Thomson_cross_section_rescaling_B} then gives
\begin{equation}
		\begin{aligned}
			\Psi_{\rm T}(\gamma,\nu'_{s,B},\nu'_B)
			&=
			h\nu'_B
			\left.
			\frac{{\rm d}\overline{\sigma}_{\rm T}}{{\rm d}\nu'}
			(\gamma,\nu'_{s,B},\nu')
			\right|_{\nu'=\nu'_B}
			\\[4pt]
			&=
			h\lambda\nu'_0\,\frac{1}{\lambda}
			\left.
			\frac{{\rm d}\overline{\sigma}_{\rm T}}{{\rm d}\nu'}
			(\gamma,\nu'_{s,0},\nu')
			\right|_{\nu'=\nu'_0}
			\\[4pt]
			&=
			\Psi_{\rm T}(\gamma,\nu'_{s,0},\nu'_0).
		\end{aligned}
		\label{eq:Thomson_kernel_homogeneity_B}
	\end{equation}
In Eq.~\eqref{eq:IC_spectral_power_general_k}, the change of variables $\nu'_{\rm seed}=\lambda\nu'_{s,0}$ gives ${\rm d}\nu'_{\rm seed}=\lambda\,{\rm d}\nu'_{s,0}$.
Combining Eqs.~\eqref{eq:seed_spectrum_rescaling_B} and~\eqref{eq:Thomson_kernel_homogeneity_B} gives
\begin{equation}
		\begin{aligned}
			P_{\rm IC,\nu'_B}^{\prime\,{\rm T}}(\gamma;B)
			&=
			c\int_0^\infty
			n'_{\rm ph}(\nu'_{\rm seed};B)
			\Psi_{\rm T}(\gamma,\nu'_{\rm seed},\nu'_B)
			\,{\rm d}\nu'_{\rm seed}
			\\[4pt]
			&=
			\lambda c\int_0^\infty
			n'_{\rm ph}(\nu'_{s,0};B_0)
			\Psi_{\rm T}(\gamma,\nu'_{s,0},\nu'_0)
			\,{\rm d}\nu'_{s,0}
			\\[4pt]
			&=
			\lambda
			P_{\rm IC,\nu'_0}^{\prime\,{\rm T}}(\gamma;B_0).
		\end{aligned}
		\label{eq:IC_spectral_power_rescaling_B}
	\end{equation}
Substituting Eq.~\eqref{eq:IC_spectral_power_rescaling_B} into Eq.~\eqref{eq:ssc_spectral_luminosity_k} gives
\begin{equation}
		\begin{aligned}
			L_{\rm SSC,\nu'_B}^{\prime\,{\rm T}}(B)
			&=
			V'\int_{\gamma_{\min}}^{\gamma_{\max}}
			n_e(\gamma)
			P_{\rm IC,\nu'_B}^{\prime\,{\rm T}}(\gamma;B)
			\,{\rm d}\gamma
			\\[4pt]
			&=
			\lambda V'
			\int_{\gamma_{\min}}^{\gamma_{\max}}
			n_e(\gamma)
			P_{\rm IC,\nu'_0}^{\prime\,{\rm T}}(\gamma;B_0)
			\,{\rm d}\gamma
			\\[4pt]
			&=
			\lambda
			L_{\rm SSC,\nu'_0}^{\prime\,{\rm T}}(B_0).
		\end{aligned}
		\label{eq:ssc_spectral_luminosity_rescaling_B}
	\end{equation}
Multiplying both sides of Eq.~\eqref{eq:ssc_spectral_luminosity_rescaling_B} by $\nu'_B$ gives
\begin{equation}
		\begin{aligned}
			\nu'_B L_{\rm SSC,\nu'_B}^{\prime\,{\rm T}}(B)
			&=
			(\lambda\nu'_0)
			\left[
			\lambda L_{\rm SSC,\nu'_0}^{\prime\,{\rm T}}(B_0)
			\right]
			\\[4pt]
			&=
			\lambda^2
			\nu'_0 L_{\rm SSC,\nu'_0}^{\prime\,{\rm T}}(B_0).
		\end{aligned}
		\label{eq:ssc_sed_rescaling_B}
	\end{equation}
Equation~\eqref{eq:ssc_sed_rescaling_B} has the same scaling form as the Syn relation in Eq.~\eqref{eq:syn_sed_rescaling_B}.
We apply the same procedure for finding the peak as used in deriving Eq.~\eqref{eq:syn_comoving_peak_rescaling_B}, giving
\begin{equation}
		\nu_{\rm SSC,peak}^{\prime\,{\rm T}}(B)
		=
		\lambda
		\nu_{\rm SSC,peak}^{\prime\,{\rm T}}(B_0).
		\label{eq:ssc_comoving_peak_rescaling_B}
	\end{equation}
Transforming to the observer frame gives
\begin{equation}
		\begin{aligned}
			\nu_{\rm SSC,peak}^{\rm T}(B)
			&=
			\frac{\delta_D}{1+z}
			\nu_{\rm SSC,peak}^{\prime\,{\rm T}}(B)
			\\[4pt]
			&=
			\lambda\frac{\delta_D}{1+z}
			\nu_{\rm SSC,peak}^{\prime\,{\rm T}}(B_0)
			\\[4pt]
			&=
			\frac{B}{B_0}\nu_{\rm SSC,peak}^{\rm T}(B_0).
		\end{aligned}
		\label{eq:ssc_peak_rescaling_Blow}
	\end{equation}
Therefore,
\begin{equation}
		\nu_{\rm SSC,peak}^{\rm T}\propto B.
		\label{eq:ssc_peak_scaling_Blow}
	\end{equation}
Equations~\eqref{eq:syn_peak_rescaling_B} and~\eqref{eq:ssc_peak_rescaling_Blow} show that $\frac{\nu_{\rm SSC,peak}^{\rm T}}{\nu_{\rm syn,peak}}$ remains constant:
\begin{equation}
		\begin{aligned}
			\frac{\nu_{\rm SSC,peak}^{\rm T}(B)}
			{\nu_{\rm syn,peak}(B)}
			&=
			\frac{\nu_{\rm SSC,peak}^{\rm T}(B_0)}
			{\nu_{\rm syn,peak}(B_0)}.
		\end{aligned}
		\label{eq:peak_frequency_ratio_Blow}
	\end{equation}
At low magnetic field strengths, when the scattering that dominates the SSC peak is in the Thomson limit, Eqs.~\eqref{eq:ssc_peak_scaling_Blow} and~\eqref{eq:peak_frequency_ratio_Blow} give approximate relations for the SSC peak frequency and the peak-frequency ratio, respectively.
Equations~\eqref{eq:syn_peak_scaling_B} and~\eqref{eq:ssc_peak_scaling_Blow} show that both peak frequencies are approximately proportional to $B$, so their ratio remains nearly constant. This agrees with the trends at low magnetic field strengths in Fig.~\ref{fig:peak_frequency_all}\subref{fig:peak_frequency_B} and~\subref{fig:log_peak_frequency_ratio_B}.

As $B$ increases, the Syn seed photon spectrum shifts to higher frequencies.
For a fixed electron Lorentz factor $\gamma$, the dimensionless parameter $b_{\rm KN}(B)$ that characterizes the significance of KN effects at corresponding frequencies in the seed photon spectrum satisfies
\begin{equation}
	\begin{aligned}
		b_{\rm KN}(B)
		&=
		\frac{4\gamma h\nu'_{s,B}}{m_ec^2}
		\\[4pt]
		&=
		\frac{4\gamma h\lambda\nu'_{s,0}}{m_ec^2}
		\\[4pt]
		&=
		\frac{B}{B_0}
		\frac{4\gamma h\nu'_{s,0}}{m_ec^2}
		\\[4pt]
		&\propto B,
	\end{aligned}
	\label{eq:KN_parameter_B}
\end{equation}
When $b_{\rm KN}\ll1$, KN corrections are negligible and scattering is in the Thomson limit.
When the scattering processes that dominate the SSC peak no longer satisfy this condition, KN corrections cause the scattering kernel to depart from the scaling relation in Eq.~\eqref{eq:Thomson_kernel_homogeneity_B}. Consequently, $\nu_{\rm SSC,peak}$ may also deviate from the Thomson-limit scaling relation given in Eq.~\eqref{eq:ssc_peak_scaling_Blow}.

To quantify the effect of KN corrections on $\nu_{\rm SSC,peak}$, we vary $B$ while keeping all other parameters fixed. At each value of $B$, we use the same electron distribution and seed photon field to compare the SSC peak frequencies calculated with KN corrections and with the Thomson approximation. The  inverse Compton scattering kernel including KN effects is~\cite{Finke2008}
\begin{equation}
		\Psi_{\rm IC}(\gamma,\nu'_{\rm seed},\nu')
		=
		\frac{3\sigma_{\rm T}h}{4\gamma^2}
		\frac{\nu'}{\nu'_{\rm seed}}
		G_{\rm KN}(q,b),
		\label{eq:KN_energy_weighted_kernel_B}
	\end{equation}
where  $b\equiv b_{\rm KN}$ is defined in Eq.~\eqref{eq:KN_parameter_B}, and
\begin{equation}
		q=
		\frac{\nu'}
		{4\gamma^2\nu'_{\rm seed}
			\left(1-\dfrac{h\nu'}{\gamma m_ec^2}\right)},
		\label{eq:KN_q_definition_B}
	\end{equation}
The quantity $G_{\rm KN}$ in Eq.~\eqref{eq:KN_energy_weighted_kernel_B} is defined as
\begin{equation}
		G_{\rm KN}(q,b)=
		\begin{cases}
			2q\ln q+(1+2q)(1-q)
			+\dfrac{(bq)^2(1-q)}{2(1+bq)},
			& \displaystyle\frac{1}{4\gamma^2}\le q\le1,
			\\[4pt]
			0, & \text{otherwise}.
		\end{cases}
		\label{eq:KN_spectral_function_B}
	\end{equation}

We substitute Eq.~\eqref{eq:KN_energy_weighted_kernel_B} into Eq.~\eqref{eq:IC_spectral_power_general_k} to obtain the single-electron spectral power. Inserting this result into Eq.~\eqref{eq:ssc_spectral_luminosity_k} and multiplying by $\nu'$ gives the comoving SSC SED:
\begin{equation}
		\begin{aligned}
			\nu'L'_{\rm SSC,\nu'}(B)
			&=
			cV'\nu'
			\int_{\gamma_{\min}}^{\gamma_{\max}}
			n_e(\gamma)
			\left[
			\int_0^\infty
			n'_{\rm ph}(\nu'_{\rm seed};B)
			\Psi_{\rm IC}
			(\gamma,\nu'_{\rm seed},\nu')
			\,{\rm d}\nu'_{\rm seed}
			\right]
			{\rm d}\gamma
			\\[4pt]
			&=
			\frac{3\sigma_{\rm T}hcV'}{4}\,\nu'^2
			\int_{\gamma_{\min}}^{\gamma_{\max}}
			\frac{n_e(\gamma)}{\gamma^2}
			\left[
			\int_0^\infty
			\frac{n'_{\rm ph}(\nu'_{\rm seed};B)}
			{\nu'_{\rm seed}}
			G_{\rm KN}(q,b)
			\,{\rm d}\nu'_{\rm seed}
			\right]
			{\rm d}\gamma.
		\end{aligned}
		\label{eq:ssc_KN_sed_integral_B}
	\end{equation}
Equation~\eqref{eq:seed_spectrum_rescaling_B} and ${\rm d}\nu'_{\rm seed}=\lambda\,{\rm d}\nu'_{s,0}$ give
\begin{equation}
		\begin{aligned}
			\frac{n'_{\rm ph}(\nu'_{\rm seed};B)}
			{\nu'_{\rm seed}}
			\,{\rm d}\nu'_{\rm seed}
			&= 
			\frac{n'_{\rm ph}(\nu'_{s,0};B_0)}{\lambda\nu'_{s,0}}
			\,\lambda\,{\rm d}\nu'_{s,0}
			\\[4pt]
			&=
			\frac{n'_{\rm ph}(\nu'_{s,0};B_0)}{\nu'_{s,0}}
			\,{\rm d}\nu'_{s,0}.
		\end{aligned}
		\label{eq:KN_seed_measure_rescaling_B}
	\end{equation}
Substituting $\nu'=\lambda\nu'_0$ and $\nu'_{\rm seed}=\lambda\nu'_{s,0}$ into Eqs.~\eqref{eq:KN_parameter_B} and~\eqref{eq:KN_q_definition_B} gives the transformed kernel parameters
\begin{equation}
		\begin{aligned}
			b_\lambda
			&=
			\frac{4\gamma h\lambda\nu'_{s,0}}{m_ec^2},
			\\[4pt]
			q_\lambda
			&=
			\frac{\nu'_0}
			{4\gamma^2\nu'_{s,0}
				\left(1-\dfrac{\lambda h\nu'_0}{\gamma m_ec^2}\right)}.
		\end{aligned}
		\label{eq:KN_kernel_arguments_rescaling_B}
	\end{equation}
We substitute Eqs.~\eqref{eq:KN_seed_measure_rescaling_B} and~\eqref{eq:KN_kernel_arguments_rescaling_B} into Eq.~\eqref{eq:ssc_KN_sed_integral_B}. Using $\nu'=\lambda\nu'_0$, we obtain
\begin{equation}
		\left[
		\nu'L'_{\rm SSC,\nu'}(B)
		\right]_{\nu'=\lambda\nu'_0}
		=
		\frac{3\sigma_{\rm T}hcV'}{4}
		\lambda^2\mathcal A_{\rm KN}(\nu'_0;\lambda)\submissionrev{,}
		\label{eq:ssc_KN_sed_rescaling_B}
	\end{equation}
where
\begin{equation}
		\begin{aligned}
			\mathcal A_{\rm KN}(\nu'_0;\lambda)
			\equiv{}&
			(\nu'_0)^2
			\int_{\gamma_{\min}}^{\gamma_{\max}}
			\frac{n_e(\gamma)}{\gamma^2}
			\left[
			\int_0^\infty
			\frac{n'_{\rm ph}(\nu'_{s,0};B_0)}{\nu'_{s,0}}
			G_{\rm KN}(q_\lambda,b_\lambda)
			\,{\rm d}\nu'_{s,0}
			\right]
			{\rm d}\gamma.
		\end{aligned}
		\label{eq:KN_scaled_sed_function_B}
	\end{equation}
Equation~\eqref{eq:ssc_KN_sed_rescaling_B} shows that, beyond the overall factor $\lambda^2$, the shape and peak position of $\mathcal A_{\rm KN}(\nu'_0;\lambda)$ may also change with $\lambda$. Thus, scaling $B$ by a factor of $\lambda$ does not necessarily scale $\nu_{\rm SSC,peak}$ by the same factor, so $\nu_{\rm SSC,peak}$ is generally no longer strictly proportional to $B$.

We obtain the Thomson reference by replacing $G_{\rm KN}(q,b)$ in Eq.~\eqref{eq:ssc_KN_sed_integral_B} with $G_{\rm T}(q_{\rm T})$ from Eq.~\eqref{eq:Thomson_spectral_function_B}.
\submissionrev{We then set $\nu'=\lambda\nu'_0$ and $\nu'_{\rm seed}=\lambda\nu'_{s,0}$.} Equations~\eqref{eq:Thomson_q_rescaling_B} and~\eqref{eq:KN_seed_measure_rescaling_B} then show that, for fixed $\nu'_0$, the double integral in the second line of Eq.~\eqref{eq:ssc_KN_sed_integral_B} is independent of $\lambda$. Thus, the SED depends on $\lambda$ only through the factor $\nu'^2=\lambda^2(\nu'_0)^2$ multiplying the double integral, giving

\begin{equation}
		\left[
		\nu'L_{\rm SSC,\nu'}^{\prime\,\rm T}(B)
		\right]_{\nu'=\lambda\nu'_0}
		=
		\frac{3\sigma_{\rm T}hcV'}{4}
		\lambda^2\mathcal A_{\rm T}(\nu'_0)\submissionrev{,}
		\label{eq:ssc_Thomson_sed_reference_B}
	\end{equation}
where
\begin{equation}
		\begin{aligned}
			\mathcal A_{\rm T}(\nu'_0)
			\equiv{}&
			(\nu'_0)^2
			\int_{\gamma_{\min}}^{\gamma_{\max}}
			\frac{n_e(\gamma)}{\gamma^2}
			\left[
			\int_0^\infty
			\frac{n'_{\rm ph}(\nu'_{s,0};B_0)}{\nu'_{s,0}}
			G_{\rm T}\!\left(
			\frac{\nu'_0}{4\gamma^2\nu'_{s,0}}
			\right)
			\,{\rm d}\nu'_{s,0}
			\right]
			{\rm d}\gamma,
		\end{aligned}
		\label{eq:Thomson_scaled_sed_function_B}
	\end{equation}

The positive, frequency-independent prefactors in Eqs.~\eqref{eq:ssc_KN_sed_rescaling_B} and~\eqref{eq:ssc_Thomson_sed_reference_B} do not affect the peak positions.
We denote the peak frequencies of $\mathcal A_{\rm KN}(\nu'_0;\lambda)$ and $\mathcal A_{\rm T}(\nu'_0)$ by $\nu_{0,\mathrm{peak}}^{\prime,\mathrm{KN}}(\lambda)$ and $\nu_{0,\mathrm{peak}}^{\prime,\mathrm{T}}$, respectively. Each peak frequency is the value of $\nu'_0>0$ at which the corresponding function reaches its maximum.
Using $\nu'=\lambda\nu'_0$, we transform to the observer frame with Eq.~\eqref{eq:syn_frequency_doppler} to obtain

\begin{equation}
    \begin{aligned}
        \nu_{\rm SSC,peak}(B)
        &=
        \frac{\delta_D}{1+z}\lambda\,
        \nu_{0,\rm peak}^{\prime\,\rm KN}(\lambda),
        \\[4pt]
        \nu_{\rm SSC,peak}^{\rm T}(B)
        &=
        \frac{\delta_D}{1+z}\lambda\,
        \nu_{0,\rm peak}^{\prime\,\rm T}.
    \end{aligned}
    \label{eq:ssc_peak_frequency_from_sed_B}
\end{equation}
Equation~\eqref{eq:ssc_peak_frequency_from_sed_B} gives the SSC peak frequencies with KN corrections and in the Thomson approximation, respectively.
With KN corrections, $\nu_{0,\mathrm{peak}}^{\prime,\mathrm{KN}}(\lambda)$ may vary with $\lambda$ and differ from the Thomson-limit value $\nu_{0,\mathrm{peak}}^{\prime,\mathrm{T}}$.
To quantify the effect of this difference on $\nu_{\rm SSC,peak}$, we define
\begin{equation}
	f_\nu(B)
	\equiv
	\frac{\nu_{\rm SSC,peak}(B)}
	{\nu_{\rm SSC,peak}^{\rm T}(B)}.
	\label{eq:B_boundary_correction_factors}
\end{equation}
Dividing the two SSC peak frequencies in Eq.~\eqref{eq:B_boundary_correction_factors} by the same $\nu_{\rm syn,peak}$ yields
\begin{equation}
	f_\nu(B)
	=
	\frac{
		\frac{\nu_{\rm SSC,peak}(B)}{\nu_{\rm syn,peak}(B)}}
	{
		\frac{\nu_{\rm SSC,peak}^{\rm T}(B)}{\nu_{\rm syn,peak}(B)}}.
	\label{eq:B_ratio_correction_factors}
\end{equation}
Thus, $|f_\nu(B)-1|$ measures the absolute value of the relative deviation of $\frac{\nu_{\rm SSC,peak}}{\nu_{\rm syn,peak}}$ from its Thomson-limit value.
In the Thomson limit, $\frac{\nu_{\rm SSC,peak}}{\nu_{\rm syn,peak}}$ is independent of $B$. Taking this Thomson-limit value as the reference, we define the low-magnetic-field regime as the range of $B$ in which the frequency ratio calculated with KN corrections deviates from the reference value by no more than $10\%$, that is,
\begin{equation}
	|f_\nu(B)-1|\le0.10.
	\label{eq:B_low_field_criterion}
	\end{equation}
For the adopted baseline parameters, the condition $f_\nu(B_{\rm div})=0.90$ gives $B_{\rm div}\simeq0.083\,{\rm G}$.
Over the scanned range with $B\le B_{\rm div}$,  $\frac{\nu_{\rm SSC,peak}}{\nu_{\rm syn,peak}}$ deviates from its Thomson-limit value by no more than $10\%$ and is therefore approximately constant, consistent with the low-magnetic-field trend shown in Fig.~\ref{fig:peak_frequency_all}\subref{fig:log_peak_frequency_ratio_B}.
This boundary magnetic field is introduced solely to define the range of validity of the approximation; it does not mark the onset of the KN effect.

Combining Eqs.~\eqref{eq:ssc_peak_rescaling_Blow} and~\eqref{eq:B_boundary_correction_factors} gives  $\nu_{\rm SSC,peak}$:
\begin{equation}
		\begin{aligned}
			\nu_{\rm SSC,peak}(B)
			&=
			f_\nu(B)\nu_{\rm SSC,peak}^{\rm T}(B)
			\\[4pt]
			&=
			f_\nu(B)\frac{B}{B_0}
			\nu_{\rm SSC,peak}^{\rm T}(B_0).
			\\[4pt]
		\end{aligned}
		\label{eq:ssc_peak_frequency_KN_B}
	\end{equation}
Combining Eqs.~\eqref{eq:syn_peak_rescaling_B} and~\eqref{eq:ssc_peak_frequency_KN_B} gives  $\frac{\nu_{\rm SSC,peak}}{\nu_{\rm syn,peak}}$:
\begin{equation}
		\begin{aligned}
			\frac{\nu_{\rm SSC,peak}(B)}
			{\nu_{\rm syn,peak}(B)}
			&=
			\frac{
				(\frac{B}{B_0})\nu_{\rm SSC,peak}^{\rm T}(B_0)f_\nu(B)}
			{
				(\frac{B}{B_0})\nu_{\rm syn,peak}(B_0)}
			\\[4pt]
			&=
			\frac{\nu_{\rm SSC,peak}^{\rm T}(B_0)}
			{\nu_{\rm syn,peak}(B_0)}
			f_\nu(B).
		\end{aligned}
		\label{eq:frequency_KN_correction_B}
	\end{equation}
With all other parameters fixed, Eqs.~\eqref{eq:ssc_peak_frequency_KN_B} and~\eqref{eq:frequency_KN_correction_B} give $\nu_{\rm SSC,peak}\propto Bf_\nu(B)$ and $\frac{\nu_{\rm SSC,peak}}{\nu_{\rm syn,peak}}\propto f_\nu(B)$, respectively.
Consequently, as $f_\nu(B)$ decreases, $\frac{\nu_{\rm SSC,peak}}{\nu_{\rm syn,peak}}$ decreases, and $\nu_{\rm SSC,peak}$ becomes increasingly suppressed relative to  $\nu_{\rm SSC,peak}^{\rm T}$ at the same $B$.
These results can be summarized as
\begin{equation}
		\begin{aligned}
			B_{\rm low}:&\quad
			\nu_{\rm syn,peak}\propto B,\quad
			\nu_{\rm SSC,peak}\propto B,\quad
			\frac{\nu_{\rm SSC,peak}}
			{\nu_{\rm syn,peak}}\propto B^0,
			\\[4pt]
			B_{\rm high}:&\quad
			\nu_{\rm syn,peak}\propto B,\quad
			\nu_{\rm SSC,peak}\propto Bf_\nu(B),\quad
			\frac{\nu_{\rm SSC,peak}}
			{\nu_{\rm syn,peak}}\propto f_\nu(B).
		\end{aligned}
		\label{eq:B_frequency_summary}
	\end{equation}
where $B_{\rm low}$ and $B_{\rm high}$ denote $B\le B_{\rm div}$ and $B>B_{\rm div}$, respectively.

\section{Analysis of differences in peak fluxes and their ratios}
\label{app:peak_flux}

\begin{figure*}[p]
	\centering

\captionsetup[subfigure]{ font=scriptsize, skip=0.5mm }

\begin{adjustbox}{ max width=\textwidth, max totalheight=0.80\textheight, center }

\begin{minipage}{0.995\textwidth}
			\centering

\begin{subfigure}[t]{0.495\textwidth}
				\centering
				\includegraphics[
				width=\linewidth,
				trim=8 6 8 6,
				clip
				]{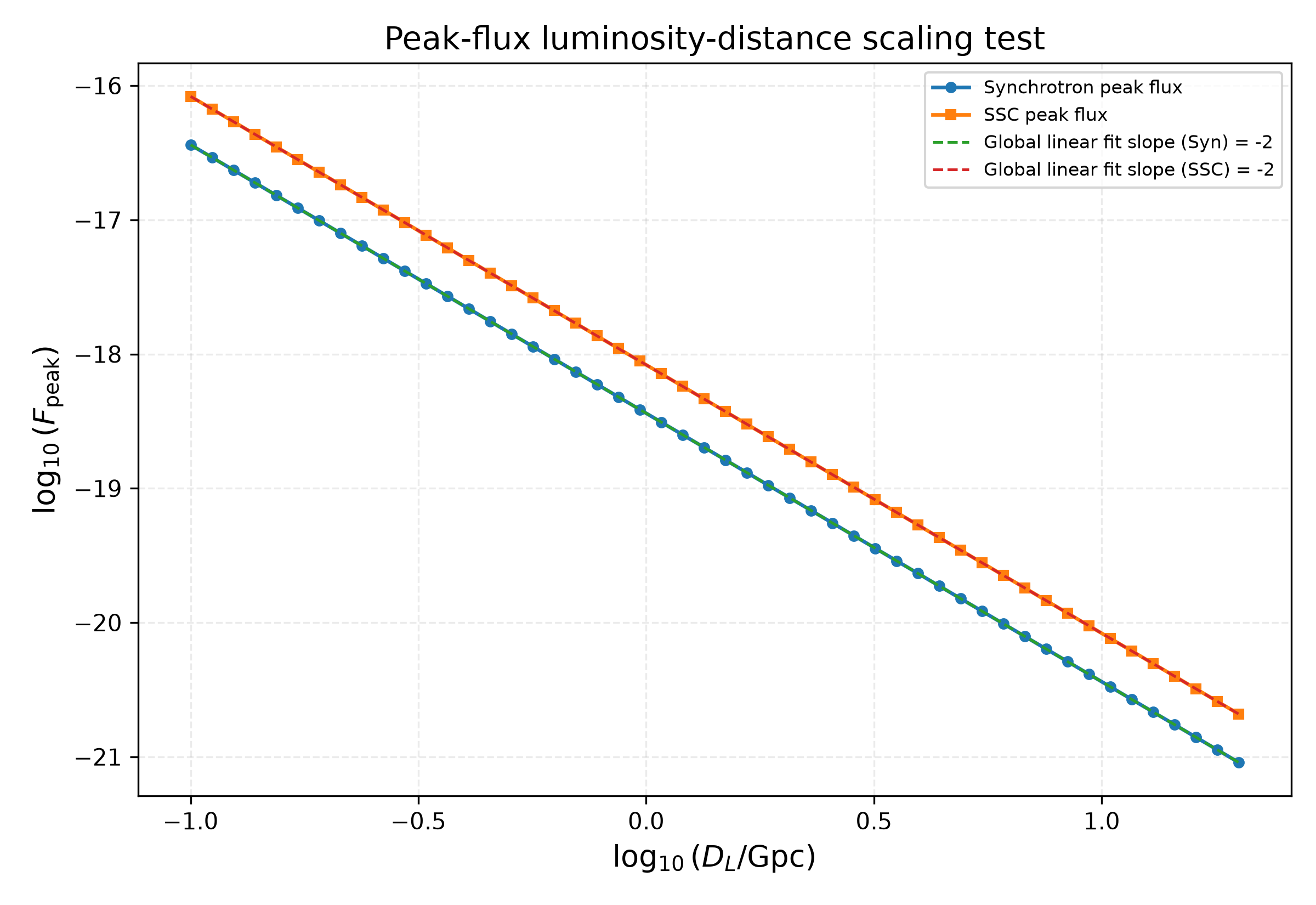}
				\caption[]{$D_L$}
				\label{fig:peak_flux_DL}
			\end{subfigure}
			\hfill
			\begin{subfigure}[t]{0.495\textwidth}
				\centering
				\includegraphics[
				width=\linewidth,
				trim=8 6 8 6,
				clip
				]{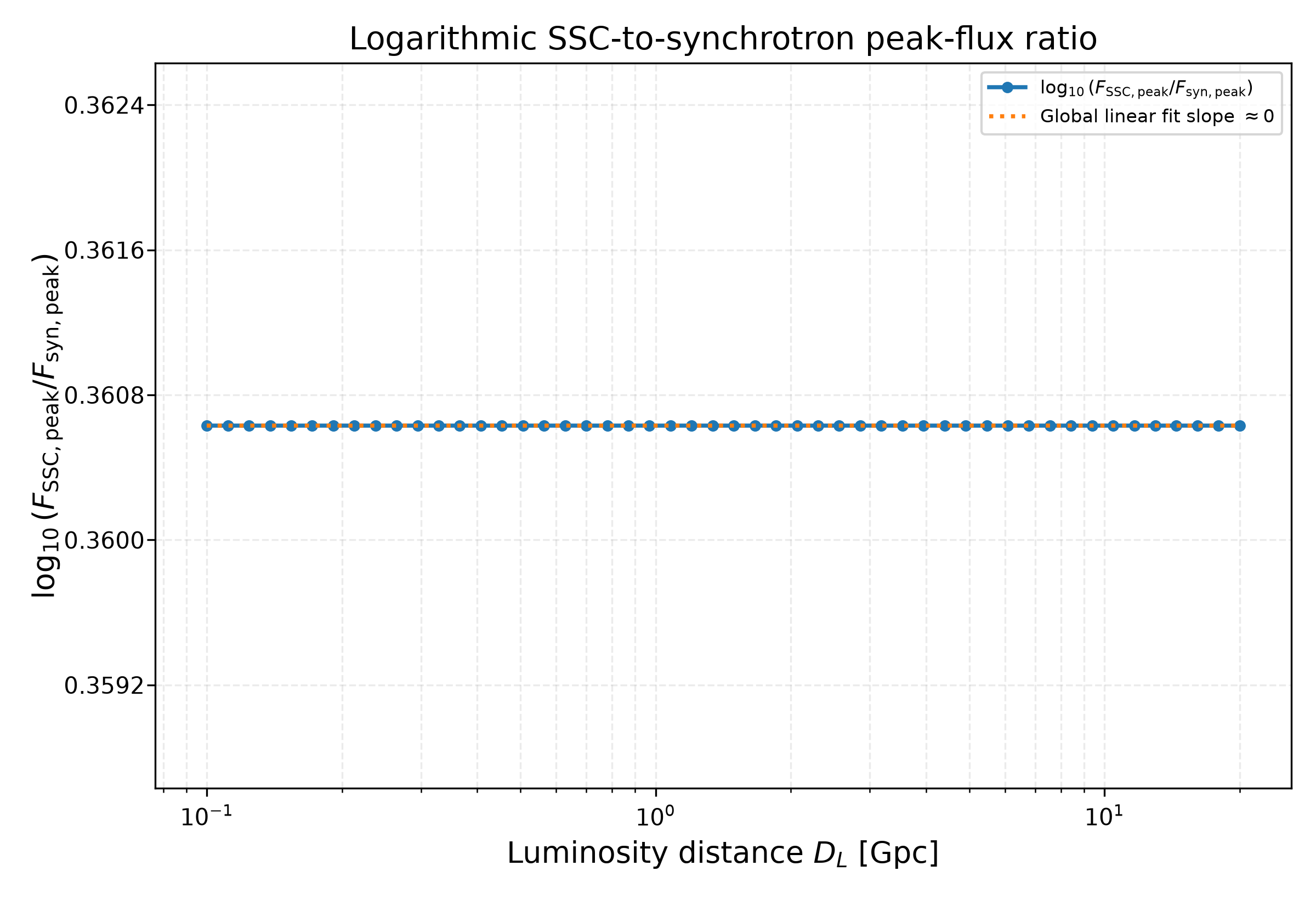}
				\caption[]{$D_L$}
				\label{fig:log_peak_flux_ratio_DL}
			\end{subfigure}

\par \vspace{0.5mm}

\begin{subfigure}[t]{0.495\textwidth}
				\centering
				\includegraphics[
				width=\linewidth,
				trim=8 6 8 6,
				clip
				]{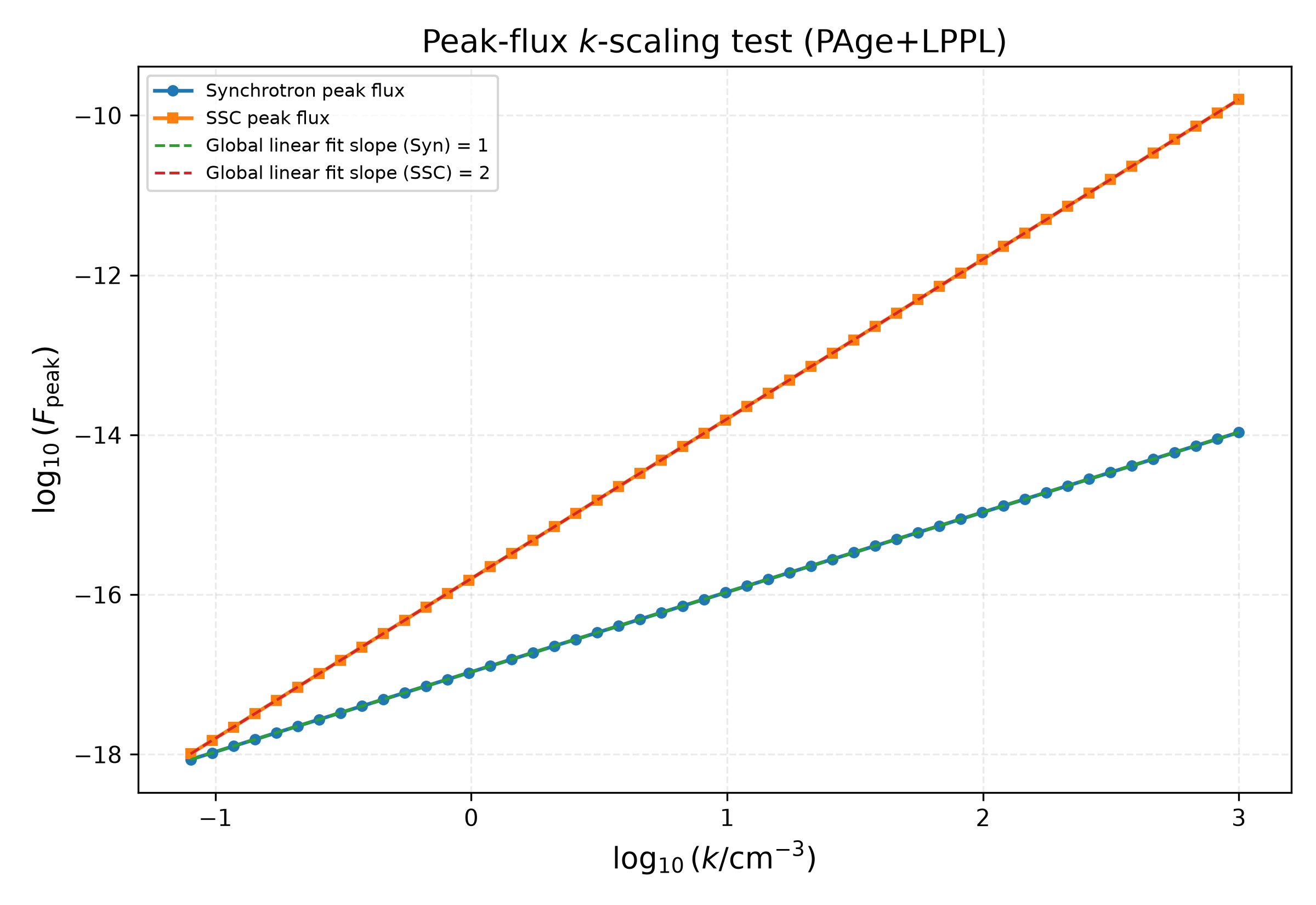}
				\caption[]{$k$}
				\label{fig:peak_flux_k}
			\end{subfigure}
			\hfill
			\begin{subfigure}[t]{0.495\textwidth}
				\centering
				\includegraphics[
				width=\linewidth,
				trim=8 6 8 6,
				clip
				]{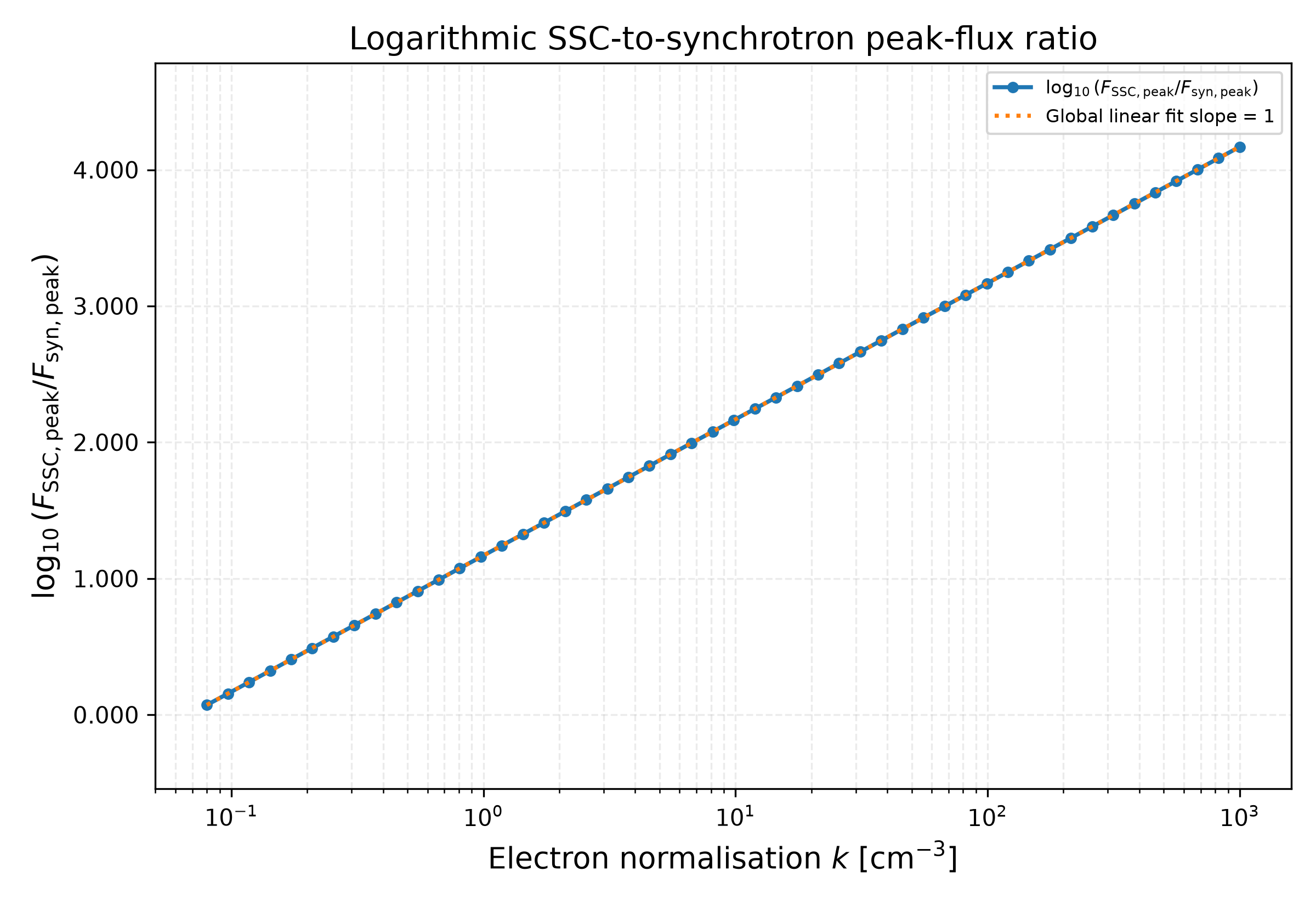}
				\caption[]{$k$}
				\label{fig:log_peak_flux_ratio_k}
			\end{subfigure}

\par \vspace{0.5mm}

\begin{subfigure}[t]{0.495\textwidth}
				\centering
				\includegraphics[
				width=\linewidth,
				trim=8 6 8 6,
				clip
				]{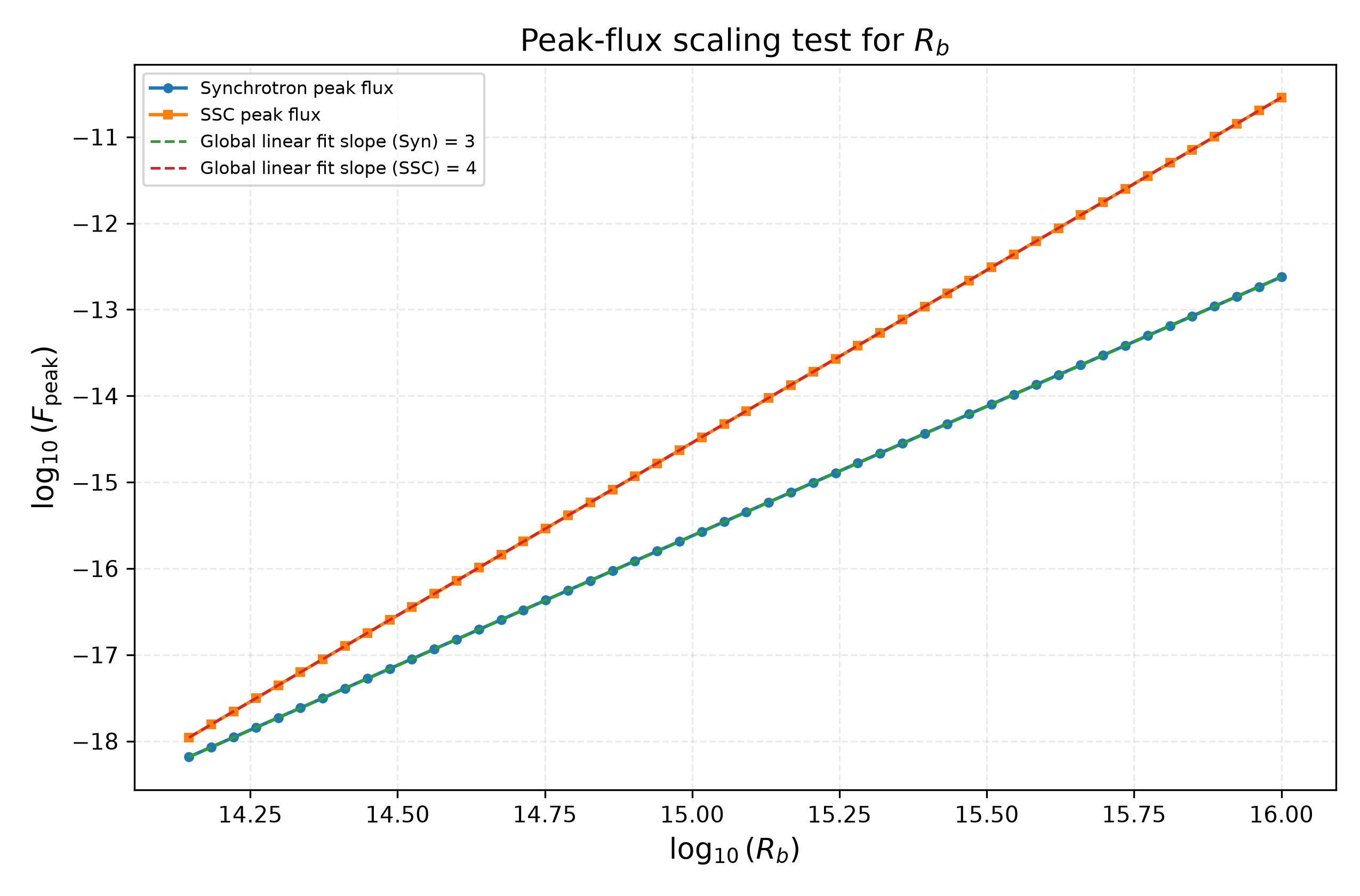}
				\caption[]{$R_b$}
				\label{fig:peak_flux_Rb}
			\end{subfigure}
			\hfill
			\begin{subfigure}[t]{0.495\textwidth}
				\centering
				\includegraphics[
				width=\linewidth,
				trim=8 6 8 6,
				clip
				]{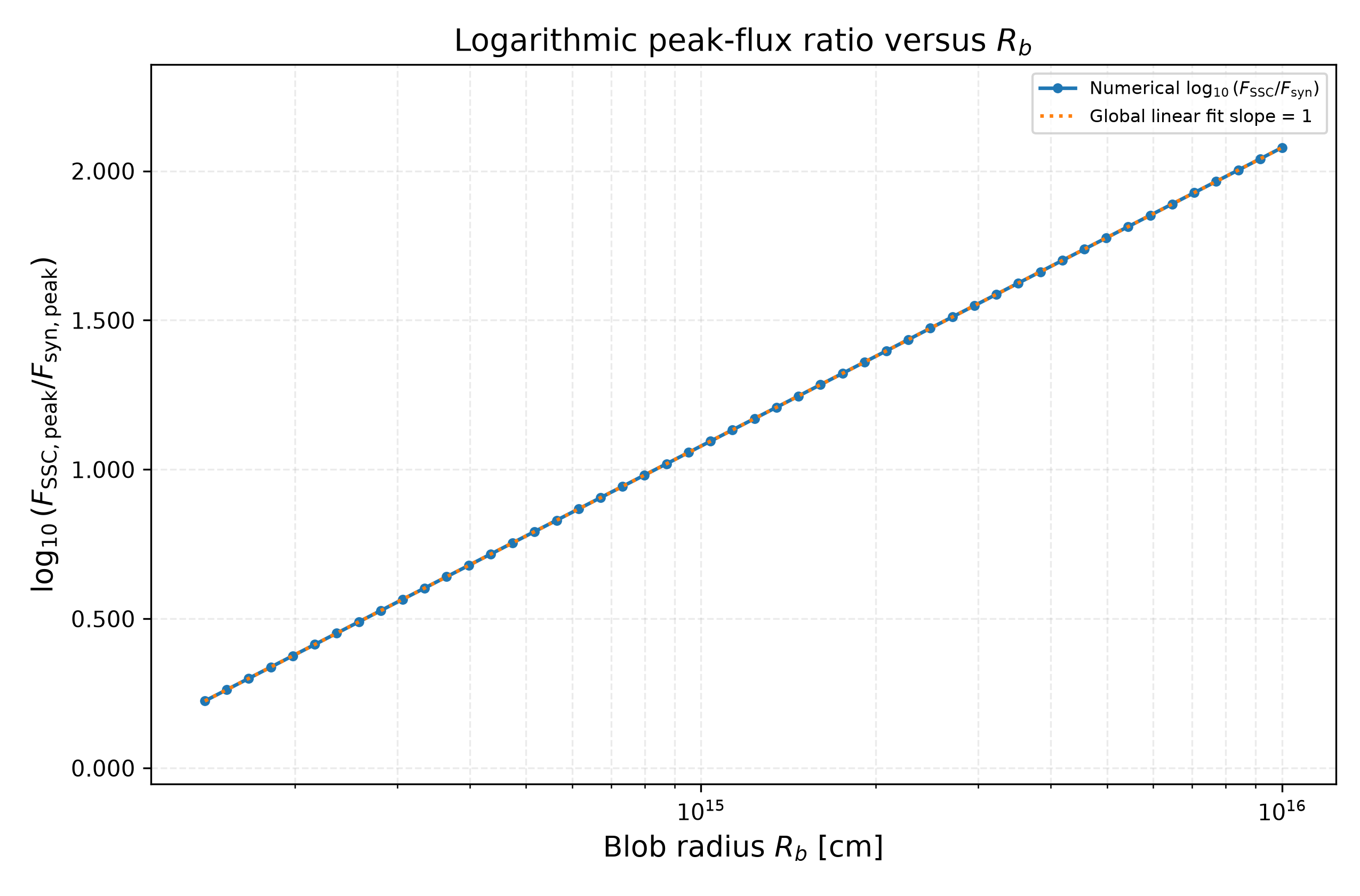}
				\caption[]{$R_b$}
				\label{fig:log_peak_flux_ratio_Rb}
			\end{subfigure}

\par \vspace{0.5mm}

\begin{subfigure}[t]{0.495\textwidth}
				\centering
				\includegraphics[
				width=\linewidth,
				trim=8 6 8 6,
				clip
				]{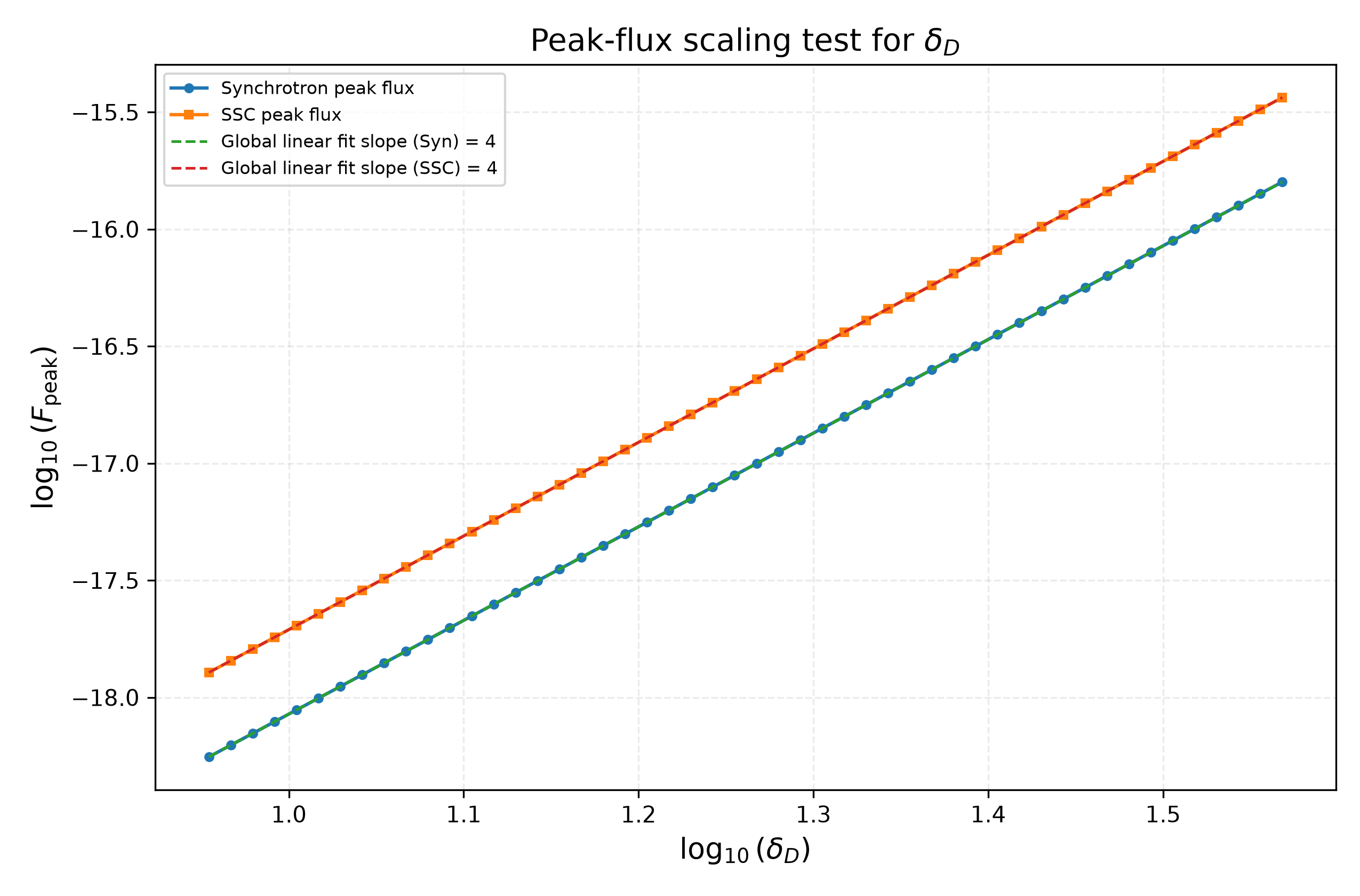}
				\caption[]{$\delta_D$}
				\label{fig:peak_flux_deltaD}
			\end{subfigure}
			\hfill
			\begin{subfigure}[t]{0.495\textwidth}
				\centering
				\includegraphics[
				width=\linewidth,
				trim=8 6 8 6,
				clip
				]{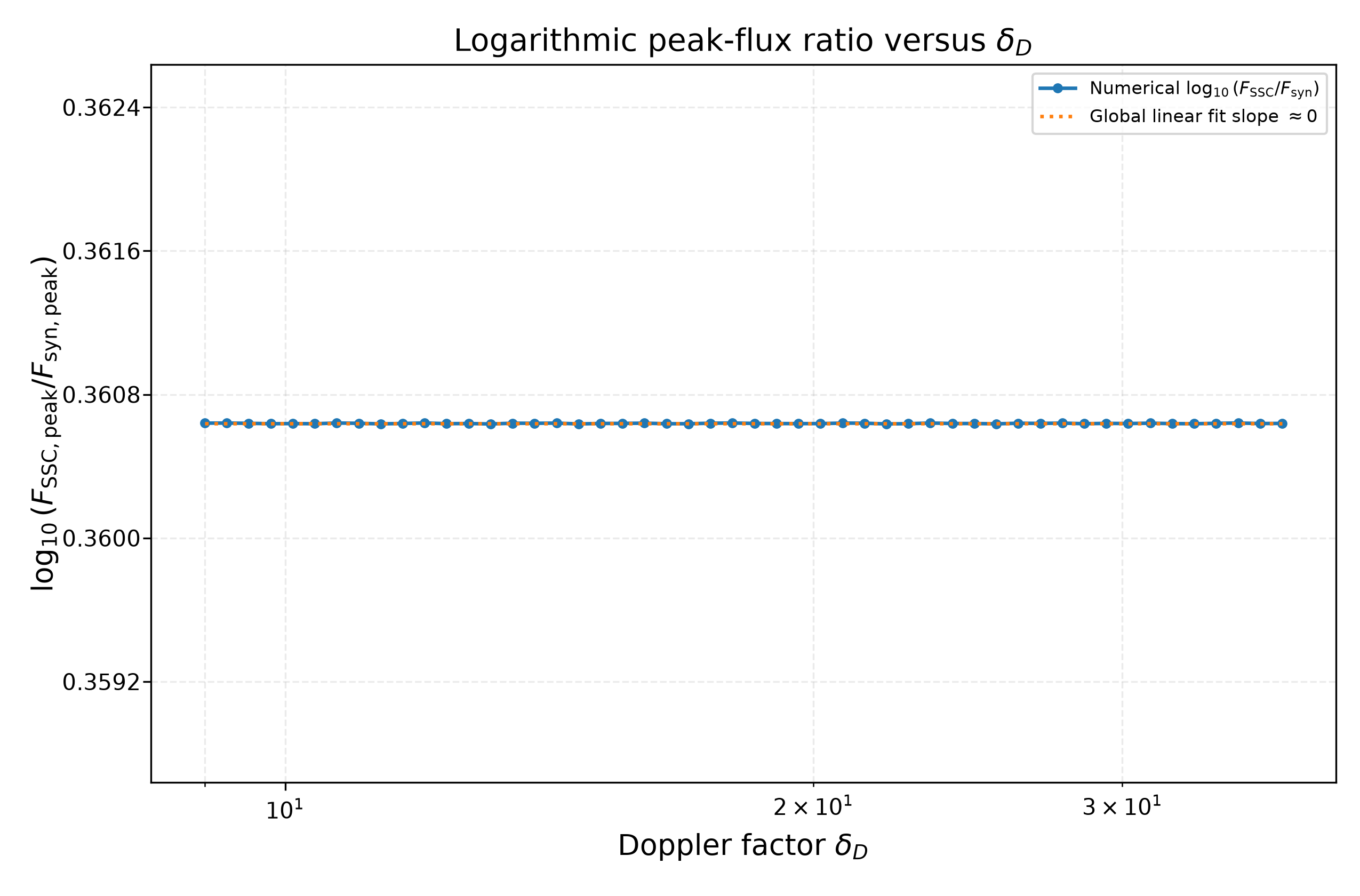}
				\caption[]{$\delta_D$}
				\label{fig:log_peak_flux_ratio_deltaD}
			\end{subfigure}

\par \vspace{0.5mm}

\begin{subfigure}[t]{0.495\textwidth}
				\centering
				\includegraphics[
				width=\linewidth,
				trim=8 6 8 6,
				clip
				]{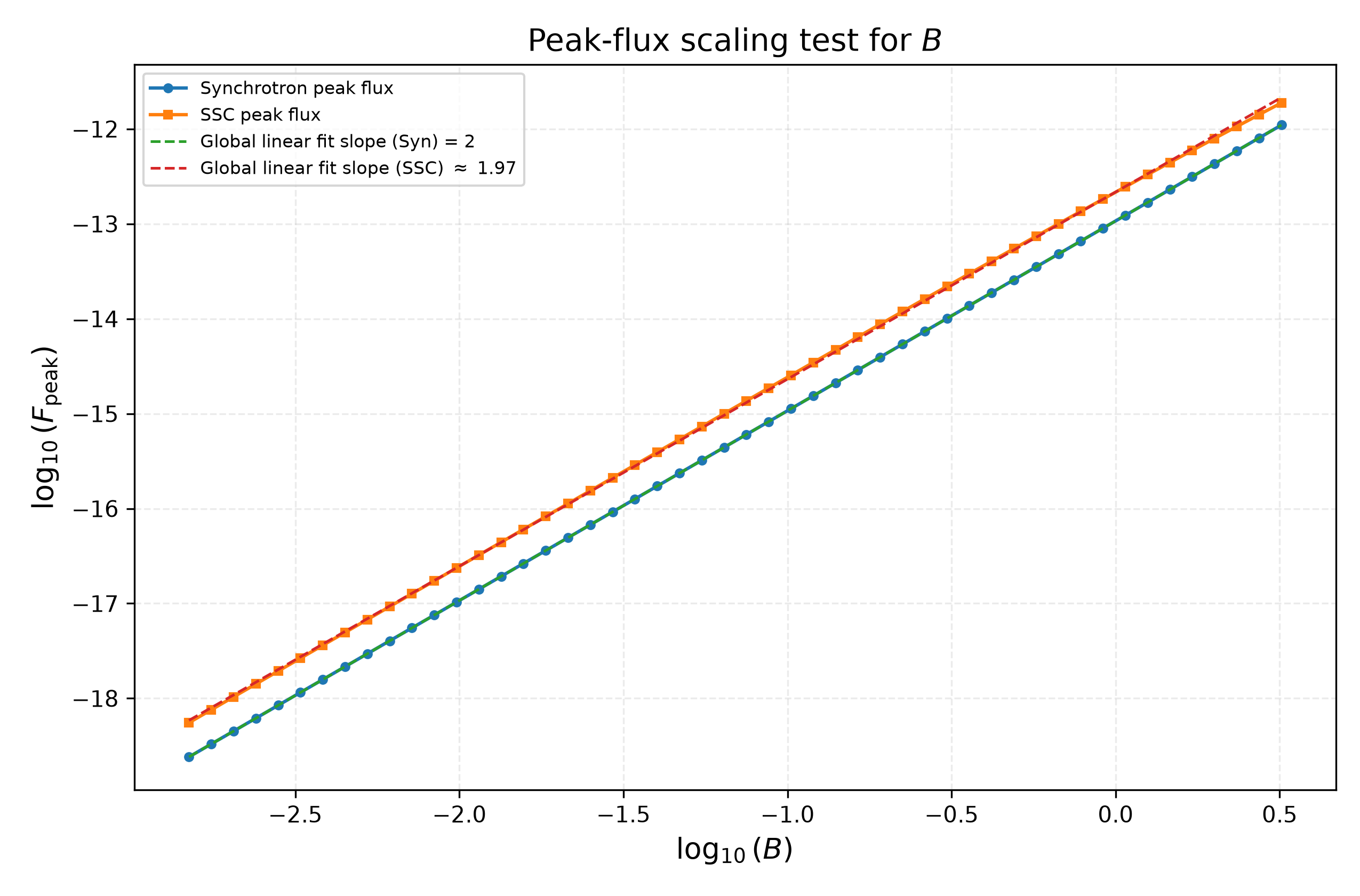}
				\caption[]{$B$}
				\label{fig:peak_flux_B}
			\end{subfigure}
			\hfill
			\begin{subfigure}[t]{0.495\textwidth}
				\centering
				\includegraphics[
				width=\linewidth,
				trim=8 6 8 6,
				clip
				]{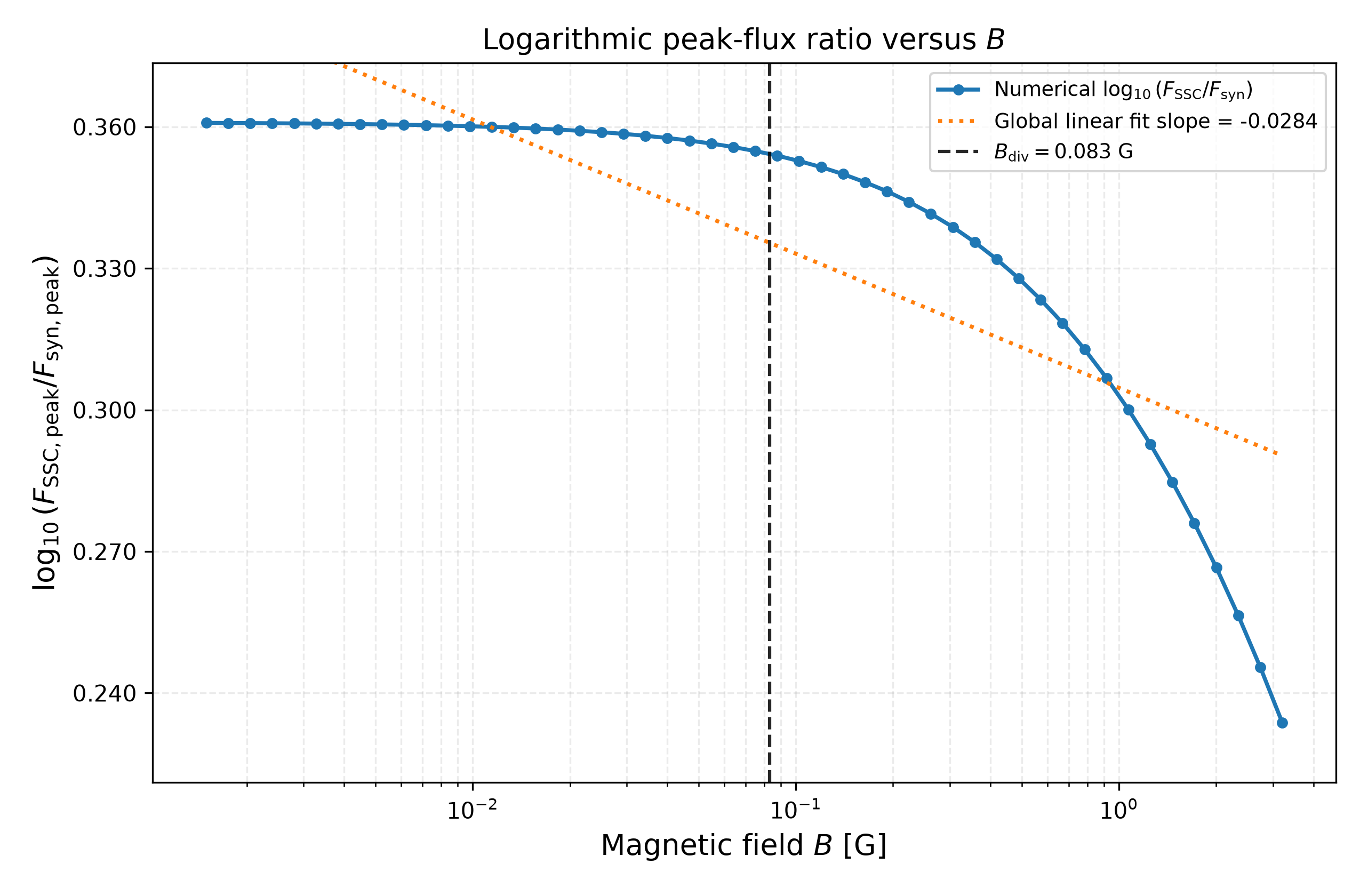}
				\caption[]{$B$}
				\label{fig:log_peak_flux_ratio_B}
			\end{subfigure}

\end{minipage}
	\end{adjustbox}

\vspace{-1mm}

\captionsetup{ font=small, skip=1mm }
	\caption[]{
Effects of the emission-region model parameters on the SED peak fluxes and their ratio.
The left column shows how $F_{\rm syn,peak}$ and $F_{\rm SSC,peak}$ vary with each parameter, while the right column shows how the base-10 logarithm of their ratio, $\log_{10}\!\left(\frac{F_{\rm SSC,peak}}{F_{\rm syn,peak}}\right)$, varies with the corresponding parameter.
The vertical dashed line in panel (j) marks the dividing magnetic field $B_{\rm div}\simeq0.083\,{\rm G}$ defined in the analysis of the peak-frequency ratio $\frac{\nu_{\rm SSC,peak}}{\nu_{\rm syn,peak}}$. The orange \submissionrev{dotted} line represents a linear fit over the entire scanned range.
}
	\label{fig:peak_flux_all}
\end{figure*}

Having established how the peak frequencies respond to changes in the emission-region model parameters, we next examine the SED peak fluxes of the Syn and SSC components and their ratio.
We adopt the same model assumptions as in Appendix~\ref{sec:radiation_basics} and vary one independent parameter at a time while holding the others fixed.
Figure~\ref{fig:peak_flux_all} shows how the SED peak fluxes and their ratio change when $D_L$, $k$, $R_b$, $\delta_D$, and $B$ are varied individually.

\subsection{Effect of luminosity distance $D_L$ on peak fluxes}

When only $D_L$ is varied, the Syn and SSC SEDs in the comoving frame remain unchanged, and so do their peak values. Equation~\eqref{eq:syn_peak_flux_transform_k} then gives
\begin{equation}
	\begin{aligned}
		F_{\rm syn,peak}
		&=
		\frac{\delta_D^4}{4\pi D_L^2}
		\left(\nu'L'_{\rm syn,\nu'}\right)_{\rm syn,peak}
		\\[4pt]
		&\propto D_L^{-2}.
	\end{aligned}
	\label{eq:syn_peak_flux_scaling_DL}
\end{equation}
Similarly, Eq.~\eqref{eq:ssc_peak_flux_transform_k} gives
\begin{equation}
	F_{\rm SSC,peak}\propto D_L^{-2}.
	\label{eq:ssc_peak_flux_scaling_DL}
\end{equation}
The peak fluxes of the Syn and SSC components share the same transformation factor to the observer frame. This factor cancels in their ratio, yielding
\begin{equation}
	\frac{F_{\rm SSC,peak}}{F_{\rm syn,peak}}
	=
	\frac{\left(\nu'L'_{\rm SSC,\nu'}\right)_{\rm SSC,peak}}
	{\left(\nu'L'_{\rm syn,\nu'}\right)_{\rm syn,peak}}
	\propto D_L^0.
	\label{eq:peak_flux_ratio_DL}
\end{equation}
Equations~\eqref{eq:syn_peak_flux_scaling_DL} and~\eqref{eq:ssc_peak_flux_scaling_DL} show that both peak fluxes scale as $D_L^{-2}$, \submissionrev{giving a log--log slope of $-2$}, consistent with Fig.~\ref{fig:peak_flux_all}\subref{fig:peak_flux_DL}.
Equation~\eqref{eq:peak_flux_ratio_DL} shows that the peak-flux ratio is independent of $D_L$, consistent with the nearly horizontal trend in Fig.~\ref{fig:peak_flux_all}\subref{fig:log_peak_flux_ratio_DL}.

\subsection{Effect of electron-spectrum normalization $k$ on peak fluxes}
\label{subsec:peak_flux_k}

When only $k$ is varied, Eq.~\eqref{eq:syn_spectral_shape_DkRb} gives the Syn spectral luminosity as
\begin{equation}
	L'_{\rm syn,\nu'}(k)
	=
	\frac{4\pi}{3}kR_b^3
	\int_{\gamma_{\min}}^{\gamma_{\max}}
	f(\gamma)P'_{\rm syn,\nu'}(\gamma)
	\,{\rm d}\gamma.
	\label{eq:syn_luminosity_at_k}
\end{equation}
Choosing $k_0>0$ as the reference normalization gives
\begin{equation}
	L'_{\rm syn,\nu'}(k_0)
	=
	\frac{4\pi}{3}k_0R_b^3
	\int_{\gamma_{\min}}^{\gamma_{\max}}
	f(\gamma)P'_{\rm syn,\nu'}(\gamma)
	\,{\rm d}\gamma.
	\label{eq:syn_luminosity_at_k0}
\end{equation}
At a fixed frequency $\nu'$, Eqs.~\eqref{eq:syn_luminosity_at_k} and~\eqref{eq:syn_luminosity_at_k0} share the same integral and volume factor and differ only in the normalization parameter. Comparing these expressions therefore gives
\begin{equation}
	\begin{aligned}
		L'_{\rm syn,\nu'}(k)
		&=
		\frac{k}{k_0}
		\left[
		\frac{4\pi}{3}k_0R_b^3
		\int_{\gamma_{\min}}^{\gamma_{\max}}
		f(\gamma)P'_{\rm syn,\nu'}(\gamma)
		\,{\rm d}\gamma
		\right]
		\\[4pt]
		&=
		\frac{k}{k_0}L'_{\rm syn,\nu'}(k_0).
	\end{aligned}
	\label{eq:syn_luminosity_rescaling_k}
\end{equation}
Multiplying both sides by the same $\nu'$ gives
\begin{equation}
	\nu'L'_{\rm syn,\nu'}(k)
	=
	\frac{k}{k_0}\nu'L'_{\rm syn,\nu'}(k_0).
	\label{eq:syn_sed_rescaling_k}
\end{equation}
Taking the maximum of each side of Eq.~\eqref{eq:syn_sed_rescaling_k} over  $\nu'$ gives the following relation between the comoving-frame SED peak values:
\begin{equation}
	\left[\nu'L'_{\rm syn,\nu'}(k)\right]_{\rm syn,peak}
	=
	\frac{k}{k_0}
	\left[\nu'L'_{\rm syn,\nu'}(k_0)\right]_{\rm syn,peak}.
	\label{eq:syn_sed_peak_scaling_k}
\end{equation}
Substituting Eq.~\eqref{eq:syn_sed_peak_scaling_k} into Eq.~\eqref{eq:syn_peak_flux_transform_k} gives
\begin{equation}
	\begin{aligned}
		F_{\rm syn,peak}(k)
		&=
		\frac{k}{k_0}F_{\rm syn,peak}(k_0)
		\\[4pt]
		&\propto k.
	\end{aligned}
	\label{eq:syn_peak_flux_k}
\end{equation}
For SSC emission, we use the same reference normalization $k_0$.
According to Eq.~\eqref{eq:electron_distribution_k}, the electron number-density spectrum satisfies
\begin{equation}
	\begin{aligned}
		n_e(\gamma;k)
		&= kf(\gamma)
		\\[4pt]
		&= \frac{k}{k_0}n_e(\gamma;k_0).
	\end{aligned}
	\label{eq:electron_density_rescaling_k}
\end{equation}
We first examine how the seed photon spectrum changes with $k$.
At a fixed seed photon frequency, Eq.~\eqref{eq:syn_luminosity_rescaling_k} gives
\begin{equation}
	L'_{\rm syn,\nu'_{\rm seed}}(k)
	=
	\frac{k}{k_0}
	L'_{\rm syn,\nu'_{\rm seed}}(k_0).
	\label{eq:seed_luminosity_rescaling_k}
\end{equation}
Substituting Eq.~\eqref{eq:syn_photon_spectral_energy_density_k} into Eq.~\eqref{eq:photon_density_energy_relation_k} gives the relation between the photon number density and the synchrotron spectral luminosity. Applying the scaling relation in Eq.~\eqref{eq:seed_luminosity_rescaling_k} then gives
\begin{equation}
	\begin{aligned}
		n'_{\rm ph}(\nu'_{\rm seed};k)
		&=
		\frac{3L'_{\rm syn,\nu'_{\rm seed}}(k)}
		{4\pi R_b^2ch\nu'_{\rm seed}}
		\\[4pt]
		&=
		\frac{k}{k_0}
		\frac{3L'_{\rm syn,\nu'_{\rm seed}}(k_0)}
		{4\pi R_b^2ch\nu'_{\rm seed}}
		\\[4pt]
		&=
		\frac{k}{k_0}
		n'_{\rm ph}(\nu'_{\rm seed};k_0).
	\end{aligned}
	\label{eq:seed_photon_density_rescaling_k}
\end{equation}
At fixed $\gamma$, $\nu'_{\rm seed}$, and $\nu'$, the scattering kernel $\Psi_{\rm IC}$ is independent of $k$.
Substituting Eq.~\eqref{eq:seed_photon_density_rescaling_k} into Eq.~\eqref{eq:IC_spectral_power_general_k} gives
\begin{equation}
	\begin{aligned}
		P'_{\rm IC,\nu'}(\gamma;k)
		&=
		c\int_0^\infty
		n'_{\rm ph}(\nu'_{\rm seed};k)
		\Psi_{\rm IC}(\gamma,\nu'_{\rm seed},\nu')
		\,{\rm d}\nu'_{\rm seed}
		\\[4pt]
		&=
		\frac{k}{k_0}c\int_0^\infty
		n'_{\rm ph}(\nu'_{\rm seed};k_0)
		\Psi_{\rm IC}(\gamma,\nu'_{\rm seed},\nu')
		\,{\rm d}\nu'_{\rm seed}
		\\[4pt]
		&=
		\frac{k}{k_0}
		P'_{\rm IC,\nu'}(\gamma;k_0).
	\end{aligned}
	\label{eq:IC_spectral_power_rescaling_k}
\end{equation}
With the emission-region volume and electron-energy integration limits held fixed, substituting Eqs.~\eqref{eq:electron_density_rescaling_k} and~\eqref{eq:IC_spectral_power_rescaling_k} into Eq.~\eqref{eq:ssc_spectral_luminosity_k} gives
\begin{equation}
	\begin{aligned}
		L'_{\rm SSC,\nu'}(k)
		&=
		V'\int_{\gamma_{\min}}^{\gamma_{\max}}
		n_e(\gamma;k)
		P'_{\rm IC,\nu'}(\gamma;k)
		\,{\rm d}\gamma
		\\[4pt]
		&=
		V'\int_{\gamma_{\min}}^{\gamma_{\max}}
		\left[
		\frac{k}{k_0}n_e(\gamma;k_0)
		\right]
		\left[
		\frac{k}{k_0}P'_{\rm IC,\nu'}(\gamma;k_0)
		\right]
		\,{\rm d}\gamma
		\\[4pt]
		&=
		\left(\frac{k}{k_0}\right)^2
		V'\int_{\gamma_{\min}}^{\gamma_{\max}}
		n_e(\gamma;k_0)
		P'_{\rm IC,\nu'}(\gamma;k_0)
		\,{\rm d}\gamma
		\\[4pt]
		&=
		\left(\frac{k}{k_0}\right)^2
		L'_{\rm SSC,\nu'}(k_0).
	\end{aligned}
	\label{eq:ssc_spectral_luminosity_rescaling_k}
\end{equation}
Multiplying both sides of Eq.~\eqref{eq:ssc_spectral_luminosity_rescaling_k} by  $\nu'$ gives
\begin{equation}
	\nu'L'_{\rm SSC,\nu'}(k)
	=
	\left(\frac{k}{k_0}\right)^2
	\nu'L'_{\rm SSC,\nu'}(k_0).
	\label{eq:ssc_sed_rescaling_k}
\end{equation}
Taking the maximum of each side of Eq.~\eqref{eq:ssc_sed_rescaling_k} over $\nu'$ gives
\begin{equation}
	\left[\nu'L'_{\rm SSC,\nu'}(k)\right]_{\rm SSC,peak}
	=
	\left(\frac{k}{k_0}\right)^2
	\left[\nu'L'_{\rm SSC,\nu'}(k_0)\right]_{\rm SSC,peak}.
	\label{eq:ssc_sed_peak_scaling_k}
\end{equation}
Because the IC scattering kernel defined in Eq.~\eqref{eq:IC_kernel_definition_k} is independent of $k$, Eq.~\eqref{eq:ssc_sed_peak_scaling_k} still holds when KN corrections are included.

Substituting Eq.~\eqref{eq:ssc_sed_peak_scaling_k} into Eq.~\eqref{eq:ssc_peak_flux_transform_k} gives
\begin{equation}
	\begin{aligned}
		F_{\rm SSC,peak}(k)
		&=
		\left(\frac{k}{k_0}\right)^2 F_{\rm SSC,peak}(k_0)
		\\[4pt]
		&\propto k^2.
	\end{aligned}
	\label{eq:ssc_peak_flux_k}
\end{equation}
Combining Eqs.~\eqref{eq:syn_peak_flux_k} and~\eqref{eq:ssc_peak_flux_k} gives the peak-flux ratio:
\begin{equation}
	\frac{F_{\rm SSC,peak}(k)}{F_{\rm syn,peak}(k)}
	\propto k.
	\label{eq:peak_flux_ratio_k}
\end{equation}
Equations~\eqref{eq:syn_peak_flux_k} and~\eqref{eq:ssc_peak_flux_k} show that the log--log slopes of $F_{\rm syn,peak}$ and $F_{\rm SSC,peak}$ with respect to $k$ are $1$ and $2$, respectively, consistent with Fig.~\ref{fig:peak_flux_all}\subref{fig:peak_flux_k}.
Therefore, the peak flux ratio is proportional to $k$, and its base-10 logarithm varies linearly with $\log_{10}k$ with a slope of $1$, consistent with Eq.~\eqref{eq:peak_flux_ratio_k} and Fig.~\ref{fig:peak_flux_all}\subref{fig:log_peak_flux_ratio_k}.

\subsection{Effect of emission-region size $R_b$ on peak fluxes}
\label{subsec:peak_flux_Rb}
When only $R_b$ is varied, we choose a reference radius $R_{b,0}>0$ and use the formula for the volume of a sphere to obtain
\begin{equation}
	\frac{V'(R_b)}{V'(R_{b,0})}
	=
	\left(\frac{R_b}{R_{b,0}}\right)^3.
	\label{eq:volume_rescaling_Rb}
\end{equation}
Equation~\eqref{eq:syn_emissivity_k} shows that $j'_{\rm syn,\nu'}$ is independent of $R_b$ at a fixed $\nu'$. Substituting the volume scaling in Eq.~\eqref{eq:volume_rescaling_Rb} into Eq.~\eqref{eq:syn_luminosity_k} therefore gives the Syn spectral-luminosity scaling:
\begin{equation}
	\begin{aligned}
		L'_{\rm syn,\nu'}(R_b)
		&=
		4\pi V'(R_b)j'_{\rm syn,\nu'}
		\\[4pt]
		&=
		\left(\frac{R_b}{R_{b,0}}\right)^3
		4\pi V'(R_{b,0})j'_{\rm syn,\nu'}
		\\[4pt]
		&=
		\left(\frac{R_b}{R_{b,0}}\right)^3
		L'_{\rm syn,\nu'}(R_{b,0}).
	\end{aligned}
	\label{eq:syn_luminosity_rescaling_Rb}
\end{equation}
Multiplying both sides of Eq.~\eqref{eq:syn_luminosity_rescaling_Rb} by the same $\nu'$ gives
\begin{equation}
	\nu'L'_{\rm syn,\nu'}(R_b)
	=
	\left(\frac{R_b}{R_{b,0}}\right)^3
	\nu'L'_{\rm syn,\nu'}(R_{b,0}).
	\label{eq:syn_sed_rescaling_Rb}
\end{equation}
Since the factor $(\frac{R_b}{R_{b,0}})^3$ in Eq.~\eqref{eq:syn_sed_rescaling_Rb} is positive and independent of frequency, taking the maximum of each side over $\nu'$ therefore gives
\begin{equation}
	\left[\nu'L'_{\rm syn,\nu'}(R_b)\right]_{\rm syn,peak}
	=
	\left(\frac{R_b}{R_{b,0}}\right)^3
	\left[\nu'L'_{\rm syn,\nu'}(R_{b,0})\right]_{\rm syn,peak}.
	\label{eq:syn_sed_peak_scaling_Rb}
\end{equation}
Substituting Eq.~\eqref{eq:syn_sed_peak_scaling_Rb} into Eq.~\eqref{eq:syn_peak_flux_transform_k} gives the scaling relation for the observed Syn peak flux:
\begin{equation}
	\begin{aligned}
		F_{\rm syn,peak}(R_b)
		&=\left(\frac{R_b}{R_{b,0}}\right)^3F_{\rm syn,peak}(R_{b,0})
		\\[4pt]
		&\propto R_b^3.
	\end{aligned}
	\label{eq:syn_peak_flux_scaling_Rb}
\end{equation}
For SSC emission, we likewise keep all other parameters fixed and use the same reference radius $R_{b,0}$.
At a fixed seed photon frequency $\nu'_{\rm seed}$, Eq.~\eqref{eq:syn_luminosity_rescaling_Rb} gives
\begin{equation}
	L'_{\rm syn,\nu'_{\rm seed}}(R_b)
	=
	\left(\frac{R_b}{R_{b,0}}\right)^3
	L'_{\rm syn,\nu'_{\rm seed}}(R_{b,0}).
	\label{eq:seed_luminosity_rescaling_Rb}
\end{equation}

Substituting Eq.~\eqref{eq:syn_photon_spectral_energy_density_k} into Eq.~\eqref{eq:photon_density_energy_relation_k} gives the following relation between the seed photon number density spectrum and the Syn spectral luminosity:
\begin{equation}
	n'_{\rm ph}(\nu'_{\rm seed};R_b)
	=
	\frac{3L'_{\rm syn,\nu'_{\rm seed}}(R_b)}
	{4\pi R_b^2ch\nu'_{\rm seed}}.
	\label{eq:seed_photon_density_luminosity_Rb}
\end{equation}
 Substituting Eq.~\eqref{eq:seed_luminosity_rescaling_Rb} into Eq.~\eqref{eq:seed_photon_density_luminosity_Rb} gives
\begin{equation}
	\begin{aligned}
		n'_{\rm ph}(\nu'_{\rm seed};R_b)
		&=
		\left(\frac{R_b}{R_{b,0}}\right)^3
		\frac{3L'_{\rm syn,\nu'_{\rm seed}}(R_{b,0})}
		{4\pi R_b^2ch\nu'_{\rm seed}}
		\\[4pt]
		&=
		\left(\frac{R_b}{R_{b,0}}\right)^3
		\left(\frac{R_{b,0}}{R_b}\right)^2
		n'_{\rm ph}(\nu'_{\rm seed};R_{b,0})
		\\[4pt]
		&=
		\frac{R_b}{R_{b,0}}
		n'_{\rm ph}(\nu'_{\rm seed};R_{b,0}).
	\end{aligned}
	\label{eq:seed_photon_density_rescaling_Rb}
\end{equation}
At fixed $\gamma$, $\nu'_{\rm seed}$, and $\nu'$, the scattering kernel $\Psi_{\rm IC}$ is independent of $R_b$.
Substituting Eq.~\eqref{eq:seed_photon_density_rescaling_Rb} into Eq.~\eqref{eq:IC_spectral_power_general_k} gives
\begin{equation}
	\begin{aligned}
		P'_{\rm IC,\nu'}(\gamma;R_b)
		&=
		c\int_0^\infty
		n'_{\rm ph}(\nu'_{\rm seed};R_b)
		\Psi_{\rm IC}(\gamma,\nu'_{\rm seed},\nu')
		\,{\rm d}\nu'_{\rm seed}
		\\[4pt]
		&=
		\frac{R_b}{R_{b,0}}
		c\int_0^\infty
		n'_{\rm ph}(\nu'_{\rm seed};R_{b,0})
		\Psi_{\rm IC}(\gamma,\nu'_{\rm seed},\nu')
		\,{\rm d}\nu'_{\rm seed}
		\\[4pt]
		&=
		\frac{R_b}{R_{b,0}}
		P'_{\rm IC,\nu'}(\gamma;R_{b,0}).
	\end{aligned}
	\label{eq:IC_spectral_power_rescaling_Rb}
\end{equation}
Substituting Eqs.~\eqref{eq:volume_rescaling_Rb} and~\eqref{eq:IC_spectral_power_rescaling_Rb} into Eq.~\eqref{eq:ssc_spectral_luminosity_k} gives
\begin{equation}
	\begin{aligned}
		L'_{\rm SSC,\nu'}(R_b)
		&=
		V'(R_b)
		\int_{\gamma_{\min}}^{\gamma_{\max}}
		n_e(\gamma)P'_{\rm IC,\nu'}(\gamma;R_b)
		\,{\rm d}\gamma
		\\[4pt]
		&=
		\left(\frac{R_b}{R_{b,0}}\right)^3
		V'(R_{b,0})
		\int_{\gamma_{\min}}^{\gamma_{\max}}
		n_e(\gamma)
		\left[
		\frac{R_b}{R_{b,0}}
		P'_{\rm IC,\nu'}(\gamma;R_{b,0})
		\right]
		\,{\rm d}\gamma
		\\[4pt]
		&=
		\left(\frac{R_b}{R_{b,0}}\right)^4
		V'(R_{b,0})
		\int_{\gamma_{\min}}^{\gamma_{\max}}
		n_e(\gamma)P'_{\rm IC,\nu'}(\gamma;R_{b,0})
		\,{\rm d}\gamma
		\\[4pt]
		&=
		\left(\frac{R_b}{R_{b,0}}\right)^4
		L'_{\rm SSC,\nu'}(R_{b,0}).
	\end{aligned}
	\label{eq:ssc_spectral_luminosity_rescaling_Rb}
\end{equation}
Multiplying both sides of Eq.~\eqref{eq:ssc_spectral_luminosity_rescaling_Rb} by the same $\nu'$ gives
\begin{equation}
	\nu'L'_{\rm SSC,\nu'}(R_b)
	=
	\left(\frac{R_b}{R_{b,0}}\right)^4
	\nu'L'_{\rm SSC,\nu'}(R_{b,0}).
	\label{eq:ssc_sed_rescaling_Rb}
\end{equation}
The positive factor $(\frac{R_b}{R_{b,0}})^4$ in Eq.~\eqref{eq:ssc_sed_rescaling_Rb} is independent of frequency and taking the maximum of each side over $\nu'$ therefore gives
\begin{equation}
	\left[\nu'L'_{\rm SSC,\nu'}(R_b)\right]_{\rm SSC,peak}
	=
	\left(\frac{R_b}{R_{b,0}}\right)^4
	\left[\nu'L'_{\rm SSC,\nu'}(R_{b,0})\right]_{\rm SSC,peak}.
	\label{eq:ssc_sed_peak_scaling_Rb}
\end{equation}
Because the IC scattering kernel defined in Eq.~\eqref{eq:IC_kernel_definition_k} is independent of $R_b$, these scaling relations still hold when KN corrections are included.

Substituting Eq.~\eqref{eq:ssc_sed_peak_scaling_Rb} into Eq.~\eqref{eq:ssc_peak_flux_transform_k} gives
\begin{equation}
	\begin{aligned}
		F_{\rm SSC,peak}(R_b)
		&=\left(\frac{R_b}{R_{b,0}}\right)^4F_{\rm SSC,peak}(R_{b,0})
		\\[4pt]
		&\propto R_b^4.
	\end{aligned}
	\label{eq:ssc_peak_flux_scaling_Rb}
\end{equation}
Combining Eqs.~\eqref{eq:syn_peak_flux_scaling_Rb} and~\eqref{eq:ssc_peak_flux_scaling_Rb} gives the peak-flux ratio:
\begin{equation}
	\frac{F_{\rm SSC,peak}(R_b)}{F_{\rm syn,peak}(R_b)}
	\propto R_b.
	\label{eq:peak_flux_ratio_scaling_Rb}
\end{equation}
Equations~\eqref{eq:syn_peak_flux_scaling_Rb} and~\eqref{eq:ssc_peak_flux_scaling_Rb} show that the log--log slopes of $F_{\rm syn,peak}$ and $F_{\rm SSC,peak}$ with respect to $R_b$ are $3$ and $4$, respectively, consistent with Fig.~\ref{fig:peak_flux_all}\subref{fig:peak_flux_Rb}.
Equation~\eqref{eq:peak_flux_ratio_scaling_Rb} shows that the peak flux ratio is proportional to $R_b$. Its base-10 logarithm therefore varies linearly with $\log_{10}R_b$ with a slope of $1$, consistent with Fig.~\ref{fig:peak_flux_all}\subref{fig:log_peak_flux_ratio_Rb}.

\subsection{Effect of the Doppler factor $\delta_D$ on peak fluxes}
When only $\delta_D$ is varied, the comoving-frame Syn and SSC SEDs remain unchanged.
Equations~\eqref{eq:syn_peak_flux_transform_k} and~\eqref{eq:ssc_peak_flux_transform_k} show that both observed peak fluxes are proportional to $\delta_D^4$.
Therefore,
\begin{equation}
	F_{\rm syn,peak}\propto\delta_D^4,
	\qquad
	F_{\rm SSC,peak}\propto\delta_D^4.
	\label{eq:peak_flux_scaling_deltaD}
\end{equation}
Equation~\eqref{eq:peak_flux_scaling_deltaD} further gives
\begin{equation}
	\frac{F_{\rm SSC,peak}(\delta_D)}{F_{\rm syn,peak}(\delta_D)}
	\propto\delta_D^0.
	\label{eq:peak_flux_ratio_deltaD}
\end{equation}
Equation~\eqref{eq:peak_flux_scaling_deltaD} explains why both curves in Fig.~\ref{fig:peak_flux_all}\subref{fig:peak_flux_deltaD} have a log--log slope of $4$. Equation~\eqref{eq:peak_flux_ratio_deltaD} shows that the peak flux ratio is independent of $\delta_D$, consistent with the nearly horizontal trend in Fig.~\ref{fig:peak_flux_all}\subref{fig:log_peak_flux_ratio_deltaD}.

\subsection{Effect of magnetic field strength $B$ on peak fluxes}
\label{subsec:peak_flux_B}

We retain the model assumptions of \submissionrev{Appendix}~\ref{subsec:peak_frequency_B} and the definition $\lambda=\frac{B}{B_0}$.
Equation~\eqref{eq:syn_sed_rescaling_B} shows that the Syn SED at each frequency $\nu'_B=\lambda\nu'_0$ is $\lambda^2$ times the reference-model value at the corresponding frequency $\nu'_0$.
Since the frequency mapping is one-to-one, taking the maximum of each SED over its own frequency variable gives
\begin{equation}
	\left[\nu'_B L'_{\rm syn,\nu'_B}(B)\right]_{\rm syn,peak}
	= \lambda^2
	\left[\nu'_0 L'_{\rm syn,\nu'_0}(B_0)\right]_{\rm syn,peak}.
	\label{eq:syn_sed_peak_scaling_B}
\end{equation}
Substituting Eq.~\eqref{eq:syn_sed_peak_scaling_B} into Eq.~\eqref{eq:syn_peak_flux_transform_k} gives the scaling relation for the observed Syn peak flux:
\begin{equation}
	\begin{aligned}
		F_{\rm syn,peak}(B)
		&=
		\frac{\delta_D^4}{4\pi D_L^2}
		\left[
		\nu'_B L'_{\rm syn,\nu'_B}(B)
		\right]_{\rm syn,peak}
		\\[4pt]
		&=
		\frac{\delta_D^4}{4\pi D_L^2}
		\lambda^2
		\left[
		\nu'_0 L'_{\rm syn,\nu'_0}(B_0)
		\right]_{\rm syn,peak}
		\\[4pt]
		&=
		\lambda^2 F_{\rm syn,peak}(B_0).
	\end{aligned}
	\label{eq:syn_peak_flux_rescaling_B}
\end{equation}
Substituting $\lambda=\frac{B}{B_0}$ gives
\begin{equation}
	\begin{aligned}
		F_{\rm syn,peak}(B)
		&=\left(\frac{B}{B_0}\right)^2F_{\rm syn,peak}(B_0)
		\\[4pt]
		&\propto B^2.
	\end{aligned}
	\label{eq:syn_peak_flux_scaling_B}
\end{equation}
Equation~\eqref{eq:syn_peak_flux_scaling_B} shows that the log--log slope of $F_{\rm syn,peak}$ with respect to $B$ is $2$, consistent with Fig.~\ref{fig:peak_flux_all}\subref{fig:peak_flux_B}.
Under these assumptions, the scaling relation for the Syn peak flux is unaffected by KN corrections to SSC scattering.

For the Thomson reference spectrum, Eq.~\eqref{eq:ssc_sed_rescaling_B} gives the same $\lambda^2$ scaling, so the peak value of the comoving-frame SSC SED satisfies
\begin{equation}
	\left[
	\nu'_B L_{\rm SSC,\nu'_B}^{\prime\,\rm T}(B)
	\right]_{\rm SSC,peak}
	=
	\lambda^2
	\left[
	\nu'_0 L_{\rm SSC,\nu'_0}^{\prime\,\rm T}(B_0)
	\right]_{\rm SSC,peak}.
	\label{eq:ssc_sed_peak_scaling_B}
\end{equation}
Substituting Eq.~\eqref{eq:ssc_sed_peak_scaling_B} into Eq.~\eqref{eq:ssc_peak_flux_transform_k} gives
\begin{equation}
	\begin{aligned}
		F_{\rm SSC,peak}^{\rm T}(B)
		&=
		\frac{\delta_D^4}{4\pi D_L^2}
		\left[
		\nu'_B L_{\rm SSC,\nu'_B}^{\prime\,\rm T}(B)
		\right]_{\rm SSC,peak}
		\\[4pt]
		&=
		\lambda^2
		\frac{\delta_D^4}{4\pi D_L^2}
		\left[
		\nu'_0 L_{\rm SSC,\nu'_0}^{\prime\,\rm T}(B_0)
		\right]_{\rm SSC,peak}
		\\[4pt]
		&=
		\lambda^2 F_{\rm SSC,peak}^{\rm T}(B_0).
	\end{aligned}
	\label{eq:ssc_peak_flux_rescaling_B}
\end{equation}
Substituting $\lambda=\frac{B}{B_0}$ then gives
\begin{equation}
	\begin{aligned}
		F_{\rm SSC,peak}^{\rm T}(B)
		&=\left(\frac{B}{B_0}\right)^2F_{\rm SSC,peak}^{\rm T}(B_0)
		\\[4pt]
		&\propto B^2.
	\end{aligned}
	\label{eq:ssc_peak_flux_scaling_B_low}
\end{equation}
Dividing Eq.~\eqref{eq:ssc_peak_flux_rescaling_B} by Eq.~\eqref{eq:syn_peak_flux_rescaling_B} gives
\begin{equation}
	\begin{aligned}
		\frac{F_{\rm SSC,peak}^{\rm T}(B)}
		{F_{\rm syn,peak}(B)}
		=
		\frac{F_{\rm SSC,peak}^{\rm T}(B_0)}
		{F_{\rm syn,peak}(B_0)}.
	\end{aligned}
	\label{eq:ssc_syn_peak_ratio_Thomson_B}
\end{equation}
Equation~\eqref{eq:ssc_syn_peak_ratio_Thomson_B} shows that, in the Thomson approximation,  $\frac{F_{\rm SSC,peak}}{F_{\rm syn,peak}}$ is independent of $B$. This is consistent with the nearly parallel curves in Fig.~\ref{fig:peak_flux_all}\subref{fig:peak_flux_B} and the nearly horizontal trend in Fig.~\ref{fig:peak_flux_all}\subref{fig:log_peak_flux_ratio_B} in the low-magnetic-field regime.
We next use the Thomson result as a reference to examine how KN corrections affect $F_{\rm SSC,peak}$ and  $\frac{F_{\rm SSC,peak}}{F_{\rm syn,peak}}$.

Taking the maximum of each SED in Eqs.~\eqref{eq:ssc_KN_sed_rescaling_B} and~\eqref{eq:ssc_Thomson_sed_reference_B} and substituting the resulting peak values into Eq.~\eqref{eq:ssc_peak_flux_transform_k} gives the SSC peak fluxes with KN corrections and in the Thomson approximation, respectively:

\begin{equation}
	\begin{aligned}
		F_{\rm SSC,peak}(B)
		&=
		\frac{\delta_D^4}{4\pi D_L^2}
		\frac{3\sigma_{\rm T}hcV'}{4}
		\lambda^2
		\left[
		\mathcal A_{\rm KN}(\nu'_0;\lambda)
		\right]_{\max},
		\\[4pt]
		F_{\rm SSC,peak}^{\rm T}(B)
		&=
		\frac{\delta_D^4}{4\pi D_L^2}
		\frac{3\sigma_{\rm T}hcV'}{4}
		\lambda^2
		\left[
		\mathcal A_{\rm T}(\nu'_0)
		\right]_{\max}.
	\end{aligned}
	\label{eq:ssc_KN_Thomson_peak_comparison_B}
\end{equation}
The subscript $\max$ denotes the maximum over $\nu'_0>0$ at fixed $B$.
To quantify the effect of KN corrections on $F_{\rm SSC,peak}$, we define
\begin{equation}
	f_{\rm KN}(B)
	\equiv
	\frac{F_{\rm SSC,peak}(B)}
	{F_{\rm SSC,peak}^{\rm T}(B)}.
	\label{eq:KN_peak_factor_B}
\end{equation}
Substituting Eq.~\eqref{eq:ssc_KN_Thomson_peak_comparison_B} into Eq.~\eqref{eq:KN_peak_factor_B} gives
\begin{equation}
	f_{\rm KN}(B)
	=
	\frac{
		\left[
		\mathcal A_{\rm KN}\left(\nu'_0;\frac{B}{B_0}\right)
		\right]_{\max}
	}{
		\left[
		\mathcal A_{\rm T}(\nu'_0)
		\right]_{\max}
	}.
	\label{eq:KN_peak_factor_integral_B}
\end{equation}
In Eq.~\eqref{eq:KN_peak_factor_integral_B}, $f_{\rm KN}(B)$ quantifies the correction to $F_{\rm SSC,peak}$ relative to $F_{\rm SSC,peak}^{\rm T}$ at the same $B$. In the Thomson limit, $f_{\rm KN}(B)\to1$.
Substituting the Thomson scaling relation from Eq.~\eqref{eq:ssc_peak_flux_rescaling_B} into Eq.~\eqref{eq:KN_peak_factor_B} and using $\lambda=\frac{B}{B_0}$ gives the following expression for how $F_{\rm SSC,peak}$ varies with $B$ when KN corrections are included:
\begin{equation}
	\begin{aligned}
		F_{\rm SSC,peak}(B)
		&=
		f_{\rm KN}(B)F_{\rm SSC,peak}^{\rm T}(B)
		\\[4pt]
		&=
		\lambda^2
		F_{\rm SSC,peak}^{\rm T}(B_0)
		f_{\rm KN}(B)
		\\[4pt]
		&=
		\frac{F_{\rm SSC,peak}^{\rm T}(B_0)}{B_0^2}
		B^2f_{\rm KN}(B)
		\\[4pt]
		&
		\propto B^2f_{\rm KN}(B).
	\end{aligned}
	\label{eq:ssc_peak_flux_KN_dependence_B}
\end{equation}
Dividing Eq.~\eqref{eq:ssc_peak_flux_KN_dependence_B} by Eq.~\eqref{eq:syn_peak_flux_rescaling_B} gives
\begin{equation}
	\begin{aligned}
		\frac{F_{\rm SSC,peak}(B)}
		{F_{\rm syn,peak}(B)}
		&=
		\frac{
			\lambda^2F_{\rm SSC,peak}^{\rm T}(B_0)
			f_{\rm KN}(B)
		}{
			\lambda^2F_{\rm syn,peak}(B_0)
		}
		\\[4pt]
		&=
		\frac{F_{\rm SSC,peak}^{\rm T}(B_0)}
		{F_{\rm syn,peak}(B_0)}
		f_{\rm KN}(B)
		\\[4pt]
		& \propto f_{\rm KN}(B).
	\end{aligned}
	\label{eq:ssc_syn_peak_ratio_KN_B}
\end{equation}
Equations~\eqref{eq:ssc_peak_flux_KN_dependence_B} and~\eqref{eq:ssc_syn_peak_ratio_KN_B} show that as $f_{\rm KN}(B)$ decreases, $F_{\rm SSC,peak}$ is increasingly suppressed relative to its Thomson prediction at the same $B$, and  $\frac{F_{\rm SSC,peak}}{F_{\rm syn,peak}}$ decreases accordingly.

In this scan, $F_{\rm SSC,peak}$ increases with $B$, with a fitted log--log slope of approximately $1.972$, slightly below the Thomson prediction of $2$.
Equations~\eqref{eq:ssc_peak_flux_KN_dependence_B} and~\eqref{eq:ssc_syn_peak_ratio_KN_B} explain this behavior: as $B$ increases, $f_{\rm KN}(B)$ decreases, causing $F_{\rm SSC,peak}$ to grow more slowly than $B^2$ and the peak flux ratio to decline. These trends are shown in Fig.~\ref{fig:peak_flux_all}\subref{fig:peak_flux_B} and~\subref{fig:log_peak_flux_ratio_B}.

At the previously determined $B_{\rm div}\simeq0.083\,{\rm G}$, $f_{\rm KN}(B_{\rm div})\simeq0.985$, meaning that $F_{\rm SSC,peak}$ is only about $1.5\%$ below the Thomson prediction.
Given the trends described above and the small KN correction at the boundary, we retain this boundary and use approximate Thomson scaling in the low-magnetic-field regime while including KN corrections in the high-magnetic-field regime. These scaling relations can be summarized as follows:

\begin{equation}
	\begin{aligned}
		B_{\rm low}:&\quad
		F_{\rm syn,peak}\propto B^2,
		\quad
		F_{\rm SSC,peak}\propto B^2,
		\quad
		\frac{F_{\rm SSC,peak}}{F_{\rm syn,peak}}\propto B^0,
		\\[4pt]
		B_{\rm high}:&\quad
		F_{\rm syn,peak}\propto B^2,
		\quad
		F_{\rm SSC,peak}\propto B^2f_{\rm KN}(B),
		\quad
		\frac{F_{\rm SSC,peak}}{F_{\rm syn,peak}}\propto f_{\rm KN}(B).
	\end{aligned}
	\label{eq:B_flux_summary}
\end{equation}

\bibliographystyle{apsrev4-2}
\bibliography{references}

\end{document}